\documentclass[12pt]{article}
\usepackage{bm, commath}
\usepackage{natbib}
\usepackage{caption}
\usepackage{graphicx}
\usepackage{subfig}
\usepackage{amsmath, amsfonts, amsthm}
\usepackage{float}
\usepackage{booktabs,siunitx}
\usepackage{hyperref}
\usepackage{url}
\usepackage{mathtools}
\usepackage{multirow}
\usepackage{amssymb}
\usepackage{blkarray}
\usepackage{bbm}
\usepackage{multicol}
\usepackage{authblk}
\usepackage[shortlabels]{enumitem}
\usepackage{longtable}
\usepackage{adjustbox}
\usepackage{threeparttable}
\usepackage{hhline}
\usepackage{colortbl}
\usepackage{lscape}
\let\savedbraceld\braceld
\let\savedbracerd\bracerd
\let\savedbracelu\bracelu
\let\savedbraceru\braceru
\usepackage{mathabx}
\let\braceld\savedbraceld
\let\bracerd\savedbracerd
\let\bracelu\savedbracelu
\let\braceru\savedbraceru
\hypersetup{hypertexnames=false}
\newcommand{\KeywordSep}{; }
\newcommand{\FirstPageEnd}{}
\newcommand{\PNASonly}[1]{}
\newcommand{\LayoutChoice}[2]{#1}

\usepackage{listings}
\usepackage{textcomp}
\usepackage[ruled]{algorithm2e}
\SetKwInput{KwParam}{Parameter}
\SetAlgoCaptionLayout{centerline}

\usepackage{sectsty}
\usepackage[doublespacing]{setspace}

\usepackage[utf8]{inputenc}
\usepackage{tikz}
\usetikzlibrary{shapes,decorations,arrows,calc,arrows.meta,fit,positioning}

\usepackage{mwe}

\usepackage[textsize=scriptsize, textwidth = 2cm, shadow]{todonotes}

\newtheorem{theorem}{Theorem}

\newtheorem{corollary}{Corollary}

\newtheorem{example}{Example}
\newtheorem{assumption}{Assumption}
\newtheorem*{assumption*}{Assumption}

\newtheorem{proposition}{Proposition}

\newtheorem{lemma}{Lemma}

\newtheorem{innercustomgeneric}{\customgenericname}
\providecommand{\customgenericname}{}
\newcommand{\newcustomtheorem}[2]{%
  \newenvironment{#1}[1]
  {%
   \renewcommand\customgenericname{#2}%
   \renewcommand\theinnercustomgeneric{##1}%
   \innercustomgeneric
  }
  {\endinnercustomgeneric}
}

\newcustomtheorem{customthm}{Theorem}
\newcustomtheorem{customassumption}{Assumption}

\usepackage{xcolor}

\makeatletter
\renewcommand{\algocf@captiontext}[2]{#1\algocf@typo. \AlCapFnt{}#2} 
\def\@algocf@capt@plain{top}
\renewcommand{\algocf@makecaption}[2]{%
  \addtolength{\hsize}{\algomargin}%
  \sbox\@tempboxa{\algocf@captiontext{#1}{#2}}%
  \ifdim\wd\@tempboxa >\hsize
  \hskip .5\algomargin%
  \parbox[t]{\hsize}{\algocf@captiontext{#1}{#2}}
  \else%
  \global\@minipagefalse%
  \hbox to\hsize{\box\@tempboxa}
  \fi%
  \addtolength{\hsize}{-\algomargin}%
}
\makeatother

\newcommand{\PaperTitle}{Randomization inference with general prediction models}
\newcommand{\FirstAuthor}{Rui Wang}
\newcommand{\SecondAuthor}{Kwun Chuen Gary Chan}
\newcommand{\Affiliation}{Department of Biostatistics, University of Washington}

\begin{document}

\def\spacingset#1{\renewcommand{\baselinestretch}%
{#1}\small\normalsize} \spacingset{1}

\sectionfont{\bfseries\large\sffamily}%

\subsectionfont{\bfseries\sffamily\normalsize}%

\title{\PaperTitle}

\author[1]{\FirstAuthor{} }
\author[1]{\SecondAuthor}

\affil[1]{\Affiliation}
\date{}
\maketitle

\begin{abstract}

Fisher's randomization tests use the treatment assignment mechanism to construct a reference distribution for inference. We study Fisher's randomization tests of zero average treatment effect in completely randomized experiments using augmented inverse probability weighted estimators with predictions learned from the trial or obtained externally. We characterize the sampling and conditional randomization distributions when predictions are held fixed across reassignments. Commonly used standard errors yielding asymptotically valid inference with normal critical values can nevertheless produce an overly narrow randomization distribution and  inflate type I error. To address this problem, we develop two remedies, minimum studentization and linear recalibration, along with a hybrid approach that combines them, all of which provide asymptotically valid inference without refitting the underlying prediction models. Simulations and a synthetic trial using large language model predictions illustrate the potential gains and pitfalls of incorporating machine predictions into randomization inference.
\end{abstract}
\vspace{0.3 cm}

\newpage
\spacingset{1.6}

\setlength\abovedisplayskip{2pt}
\setlength\belowdisplayskip{1pt}%

\newif\ifFRTmarkup
\FRTmarkuptrue

\global\let\ifFRTmarkup\ifFRTmarkup
\gdef\FRTred{\ifFRTmarkup\color{black}\fi}
\gdef\FRTcut{\ifFRTmarkup\ifhmode\unskip\nobreak\hspace{.25em}\fi
  {\setlength{\fboxsep}{.6pt}\colorbox[gray]{.92}{\color{black}\ensuremath{\spadesuit}}}\fi}
\gdef\FRTtitle#1{\ifdefined\texorpdfstring
  \texorpdfstring{{\FRTred #1}}{#1}\else{\FRTred #1}\fi}
\section{Introduction}

Randomization has played a central role in statistics since the seminal work of \citet{fisher1935design} and served as a foundational principle across various fields, such as survey sampling, experimental design, and causal inference. \citet{fisher1935design} introduced the randomization test, grounding statistical inference in the physical act of randomization to assess scientific hypotheses. Under the framework of modern causal inference, \citet{rubin1980comment} revisited Fisher's randomization test (FRT) using the potential outcomes framework and formalized the null hypothesis considered by \citet{fisher1935design} as the sharp null hypothesis, also known as Fisher's null hypothesis. This hypothesis posits that the treatment has no causal effect on any individual in the population. An FRT uses the known treatment assignment mechanism to construct its reference distribution without specifying a probability model for the outcomes. Under the sharp null, all missing potential outcomes are known, so applying the same prespecified test statistic to every assignment gives finite-sample type~I error control \citep{Imbens_Rubin_2015}.

However, Fisher's sharp null hypothesis is often overly restrictive in practice.  In many trials, the scientific question is whether the average treatment effect is zero, even if treatment benefits some individuals and harms others.  Under the weak null \citep{neyman1923application} that the average treatment effect (ATE) is zero, the missing potential outcomes are no longer determined. FRTs based on general test statistics may fail to control Type I error under the weak null hypothesis \citep{ding2018randomization}. \citet{wu2021randomization} highlighted the critical role of studentization in testing the weak null hypothesis. Specifically, they established that the limiting sampling distribution of a suitably studentized quadratic test statistic is stochastically dominated by its limiting randomization distribution, thereby ensuring asymptotic type I error control. The importance of studentization has also been recognized in the broader literature on permutation tests \citep{chung2013exact}.

Although the validity of an FRT under the weak null hypothesis can be asymptotically guaranteed through appropriate studentization, its power may be limited when relevant baseline covariate information is ignored. A substantial body of literature on covariate adjustment in randomized clinical trials has demonstrated that appropriately incorporating \FirstPageEnd \noindent covariate information can improve the efficiency of ATE estimation \citep{Lin2013,guo2023generalized,Cohen2024noharmcali,gagnon2023precise,lu2025conditional}. This naturally raises the question of how covariate information can be flexibly incorporated into FRTs to enhance their statistical power. In this direction, \citet{rosenbaum2002covariance} and \citet{zhao2021covariate} studied covariate-adjusted FRTs with linear regression models. More recently, advances in machine learning have enabled the development of increasingly accurate prediction models, often characterized by highly complex, nonlinear structures and, in some cases, pre-training on large external datasets. A growing body of literature has explored leveraging predictions from such models to improve the efficiency of estimation and the power of statistical inference \citep{angelopoulos2023prediction,ji2026predictions,song2026demystifying,xu2026BKA}. These developments naturally motivate the use of machine-learning-based predictions to enhance the power of FRTs. However, incorporating such predictions into FRTs presents additional challenges. In particular, the complex and potentially data-adaptive nature of these predictions complicates the construction of test statistics and their studentization, as well as the characterization of their randomization distributions. A central question is therefore how to effectively leverage flexible machine-learning predictions to improve power while preserving the validity of FRTs under the weak null hypothesis.

In this paper, we {\FRTred study the properties of Fisher's} randomization tests based on augmented inverse probability weighted (AIPW) estimators \citep{Robins01091994} that incorporate general machine predictions under complete randomization. Our framework accommodates predictions learned from the trial, trained on external data, or obtained from pretrained models, subject to suitable regularity conditions.  Our contributions are threefold. First, we characterize both the sampling and the conditional randomization distributions of studentized AIPW statistics when predictions are held fixed across permutations.  {\FRTred We consider three common variance estimators. While all three yield asymptotically valid inference with a standard normal reference distribution, only one guarantees asymptotic type~I error control for the FRT under the weak null in general.}  Second, we develop two remedies {\FRTred for this discrepancy.}  The first proposal is minimum studentization, which uses the smaller of two conservative variance estimators for studentization and recomputes this minimum for each permutation. The second method, linear recalibration, keeps the base predictions fixed but refits arm-specific least-squares regressions for each assignment and uses the resulting predictions to recompute both the AIPW estimate and its standard error. We establish asymptotic validity under the weak null for {\FRTred both approaches without refitting the base prediction models. We also establish validity for a hybrid procedure that calibrates once and applies minimum studentization under each reassignment.} 
Third, we derive local power functions that clarify when reducing the sampling variance of the AIPW estimator or capturing treatment-effect heterogeneity translates into greater local power, and why the gains differ across studentization methods. These results establish power advantages of minimum studentization and linear recalibration. Moreover, simulations with externally trained prediction models illustrate the failure of conventional procedures and the power gains achievable with the proposed remedies.  {\FRTred A synthetic trial illustrates the potential power gain from using large language model (LLM) predictions.}

\section{AIPW estimation under complete randomization}
\subsection{Setup and notation}

{\FRTred Consider a sequence of finite populations of $N$ units with fixed
potential outcomes $Y_i(1),Y_i(0)$ and baseline covariates $X_i$.
Under complete randomization, the treatment assignment $Z=(Z_1,\ldots,Z_N)$ is uniform on
$\mathcal Z_N=\{w\in\{0,1\}^N:\sum_i w_i=N_1\}$, with $N_0=N-N_1$
and $p_{z,N}=N_z/N$ for $z=0,1$. Under the stable unit treatment
value assumption (no interference or multiple versions of treatment)
\citep{rubin1980comment}, the observed outcome is
$Y_i=Z_iY_i(1)+(1-Z_i)Y_i(0)$.
Write $\tau_i=Y_i(1)-Y_i(0)$ for the individual treatment effect
and $\tau_N=N^{-1}\sum_i\tau_i$ for the ATE. We test
$H_{0N}:\tau_N=0$.}

{\FRTred For arrays $a,b$ of length $N$, let $\|a\|_N^2=N^{-1}\sum_i a_i^2$.
Define the finite-population mean, variance and covariance by}

\begin{align*}
&M_N(a)=N^{-1}\sum_{i=1}^N a_i,\PNASonly{\\&} S_N^2(a)=(N-1)^{-1}\sum_{i=1}^N\{a_i-M_N(a)\}^2,\\
&S_N(a,b)=(N-1)^{-1}\sum_{i=1}^N(a_i-M_N(a))(b_i-M_N(b)).
\end{align*}

{\FRTred For an assignment $w\in\mathcal Z_N$, the mean and sample variance
in arm $z$ are}

\begin{align*}
&\widehat{M}_{z}(a;w)=\frac1{N_z}\sum_{i:w_i=z}a_i, \LayoutChoice{~~~~}{\\&}\widehat{S}_z^2(a;w)=(N_z-1)^{-1}\sum_{i:w_i=z}\{a_i-\widehat{M}_z(a;w)\}^2.
\end{align*}

{\FRTred For brevity, we write $\widehat M_z(a)$ in place of $\widehat M_z(a;Z)$.
For any two prediction arrays $h_1,h_0$ of length $N$, define}

\begin{equation}
\PNASonly{\begin{aligned}}\PNASonly{&}\widehat\tau(Y,w;h_1,h_0)=\frac1N\sum_{i=1}^N \LayoutChoice{\left}{\Bigg}[
\frac{w_i}{p_{1,N}}(Y_i-h_{1,i})\PNASonly{\\&\qquad{}}-
\frac{1-w_i}{p_{0,N}}(Y_i-h_{0,i})+h_{1,i}-h_{0,i}\LayoutChoice{\right}{\Bigg}].\PNASonly{\end{aligned}}
\label{eq:aipw}
\end{equation}

Let $\widehat m_{z,i}$ be a prediction for $Y_i(z)$. Predictions may be learned from the current trial, historical trials or observational study data. 
Then the AIPW estimator is $\widehat\tau=\widehat\tau( {Y}, {Z}; {\widehat m_1}, {\widehat m_0})$, where $\widehat m_z = (\widehat m_{z,1},...,\widehat m_{z,N}), z\in \{0,1\},$ is a vector of predictions.

{\FRTred We give four examples of how to obtain predictions.}

\begin{example}
    [Fitting classical statistical models] Predictions can be obtained by fitting outcome models separately within each treatment arm using the trial data. Common choices include linear regression, generalized linear models, and nonparametric methods such as isotonic regression. When the fitted residuals have mean zero within each arm, the AIPW estimator coincides with the generalized Oaxaca--Blinder estimator \citep{guo2023generalized}.

\end{example}

\begin{example}
    [Fitting machine learning models using conditional cross-fitting] A more flexible {\FRTred way to obtain} predictions is to fit machine learning models, such as {\FRTred random forests and neural networks,} using the trial data. Such models can be fitted using the trial data with conditional cross-fitting \citep{lu2025conditional}. This scenario is more suitable for {\FRTred a large trial, since estimates from a complex model are} typically unstable unless the sample size is large.
\end{example}

\begin{example}[Fitting flexible models using external data] Another approach to obtaining predictions is to fit flexible outcome models using external data. Suppose we have access to an external observational or trial dataset $\{(\widetilde{Y}_i,\widetilde{Z}_i,\widetilde{X}_i)\}_{i=1}^{\widetilde{N}}$. We can fit a prediction model $\widehat{m}_{1}(\cdot)$ using observations with $\widetilde{Z}_i=1$ and a separate model $\widehat{m}_{0}(\cdot)$ using observations with $\widetilde{Z}_i=0$. However, this approach may not always be feasible. For example, in a clinical trial evaluating a novel drug, external data on patients receiving the experimental treatment may be unavailable, making it difficult to construct $\widehat{m}_{1}(\cdot)$. Nevertheless, external data on patients receiving the control treatment may still be available, allowing us to obtain $\widehat{m}_{0}(\cdot)$.
\end{example}

\begin{example}[Zero-shot prediction]
Predictions can also be obtained from a pretrained large language model, without fitting or fine-tuning
the model on labeled data from the trial. For each participant,
one can provide the model with baseline covariates $X_i$,
a description of the outcome, and a specified treatment
condition $z$, and ask it to predict the outcome under that
condition. This produces predictions
$\widehat m_{z,i}=\mathcal A(X_i,z)$, where $\mathcal A$
denotes the pretrained model together with a prespecified
prompt, supporting information, and prediction procedure.  For the control arm, predictions may draw on existing
knowledge about disease progression and standard care.
For a treatment arm with a new experimental drug, predictions may involve
greater extrapolation, but may be informed by evidence about
drugs with similar mechanisms of action, available Phase I/II
results, and preclinical or pharmacological data.
Such information can be supplied in the prompt if it is not
already available to the pretrained model. In this case, the AI model, prompt, and supporting information should be
specified independently of the trial treatment assignments
and observed outcomes.
\end{example}

\subsection{Regularity conditions}

{\FRTred We impose the following conditions on the design and predictions.}

\begin{assumption}[Treatment proportions]
\label{assumption:treatment proportion}
$p_{1,N}\to p_1\in(0,1)$ and $p_{0,N}\to p_0=1-p_1$.
\end{assumption}

{\FRTred For each $z$, we assume there is a deterministic sequence of oracle predictions
$m_z=(m_{z,1},\ldots,m_{z,N})$ satisfying the next two conditions. The oracle predictions are fixed across treatment assignments and need not accurately predict each individual's potential outcome. For example, an arm-specific least-squares regression minimizes
squared error over units assigned to that arm. Its oracle counterpart
minimizes the same loss over all $N$ units using $Y_i(z)$, as if the potential outcomes \(Y_i(z)\) were observed for every unit.}

\begin{assumption}[Stability]
\label{assumption:stability}
{\FRTred For $z=0,1$, $\|\widehat m_z-m_z\|_N=o_p(1)$.}
\end{assumption}

{\FRTred Stability controls the average squared discrepancy between the
fitted and oracle predictions over all units. For predictions
trained on the trial, the discrepancy may itself depend on $Z$.}

\begin{assumption}[Vanishing error processes]
\label{assumption:Vanishing second-order reminder}
For $z=0,1$,
\[
\frac1{\sqrt N}\sum_{i=1}^N\left\{1-\frac{1\{Z_i=z\}}{p_{z,N}}\right\}
(\widehat m_{z,i}-m_{z,i})=o_p(1).
\]
\end{assumption}

{\FRTred To see the distinction, let $b_z=\widehat m_z-m_z$.
The left-hand side of Assumption~\ref{assumption:Vanishing second-order reminder}
is
\[
  \sqrt N\{M_N(b_z)-\widehat M_z(b_z)\}.
\]
Thus, the difference between the population and arm-specific means of the prediction error must be \(o_p(N^{-1/2})\).
This assumption ensures that replacing the oracle predictions
by their fitted counterparts does not affect the first-order
sampling distribution of the AIPW estimator.

When external predictions are independent of \(Z\), we may take \(m_z=\widehat m_z\) conditional on the external information.
Both conditions hold automatically. For internally fitted predictions, both
hold under suitable conditions for regression
estimators \citep{guo2023generalized,Cohen2024noharmcali} and
conditionally cross-fitted learners \citep{lu2025conditional}, see also Proposition S1.}
\begin{assumption}[Finite-population moments]
\label{assumption:moments} 
There is a constant $C<\infty$, independent of $N$, such that
\[
\PNASonly{\medmuskip=1.8mu\thickmuskip=3mu\thinmuskip=1.5mu }\frac1N\sum_{i=1}^N\left\{|Y_i(1)|^4+|Y_i(0)|^4+|m_{1,i}|^4+|m_{0,i}|^4 + \Vert X_i\Vert^4 \right\}\leq C.
\]
\end{assumption}

\begin{assumption}[Limiting means and variances] 
\label{assumption:limits of finite-population quantities} 

{\FRTred The finite-population mean vector and covariance matrix of $(Y_i(0),Y_i(1),X_i,m_{1,i}, m_{0,i})$ have limiting values. }
\end{assumption}

\subsection{Sampling distribution of the AIPW estimator}
Next, we study the sampling distribution of the AIPW estimator under the finite-population framework. {\FRTred For later use, define}
\LayoutChoice{%
\begin{alignat*}{3}
q_i &= p_{0,N}Y_i(1)+p_{1,N}Y_i(0),
&\qquad g_i &= p_{0,N}m_{1,i}+p_{1,N}m_{0,i},
&\qquad \widehat g_i &= p_{0,N}\widehat m_{1,i}+p_{1,N}\widehat m_{0,i},\\
r_i(z) &= Y_i(z)-g_i, & r_i &= r_i(Z_i), & \widehat r_i &= Y_i-\widehat g_i,\\
e_i(z) &= Y_i(z)-m_{z,i}, & e_i &= e_i(Z_i),
& \widehat e_i &= Y_i-Z_i\widehat m_{1,i}-(1-Z_i)\widehat m_{0,i},\\
\delta_i &= m_{1,i}-m_{0,i}, & \widehat{\delta}_i &= \widehat{m}_{1,i}-\widehat{m}_{0,i},
& \eta_i &= e_i(1)-e_i(0)=\tau_i-\delta_i \ .
\end{alignat*}%
}{%
\[
\begin{aligned}
q_i &= p_{0,N}Y_i(1)+p_{1,N}Y_i(0),\\
g_i &= p_{0,N}m_{1,i}+p_{1,N}m_{0,i},\quad \widehat g_i = p_{0,N}\widehat m_{1,i}+p_{1,N}\widehat m_{0,i},\\[2pt]
r_i(z) &= Y_i(z)-g_i,\quad r_i=r_i(Z_i),\quad \widehat r_i=Y_i-\widehat g_i,\\
e_i(z) &= Y_i(z)-m_{z,i},\quad e_i=e_i(Z_i),\\
\widehat e_i &= Y_i-Z_i\widehat m_{1,i}-(1-Z_i)\widehat m_{0,i},\\[2pt]
\delta_i &= m_{1,i}-m_{0,i},\quad \widehat\delta_i=\widehat m_{1,i}-\widehat m_{0,i},\\
\eta_i &= e_i(1)-e_i(0)=\tau_i-\delta_i.
\end{aligned}
\]%
}
Here $q_i-g_i$, $r_i$ and $e_i$ are three different residuals that will appear in three representations of the oracle AIPW estimator $\widehat{\tau}(Y,Z;m_1,m_0)$, given in {\FRTred Eqs.~\ref{rep1}--\ref{rep3}, each serving a different purpose. First,} Assumption \ref{assumption:Vanishing second-order reminder} implies $\widehat{\tau} = \widehat{\tau}(Y,Z;m_1,m_0) + o_p(1/\sqrt{N})${\FRTred . We therefore focus on the oracle AIPW estimator} $\widehat{\tau}(Y,Z;m_1,m_0)$.  {\FRTred The first representation isolates the sampling variability:}
\begin{equation}\label{rep1}
{\FRTred \widehat{\tau}(Y,Z;m_1,m_0)
 =\widehat M_1(q-g)-\widehat M_0(q-g)+\tau_N.}
\end{equation}
Here, $\tau_N$ remains the same for any possible assignment of $Z$.  {\FRTred Only the difference in arm means of $q-g$ varies with $Z$. This gives the sampling variance of} $\widehat{\tau}(Y,Z;m_1,m_0)$, which is
\[
V_N^2=\left(\frac1{N_1}+\frac1{N_0}\right)S_N^2(q-g) \ .
\]

We assume the limiting sampling variance of the AIPW estimator does not degenerate:
\begin{assumption}
    [Nondegenerate sampling variance] $NV_N^2\rightarrow v^2>0$.
    \label{assumption:Nondegenerate sampling variance}
\end{assumption}

The following result states the asymptotic limit of the AIPW estimator under the finite-population framework:

\begin{lemma}[AIPW sampling distribution]
\label{lemma: asymptotic property of AIPW}
Under Assumptions \ref{assumption:treatment proportion}--\ref{assumption:Nondegenerate sampling variance}, 
\[
\frac{\widehat\tau-\tau_N}{V_N}\rightsquigarrow N(0,1).
\]
Moreover, the variance of the oracle estimator $\widehat\tau(Y,Z;m_1,m_0)$ is exactly $V_N^2$, and $V_N^2$ also has the following representation:
\begin{equation*}
V_N^2=\frac{S_N^2(e(1))}{N_1}+\frac{S_N^2(e(0))}{N_0}-\frac{S_N^2(\eta)}N.
\end{equation*}
\end{lemma}

\subsection{Variance estimation and studentization for the AIPW estimator}\label{sec:2.4}

{\FRTred Eq.~\ref{rep1} cannot be used directly to estimate the variance because $q_i$ involves both potential outcomes for a subject.}  To motivate the variance {\FRTred estimators, we consider} two additional representations.  We can rewrite

\begin{align}
    \widehat{\tau}(Y,Z;m_1,m_0)
    &{\FRTred {}= \widehat M_1(r)-\widehat M_0(r).} \label{rep2}
\end{align}
The AIPW estimator is therefore {\FRTred a difference-in-means estimator. Instead of the difference in sample means of $Y_i$} as in the unadjusted estimator, {\FRTred we use the difference in sample means of the common residuals} $r_i = Y_i - (p_{0,N}m_{1,i}+p_{1,N}m_{0,i})$. {\FRTred Variance estimation for the difference in means} has been well studied. Here we use a robust variance estimator $\widehat{S}_{\mathrm{CR},N}^2$, along with its population target ${S}_{\mathrm{CR},N}^2$:
\begin{align*}
    \widehat{S}_{\mathrm{CR},N}^2&=\frac{\widehat{S}_1^2( \widehat{r};Z)}{N_1}
                  +\frac{\widehat{S}_0^2( \widehat{r};Z)}{N_0},\LayoutChoice{\qquad}{\\} S_{\mathrm{CR},N}^2\PNASonly{&}=\frac{S_N^2(r(1))}{N_1}+\frac{S_N^2(r(0))}{N_0}.
\end{align*}
{\FRTred This variance estimator has a long history.} In the classical {\FRTred two-sample $t$-test problem with unequal variances}, \citet{welch1947generalization} proposed to use this variance estimator. {\FRTred More recently, \citet{chung2013exact} used} this variance estimator for studentized permutation inference under a superpopulation framework. {\FRTred Hence we refer to this variance estimator as} the CR variance estimator in this paper.

An alternative representation of the oracle AIPW estimator is
\begin{align}
    \widehat{\tau}(Y,Z;m_1,m_0)&{\FRTred {}=\widehat M_1(e)-\widehat M_0(e)+M_N(\delta).} \label{rep3}
\end{align}
{\FRTred The last term, $M_N(\delta)$, does not vary with $Z$ and therefore contributes no sampling variance. Another variance estimator, denoted by} $\widehat{S}_{\mathrm{GB},N}^2$, {\FRTred and its population target} ${S}_{\mathrm{GB},N}^2$ can be written as
\begin{align*}
    \widehat{S}_{\mathrm{GB},N}^2&=\frac{\widehat{S}_1^2( \widehat{e};Z)}{N_1}
                  +\frac{\widehat{S}_0^2( \widehat{e};Z)}{N_0},\LayoutChoice{\qquad}{\\} S_{\mathrm{GB},N}^2\PNASonly{&}=\frac{S_N^2(e(1))}{N_1}+\frac{S_N^2(e(0))}{N_0}.
\end{align*}
This variance estimator with a general prediction model {\FRTred was used by \citet{guo2023generalized}, hence we call it the GB variance estimator.} We can show that \begin{equation*}
V_N^2=S^2_{\mathrm{CR},N}-\frac{S_N^2(\tau)}N= S^2_{\mathrm{GB},N}-\frac{S_N^2(\eta)}N,
\end{equation*}
{\FRTred so both population targets are at least as large as the sampling variance.}

We further define the {\FRTred studentized AIPW statistics based on these} two different variance estimators:
\begin{align*}
    T_{\mathrm{CR},N}=\widehat\tau/\widehat S_{\mathrm{CR},N},\qquad
T_{\mathrm{GB},N}=\widehat\tau/\widehat S_{\mathrm{GB},N}.
\end{align*}

The formal {\FRTred properties of the two variance estimators} and their corresponding studentized statistics are summarized in the following lemma:

\begin{lemma}[Consistency and conservativeness]
\label{lemma:variance-consistency}
{\FRTred Under Assumptions~\ref{assumption:treatment proportion}--\ref{assumption:Nondegenerate sampling variance}:}
\begin{enumerate}
    \item  For $a\in\{\mathrm{CR},\mathrm{GB}\}$, 
    \[N(\widehat S_{a,N}^2-S_{a,N}^2)=o_p(1),~~~~
\widehat S_{a,N}^2/S_{a,N}^2\xrightarrow{p}1. \]
\item 
Write $s^2_a=\lim_N NS_{a,N}^2$,$v^2=\lim_N NV_{N}^2$  and $c^2_a=v^2/s^2_a\in(0,1]$. Under $H_{0N}$, 
\[T_{a,N}\rightsquigarrow N(0,c^2_a).
\]
\item The exact comparison of population targets is
\begin{equation}
S_{\mathrm{CR},N}^2-S_{\mathrm{GB},N}^2
=\frac{2S_N(\tau,\delta)-S_N^2(\delta)}N.
\label{eq:variance-order}
\end{equation}
\end{enumerate}
\end{lemma}

According to Lemma \ref{lemma:variance-consistency}, to test the weak null hypothesis, one can use {\FRTred the studentized test statistics} $T_{\text{CR},N}$ and $T_{\text{GB},N}$ and {\FRTred compare each statistic} with the standard normal quantiles $z_{\alpha/2}$ and $z_{1-\alpha/2}$. Since the limiting distributions of $T_{\text{CR},N}$ and $T_{\text{GB},N}$ are normal distributions with variance at most $1$, {\FRTred the tests based on} normal quantiles {\FRTred have asymptotic type~I error at most $\alpha$.  As we show in Section \ref{sec:3}, this guarantee does not necessarily
extend to tests using permutation critical values.} 

The conservativeness of {\FRTred these two tests} depends on the variance ratios $\lim_{N\rightarrow \infty}{\frac{V^2_N}{S^2_{a,N}}}$, $a\in \{\text{CR},\text{GB}\}.$ For the CR studentized test statistic, the variance ratio can be written as $1-\lim_{N\rightarrow \infty} \frac{S_N^2(\tau)/N}{S^2_{\mathrm{CR},N}}$, since ${S^2_{\mathrm{CR},N}}=V^2_N+S_N^2(\tau)/N$. Note that $S_N^2(\tau)/N$ depends only on treatment heterogeneity, and $V^2_N$ will be smaller when the averaged prediction $g$ is a good predictor for the averaged potential outcome {\FRTred $q$. Thus, for a fixed positive heterogeneity term, improving precision makes the CR test more conservative.} However, for the GB studentization, the variance ratio is $1-\lim_{N\rightarrow \infty} \frac{S_N^2(\eta)/N}{S^2_{\mathrm{GB},N}}$. {\FRTred When $S_N^2(\eta)/N$ is small relative to $S^2_{\mathrm{GB},N}$,} the variance ratio will be close to $1$ and the test will be less conservative. {\FRTred By Eq.~\ref{eq:variance-order}, the GB target is smaller precisely when $2S_N(\tau,\delta)>S_N^2(\delta)$.}

Lemma \ref{lemma:variance-consistency} also implies that if $\delta_i = 0$, {\FRTred the GB and CR variance targets coincide. The estimated standard errors are identical if the same fitted prediction is used in both arms.}

 Under the superpopulation framework, the efficient influence function (EIF) based variance estimator is commonly used, which is defined as follows:
\begin{align*}
\PNASonly{&}\widehat{S}^2_{\text{EIF},N}=\frac{1}{N(N-1)}\sum_{i=1}^N \LayoutChoice{\left}{\Bigg}[
\frac{Z_i}{p_{1,N}}(Y_i-\widehat{m}_{1,i})\PNASonly{\\&\qquad{}}-
\frac{1-Z_i}{p_{0,N}}(Y_i-\widehat{m}_{0,i})+\widehat{m}_{1,i}-\widehat{m}_{0,i}-\widehat{\tau}\LayoutChoice{\right}{\Bigg}]^2.
\end{align*}

We are able to show its population target is
\begin{align*}
\PNASonly{&}    S_{\mathrm{EIF},N}^{2}
=\frac{1}{N-1}
\LayoutChoice{\left}{\Bigg}[
\frac{M_N(e(1)^2)}{p_{1,N}}
+\frac{M_N(e(0)^2)}{p_{0,N}}
\PNASonly{\\&\qquad{}}+2M_N\{\delta(e(1)-e(0))\}
+M_N(\delta^2)-\tau_N^2
\LayoutChoice{\right}{\Bigg}].
\end{align*}

The formal results of the EIF variance studentization are summarized as follows:
\begin{proposition}
\label{prop:variance}
    Under Assumptions \ref{assumption:treatment proportion}--\ref{assumption:Nondegenerate sampling variance},
    $N(\widehat S_{\mathrm{EIF},N}^2-S_{\mathrm{EIF},N}^2)=o_p(1),
\widehat S_{\mathrm{EIF},N}^2/S_{\mathrm{EIF},N}^2\xrightarrow{p}1.$ 
Write $s^2_{\mathrm{EIF}}=\lim_N NS_{\mathrm{EIF},N}^2$. 
\begin{align*}
\PNASonly{&}N(S_{\mathrm{EIF},N}^2-S_{\mathrm{CR},N}^2)
\PNASonly{\\&\qquad}=
\frac{N}{N-1}
\frac{\{p_{0,N}M_N(e(1))+p_{1,N}M_N(e(0))\}^2}
{p_{1,N}p_{0,N}}
\geq0.
\end{align*}
Furthermore, $(\widehat\tau-\tau_N)/\widehat S_{\mathrm{EIF},N}\rightsquigarrow N(0,c_{\mathrm{EIF}}^2)$, where
$c_{\mathrm{EIF}}^2=v^2/s_{\mathrm{EIF}}^2\leq1$.
\end{proposition}

{\FRTred In the finite-population framework, the EIF-based variance estimator} is {\FRTred asymptotically} at least as conservative as $\widehat{S}^2_{\mathrm{CR},N}$ in the sense that its population target, $S_{\text{EIF},N}^2$, is always at least as great as $S^2_{\mathrm{CR},N}$. {\FRTred Write $T_{\mathrm{EIF},N}=\widehat\tau/\widehat S_{\mathrm{EIF},N}$. The variance comparison gives no reason to prefer EIF over CR in practice.}

\section{Randomization inference with frozen predictions}\label{sec:3}
In this section, we study the FRTs based on the GB, CR, and EIF studentized test statistics defined in the previous section, with predictions held fixed across permutations.
\subsection{\FRTtitle{Test construction}}
\label{subsec: set up of FRTs}
{\FRTred Let $\mathcal F_N$ contain the observed data, fitted predictions
and any auxiliary fitting randomness. Conditional on $\mathcal F_N$,
draw $Z^\pi$ uniformly from $\mathcal Z_N$. Hold $Y,\widehat m_1,\widehat m_0$
fixed and replace $Z$ by $Z^\pi$ in both the estimator and its standard
error. Write
$\Delta_\pi a=\widehat M_1(a;Z^\pi)-\widehat M_0(a;Z^\pi)$.
Then}
\begin{align*}
&\widehat\tau^\pi=\widehat\tau(Y,Z^\pi;\widehat m_1,\widehat m_0){\FRTred {}=\Delta_\pi\widehat r,}\\
&(\widehat S_{\mathrm{CR},N}^{\pi})^2
=\frac{\widehat{S}_1^2( \widehat{r};Z^\pi)}{N_1}
                  +\frac{\widehat{S}_0^2( \widehat{r};Z^\pi)}{N_0},\\
&(\widehat S_{\mathrm{GB},N}^{\pi})^2
=
\frac{\widehat S_1^2(Y-\widehat m_1;Z^\pi)}{N_1}
+
\frac{\widehat S_0^2(Y-\widehat m_0;Z^\pi)}{N_0},\\
&(\widehat{S}^\pi_{\text{EIF},N})^2=\frac{1}{N(N-1)}\sum_{i=1}^N \LayoutChoice{\left}{\Bigg}[
\frac{Z^\pi_{i}}{p_{1,N}}(Y_i-\widehat{m}_{1,i})\PNASonly{\\&\quad{}}-
\frac{1-Z^\pi_{i}}{p_{0,N}}(Y_i-\widehat{m}_{0,i})+\widehat{m}_{1,i}-\widehat{m}_{0,i}-\widehat{\tau}^\pi\LayoutChoice{\right}{\Bigg}]^2,\\
&T_{a,N}^\pi=\widehat\tau^\pi/\widehat S_{a,N}^\pi,
a\in\{\mathrm{CR},\mathrm{GB},\mathrm{EIF}\}.
\end{align*}
{\FRTred The two-sided randomization $p$-value is}
\begin{equation}
p_{a,N}=P_\pi(|T_{a,N}^\pi|\geq |T_{a,N}|\mid\mathcal F_N).%
\label{eq:pvalue}
\end{equation}
{\FRTred Reject the null if $p_{a,N}\le\alpha$. When enumerating all permutations is infeasible,
we use $B$ independent reassignments and the Monte Carlo $p$-value
$\{1+\sum_{b=1}^B 1\{|T_{a,N}^{\pi_b}|\ge|T_{a,N}|\}\}/(B+1)$. The asymptotic results below also hold for Monte Carlo
$p$-values when $B\to\infty$ as $N\to\infty$.

\subsection{Conditional permutation distributions}
{\FRTred In repeated experiments, $Z$ determines whether $Y_i(1)$ or
$Y_i(0)$ is observed. In contrast, conditional on $\mathcal F_N$,
$Z^\pi$ only splits the realized $\widehat r$ into two arms.
Consequently, $\widehat\tau^\pi$ has conditional mean zero even if
the two potential residual arrays have different population means.
The conditional means of the squared standard errors are
$D_{a,N}^2=E_\pi\{(\widehat S_{a,N}^\pi)^2\mid\mathcal F_N\}$:}

\[
D_{\text{CR},N}^2:
=\left(\frac1{N_1}+\frac1{N_0}\right)S_N^2(\widehat r),
\]
\begin{align*}
&D_{\text{GB},N}^2:=\frac{S_N^2(Y-\widehat m_1)}{N_1}
             +\frac{S_N^2(Y-\widehat m_0)}{N_0}\PNASonly{\\&\qquad}=D_{\mathrm{CR},N}^2+\frac{S^2_N(\widehat{\delta})}{N},\\
&D_{\text{EIF},N}^2:=\frac{1}{N-1} \left\{ \frac{M_N(\widehat r^2)}{p_{1,N}p_{0,N}} -D_{\mathrm{CR},N}^2 \right\},\\
&\rho_N^2:=D_{\text{CR},N}^2/D_{\text{GB},N}^2, \qquad \rho_{\text{EIF},N}^2:=D_{\text{CR},N}^2/D_{\text{EIF},N}^2.
\end{align*}

Conditional on $\mathcal F_N$, $\widehat\tau^\pi=\Delta_\pi\widehat r$
is a difference in means obtained by randomly partitioning a single
fixed array $\widehat r$. Hence,
\[
\operatorname{Var}_\pi(\widehat\tau^\pi\mid\mathcal F_N)
=(N_1^{-1}+N_0^{-1})S_N^2(\widehat r)
=D_{\mathrm{CR},N}^2.
\]
In contrast, GB studentization uses two distinct residual arrays,
\[
Y-\widehat m_1=\widehat r-p_{1,N}\widehat\delta,\qquad
Y-\widehat m_0=\widehat r+p_{0,N}\widehat\delta.
\]
In the weighted sum of their variances, the covariance terms
cancel because $p_{z,N}/N_z=1/N$, leaving an additional
$S_N^2(\widehat\delta)/N$. Thus, $D_{\mathrm{GB},N}^2$
overestimates the conditional variance of $\widehat\tau^\pi$
whenever the predicted treatment effects vary across units.

To describe the limits of $ND_{a,N}^2$, define the mixture variance
for two deterministic arrays $a(1),a(0)$ by}
\[
\PNASonly{\begin{aligned}}\PNASonly{&}S^2_{\mathrm{mix},N}(a(1),a(0))= \LayoutChoice{\left}{\Bigg}[\sum_zp_{z,N}M_N(a(z)^2)\PNASonly{\\&\qquad\qquad{}}-\left[\sum_zp_{z,N}M_N(a(z))\right]^2\LayoutChoice{\right}{\Bigg}].\PNASonly{\end{aligned}}
\]
{\FRTred  This is the variance obtained
by drawing a unit $i$ uniformly, drawing $z$ independently with
probability $p_{z,N}$, and recording $a_i(z)$. The weights describe which potential
outcomes the original assignment reveals. For example,
$S_N^2(\widehat r)=S^2_{\mathrm{mix},N}(r(1),r(0))+o_p(1)$, since the
first two empirical moments of the observed residuals approach
the corresponding mixture moments. The resulting limits are}
\begin{align*}
d_{\text{CR}}^2&=\lim_{N\rightarrow \infty}\left(p_{1,N}^{-1}+p_{0,N}^{-1}\right)
           S^2_{\mathrm{mix},N}(r(1),r(0)),\\
d_{\text{GB}}^2&=\lim_{N\rightarrow \infty}\sum_{z=0}^1p_{z,N}^{-1}
           S^2_{\mathrm{mix},N}((Y(1)-m_z),(Y(0)-m_z)),\\
d_{\text{EIF}}^2&=d_{\text{CR}}^2+\lim_{N\rightarrow\infty}\frac{(p_{1,N}M_N(r(1))+p_{0,N}M_N(r(0)))^2}{p_{1,N}p_{0,N}}.
\end{align*}

\begin{theorem}[Permutation limits]
\label{thm:permutation}
Under Assumptions \ref{assumption:treatment proportion}--\ref{assumption:Nondegenerate sampling variance},
$ND_{\text{a},N}^2\xrightarrow{p}d_{\text{a}}^2$ for $a\in \{\mathrm{CR,GB,EIF}\}$, and
\begin{align*}
    &\rho_N^2\xrightarrow{p}\rho^2=\frac{d_{\mathrm{CR}}^2}{d_{\mathrm{CR}}^2+\lim_{N\rightarrow \infty}S_N^2(\delta)}\in(0,1],\\
    &\rho_{\mathrm{EIF,}N}^2\xrightarrow{p}\rho_{\mathrm{EIF}}^2=\frac{d_{\mathrm{CR}}^2}{d^2_{\mathrm{EIF}}}\in(0,1].
\end{align*}
Furthermore,
\begin{align*}
&\sup_t\left|P_\pi(T_{\mathrm{CR},N}^\pi\leq t\mid\mathcal F_N)-\Phi(t)\right|\xrightarrow{p}0,\\
&\sup_t\left|P_\pi(T_{\mathrm{GB},N}^\pi\leq t\mid\mathcal F_N)-\Phi(t/\rho)\right|\xrightarrow{p}0,\\
&\sup_t\left|P_\pi(T_{\mathrm{EIF},N}^\pi\leq t\mid\mathcal F_N)-\Phi(t/\rho_{\mathrm{EIF}})\right|\xrightarrow{p}0.
\end{align*}
\end{theorem}

For a two-sided test, the limiting critical value depends on
the scale of the permutation distribution, which may differ
from that of the sampling distribution. For example, the GB
test has limiting critical value $q_\alpha\rho$, where
$q_\alpha=\Phi^{-1}(1-\alpha/2)$, whereas the observed
statistic has limiting standard deviation $c_{\mathrm{GB}}$
under the weak null. The relative scales of the two
distributions therefore determine the limiting rejection
probability.

\begin{corollary}[Weak-null rejection probabilities]
\label{cor:weak-null}
Under the conditions of Theorem \ref{thm:permutation} and $H_{0N}$, for $0<\alpha<1$ and $q_\alpha=\Phi^{-1}(1-\alpha/2)$,
\begin{align*}
&\lim_{N\rightarrow \infty }P( p_{\mathrm{CR},N}\leq\alpha)
 =2(1-\Phi(q_\alpha/{c_{\mathrm{CR}}}))\leq\alpha,\\
&\lim_{N\rightarrow \infty } P( p_{\mathrm{GB},N}\leq\alpha)
 =2(1-\Phi(q_\alpha\rho/{c_{\mathrm{GB}}})),\\
 &\lim_{N\rightarrow \infty } P( p_{\mathrm{EIF},N}\leq\alpha)
 =2(1-\Phi(q_\alpha\rho_{\mathrm{EIF}}/{c_{\mathrm{EIF}}})).
\end{align*}
\end{corollary}

Since $c_{\mathrm{CR}}^2\le 1$, the FRT based on CR studentization
asymptotically controls type~I error, although it can be overly
conservative in the presence of substantial treatment-effect
heterogeneity, as discussed in Section \ref{sec:2.4}. In contrast, the FRTs
based on GB and EIF studentization are asymptotically anti-conservative whenever
$c_{\mathrm{GB}}>\rho$ and $c_{\mathrm{EIF}}>\rho_{\mathrm{EIF}}$,
respectively. Thus, a standard error that yields asymptotically valid
inference using a standard normal reference distribution can nevertheless
produce an overly narrow permutation distribution and
inflate type~I error.

For GB studentization, this failure can occur even when
individual treatment effects are perfectly predicted.  Suppose
$Y_i(z)=m_{z,i}+e_i$ for $z=0,1$, yielding $\delta_i=\tau_i$ and $\eta_i=0$.
Consequently, $c_{\mathrm{GB}}^2=1$, and the observed GB studentized
statistic is asymptotically standard normal under the weak null.
Under permutation, however, the arm-specific
predictions are no longer matched to the treatment
conditions under which the outcomes were observed. Suppose $S_N(e,\tau)\to0$, $S_N^2(e)\to\sigma_e^2>0$ and
$S_N^2(\tau)\to\sigma_\tau^2>0$. Since
$r_i(1)=e_i+p_{1,N}\tau_i$ and
$r_i(0)=e_i-p_{0,N}\tau_i$, Theorem~1 gives
$$
\rho^2
=\frac{\sigma_e^2+(p_1^3+p_0^3)\sigma_\tau^2}
{\sigma_e^2+(p_1^2+p_0^2)\sigma_\tau^2}<1.
$$
Thus, the permutation reference distribution is more concentrated
than the sampling distribution of the observed statistic.
For example, under balanced allocation, if
$\sigma_e^2\ll\sigma_\tau^2$, then $\rho^2\approx 1/2$.
By Corollary~1, a nominal two-sided $5\%$ test then has an
asymptotic type~I error rate of approximately $2\{1-\Phi(1.96/\sqrt{2})\}\approx 16.6\%,$ 
more than three times the nominal level.

{\FRTred Under balanced allocation, EIF and CR can give different numerical
values of the statistic yet identical randomization $p$-values.
Indeed, both squared statistics are increasing functions of
$(\widehat\tau^\pi)^2$ with the other terms fixed across
reassignments.}

\begin{proposition}\label{prop2}
Suppose $N_1=N_0=N/2\ge2$. For every  permutation $\pi$
\begin{align*}
    &(T^\pi_{\mathrm{EIF},N})^2=\frac{(N-1)\,\hat\tau(Y,Z^\pi;\hat m_1,\hat m_0)^2}
{4M_N(\hat r^{\,2})-\hat\tau(Y,Z^\pi;\hat m_1,\hat m_0)^2},\\
&(T^\pi_{\mathrm{CR},N})^2=\frac{(N-2)\,\hat\tau(Y,Z^\pi;\hat m_1,\hat m_0)^2}
{4M_N\{(\hat r-M_N(\hat r))^2\}-\hat\tau(Y,Z^\pi;\hat m_1,\hat m_0)^2}.
\end{align*}
Consequently, for any two permutations $\pi_1,\pi_2$,
\[
\PNASonly{\begin{aligned}}\PNASonly{&}|T^{\pi_1}_{\mathrm{EIF},N}|\ge|T^{\pi_2}_{\mathrm{EIF},N}|
\PNASonly{\\&}\iff|T^{\pi_1}_{\mathrm{CR},N}|\ge|T^{\pi_2}_{\mathrm{CR},N}|
\PNASonly{\\&}\iff|\hat\tau(Y,Z^{\pi_1};\hat m_1,\hat m_0)|\ge|\hat\tau(Y,Z^{\pi_2};\hat m_1,\hat m_0)|,\PNASonly{\end{aligned}}
\]
and $p_{\mathrm{EIF},N}=p_{\mathrm{CR},N}$.
\end{proposition}

\section{Remedies for FRTs based on the AIPW estimator}
{\FRTred CR can be overly conservative, whereas GB with frozen arm-specific prediction can be anti-conservative.
We consider two remedies and their combination.}
\subsection{FRTs with minimum studentization}
\label{subsec:minimum studentization}
{\FRTred For the observed assignment and each reassignment, use the smaller
of the CR and GB standard errors. For the observed assignment,
\[
 \widehat S_{\min,N}=\min\{\widehat S_{\mathrm{CR},N},
 \widehat S_{\mathrm{GB},N}\},\qquad
 T_{\min,N}=\widehat\tau/\widehat S_{\min,N}.
\]
By Lemma~\ref{lemma:variance-consistency} and continuity of the
minimum,
\[
 N\widehat S_{\min,N}^2\xrightarrow{p}
 \min\{s_{\mathrm{CR}}^2,s_{\mathrm{GB}}^2\}\ge v^2.
\]
Both limits bound the same sampling variance, so taking the
smaller one preserves that bound.}
\begin{proposition}
\label{prop:mininal}
{\FRTred Under Assumptions~\ref{assumption:treatment proportion}--\ref{assumption:Nondegenerate sampling variance},
$(\widehat\tau-\tau_N)/\widehat S_{\min,N}\rightsquigarrow N(0,c_{\min}^2)$,
where $c_{\min}^2=\max\{c_{\mathrm{CR}}^2,c_{\mathrm{GB}}^2\}\le1$.}
\end{proposition}

{\FRTred By Eq.~\ref{eq:variance-order}, GB has the smaller sampling target
when the predicted contrast explains enough treatment-effect
variation. Under permutation the ordering of the targets is fixed:
\[
 D_{\mathrm{GB},N}^2-D_{\mathrm{CR},N}^2
 =S_N^2(\widehat\delta)/N\ge0.
\]
Hence, writing $\widehat S_{\min,N}^\pi$ for the
smaller of the two permuted standard errors, we have by Eq.~S14
\[
 (\widehat S_{\min,N}^\pi)^2
 =D_{\mathrm{CR},N}^2+o_{P_\pi}(N^{-1})
\]
in probability. Intuitively, minimum studentization can exploit the smaller GB standard error for the observed statistic while preserving the asymptotically standard normal permutation distribution of the CR statistic.}
\begin{corollary}
\label{corollary:minimal}
Under the conditions of Theorem \ref{thm:permutation}
    \begin{align*}        \sup_t\left|P_\pi(T_{\mathrm{min},N}^\pi\leq t\mid\mathcal F_N)-\Phi(t)\right|&\xrightarrow{p}0.
    \end{align*}
    Let $p_{\mathrm{\min},N}
=
P_\pi\left(
|T_{\mathrm{\min},N}^\pi|
\ge |T_{\mathrm{\min},N}|
\mid\mathcal F_N
\right).$ Under $H_{0N}:\tau_N=0$, for $\alpha\in(0,1)$, let $q_\alpha=\Phi^{-1}(1-\alpha/2)$,
\[
\lim_{N\to\infty}
P(p_{\mathrm{\min},N}\le\alpha)
=
2\left\{
1-\Phi\left(
\frac{q_\alpha}{c_{\mathrm{\min}}}
\right)
\right\}
\le\alpha.
\]
\end{corollary}

{\FRTred In the perfect treatment-effect prediction example following
Corollary~\ref{cor:weak-null}, $c_{\min}=c_{\mathrm{GB}}=1$.
Minimum studentization retains the observed GB limit but restores
a standard normal reference, reducing the limiting rejection
probability from approximately $16.6\%$ to $5\%$ in that example.
Under the sharp null, the test also controls type~I error in finite
samples when the predictions are invariant to reassignment.}

\subsection{Permutation tests with linear recalibration}
\label{subsec:linear calibration}
{\FRTred Linear recalibration changes both the estimated difference and its standard
error. Let $\widehat L_i\in\mathbb R^K$ consist of selected components
of $(\widehat m_{1,i},\widehat m_{0,i},X_i)$ and let $L_i$ contain
the corresponding oracle values. Within each original treatment arm}
$z\in\{0,1\}$, regress $Y_i$ on an intercept and $\widehat L_i$
by OLS, giving $\widehat f_{z,i}
=
\widehat a_z+\widehat b_z^T\widehat L_i.$
Define the calibrated estimator as $\widehat\tau_{\mathrm{cal}}
=
\widehat\tau(Y,Z;\widehat f_1,\widehat f_0).$ The fitted intercepts make the within-arm residual means zero.
Consequently, $\widehat\tau_{\mathrm{cal}}
=
M_N(\widehat f_1-\widehat f_0),$ so the estimator coincides with the generalized Oaxaca--Blinder
estimator
\citep{guo2023generalized,Cohen2024noharmcali}.
It also coincides with the fully interacted regression-adjustment estimator
of \citet{Lin2013}, with $\widehat L_i$ as the covariate vector.

This formulation accommodates both distinct and common base
predictions. For example, $\widehat L_i$ may contain
$(\widehat m_{1,i},\widehat m_{0,i})^T$ together with additional
covariates. When
$\widehat m_{1,i}=\widehat m_{0,i}=\widehat m_i$,
the common prediction enters only once and redundant coordinates are omitted.
In either case, the calibration coefficients remain
arm-specific, allowing the additional features to capture
treatment-effect modification.

Write $\widehat g_{\mathrm{cal}}
=
p_{0,N}\widehat f_1+p_{1,N}\widehat f_0.$ We consider the CR and GB variance estimators
\begin{align*}
\widehat S_{\mathrm{cal,CR},N}^2
&=
\frac{
\widehat S_1^2(Y-\widehat g_{\mathrm{cal}};Z)
}{N_1}
+
\frac{
\widehat S_0^2(Y-\widehat g_{\mathrm{cal}};Z)
}{N_0},\\
\widehat S_{\mathrm{cal,GB},N}^2
&=
\frac{\widehat S_1^2(Y-\widehat f_1;Z)}{N_1}
+
\frac{\widehat S_0^2(Y-\widehat f_0;Z)}{N_0},
\end{align*}
and the corresponding studentized statistics
\[
T_{\mathrm{cal},a,N}
=
\frac{\widehat\tau_{\mathrm{cal}}}
{\widehat S_{\mathrm{cal},a,N}},
a\in\{\mathrm{CR},\mathrm{GB}\}.
\]

\begin{assumption}[Calibration features and variance]
\label{assumption:calibration}
Suppose $S_N(L,L)\longrightarrow\Sigma_L$,
where 
$\Sigma_L\succ0$. Define the calibration space
\[
\mathcal L_N
=
\left\{
(a+b^TL_i)_{i=1}^N:
a\in\mathbb R,\ b\in\mathbb R^K
\right\},
\]
and assume $m_1,m_0\in\mathcal L_N$.
Let $f_{z,i}=a_{z,N}+b_{z,N}^TL_i$ be the finite-population best linear projection of $Y_i(z)$ onto
an intercept and $L_i$.
Denote $\epsilon_i(z)=Y_i(z)-f_{z,i},
\eta_{\mathrm{cal},i}
=
\epsilon_i(1)-\epsilon_i(0)$, and $g_{cal,i}=p_{0,N}f_{1,i}+p_{1,N}f_{0,i}$.
We assume $NV_{\mathrm{cal},N}^2
\longrightarrow v_{\mathrm{cal}}^2>0,$ where
\[
\PNASonly{\begin{aligned}}V_{\mathrm{cal},N}^2
\PNASonly{&}=\left(\frac1{N_1}+\frac1{N_0}\right)S_N^2(q-g_{cal})\PNASonly{\\&}=
\frac{S_N^2(\epsilon(1))}{N_1}
+
\frac{S_N^2(\epsilon(0))}{N_0}
-
\frac{S_N^2(\eta_{\mathrm{cal}})}N.\PNASonly{\end{aligned}}
\]
\end{assumption}
{\FRTred The calibrated analogue of Eq.~\ref{rep1} is}
\[
{\FRTred \widehat{\tau}_{\mathrm{cal}}-\tau_N=
 \widehat M_1(q-g_{\mathrm{cal}})-\widehat M_0(q-g_{\mathrm{cal}})
 +o_p(N^{-1/2}),}
\]
{\FRTred where the leading term has exact design variance $V_{\mathrm{cal},N}^2$.}

{\FRTred The span condition $m_1,m_0\in\mathcal L_N$ ensures that
calibration retains the original adjustment $g$. Let
$P_{\mathcal L_N}$ denote least-squares projection onto this space.
Since the two oracle regressions use the same features, linearity
of projection gives
\begin{align*}
 g_{\mathrm{cal}}&=P_{\mathcal L_N}q,\qquad
 f_1-f_0=P_{\mathcal L_N}\tau,\qquad
 \eta_{\mathrm{cal}}=(I-P_{\mathcal L_N})\tau.
\end{align*}
The first projection determines the sampling variance of
the calibrated estimator, whereas the last determines the
unexplained treatment-effect heterogeneity and hence the
gap between the GB variance target and the sampling variance.}

The oracle variance targets are

\begin{align*}
S_{\mathrm{cal,CR},N}^2
&=
\frac{S_N^2(Y(1)-g_{\mathrm{cal}})}{N_1}
+
\frac{S_N^2(Y(0)-g_{\mathrm{cal}})}{N_0}\PNASonly{\\&}=
V_{\mathrm{cal},N}^2+\frac{S_N^2(\tau)}N,\\
S_{\mathrm{cal,GB},N}^2
&=
\frac{S_N^2(\epsilon(1))}{N_1}
+
\frac{S_N^2(\epsilon(0))}{N_0}=
V_{\mathrm{cal},N}^2
+\frac{S_N^2(\eta_{\mathrm{cal}})}N.
\end{align*}
Since $\eta_{\mathrm{cal}}=(I-P_{\mathcal L_N})\tau$, enlarging the calibration space reduces the gap between
the GB variance target and the actual sampling variance
whenever the additional features explain treatment-effect
heterogeneity beyond the original calibration space.
This reduction can occur even when the actual sampling
variance is unchanged.

\begin{theorem}[Properties of the calibrated AIPW estimator]
\label{theorem: cali AIPW}
Under Assumptions
\ref{assumption:treatment proportion}--%
\ref{assumption:calibration}, the following results hold.
\begin{enumerate}[label=(\roman*)]
\item The estimator is asymptotically normal:
\[
\frac{\widehat\tau_{\mathrm{cal}}-\tau_N}
{V_{\mathrm{cal},N}}
\rightsquigarrow N(0,1).
\]

\item For $a\in\{\mathrm{CR},\mathrm{GB}\}$,
\[
N\left(
\widehat S_{\mathrm{cal},a,N}^2
-
S_{\mathrm{cal},a,N}^2
\right)=o_p(1).
\]

\item Let $s_{\mathrm{cal},a}^2
=
\lim_{N\to\infty}NS_{\mathrm{cal},a,N}^2,
c_{\mathrm{cal},a}^2
=
\frac{v_{\mathrm{cal}}^2}
{s_{\mathrm{cal},a}^2}
\in(0,1].$ Then
\[
\frac{\widehat\tau_{\mathrm{cal}}-\tau_N}
{\widehat S_{\mathrm{cal},a,N}}
\rightsquigarrow
N(0,c_{\mathrm{cal},a}^2).
\]
In particular, under $H_{0N}:\tau_N=0$, this limit holds
for $T_{\mathrm{cal},a,N}$.

\item Calibration does not increase the oracle sampling
variance or either variance target:
\[
\PNASonly{\begin{gathered}}V_{\mathrm{cal},N}^2\le V_N^2,
\qquad
S_{\mathrm{cal,GB},N}^2\le S_{\mathrm{GB},N}^2,
\LayoutChoice{\qquad}{\\}
S_{\mathrm{cal,CR},N}^2\le S_{\mathrm{CR},N}^2.\PNASonly{\end{gathered}}
\]
\end{enumerate}
\end{theorem}

{\FRTred Since $g\in\mathcal L_N$, the change in the adjustment is
$g_{\mathrm{cal}}-g=P_{\mathcal L_N}(q-g)$. Thus
\[
 q-g=(q-g_{\mathrm{cal}})+P_{\mathcal L_N}(q-g).
\]
The two terms on the right are orthogonal. Taking
finite-population variances gives}
\[
\PNASonly{\begin{aligned}}V_N^2-V_{\mathrm{cal},N}^2
\PNASonly{&}=
S^2_{\mathrm{CR},N}-S^2_{\mathrm{cal,CR},N}
\PNASonly{\\&}=
\left(\frac{1}{N_1}+\frac{1}{N_0}\right)S_N^2(P_{\mathcal L_N}(q-g))
\ge0.\PNASonly{\end{aligned}}
\]
Thus, strict asymptotic improvement is possible even with a
common base prediction, provided the calibrated adjustment
differs from the original adjustment by an array with
nonvanishing limiting variance. Moreover, the relative change in sampling variance is
\[
\frac{V^2_N-V^2_{\mathrm{cal},N}}{V^2_N}=\frac{S^2_N(P_{\mathcal L_N}(q-g))}{S^2_N(q-g)} \ ,
\]
which is the proportion of weighted residual variance explained by projection onto the calibration space, and the relative change in the variance target is
\[
\PNASonly{\medmuskip=2mu\thickmuskip=3mu }\frac{S^2_{\mathrm{CR},N}-S^2_{\mathrm{cal,CR},N}}{S^2_{\mathrm{CR},N}}=\frac{V_N^2}{V_N^2+S^2_N(\tau)/N}\times \frac{S^2_N(P_{\mathcal L_N}(q-g))}{S^2_N(q-g)}  \ ,
\]
where the first term is the proportion of sampling variability in the non-calibrated variance target.  

Next, we compare the oracle variance targets under calibration:
\[
S^2_{\mathrm{cal,CR},N}-S^2_{\mathrm{cal,GB},N}=\frac{S_N^2(P_{\mathcal L_N}\tau)}{N} \geq 0 \ .
\]
{\FRTred This follows from Eq.~\ref{eq:variance-order} with
$\delta=P_{\mathcal L_N}\tau$ and
$S_N(\tau,P_{\mathcal L_N}\tau)=S_N^2(P_{\mathcal L_N}\tau)$.
Hence $c^2_{\mathrm{cal,CR}}\le c^2_{\mathrm{cal,GB}}\le1$.
For $S_N^2(\tau)>0$,}
\[
\PNASonly{\medmuskip=2mu\thickmuskip=3mu }\frac{S^2_{\mathrm{cal,CR},N}-S^2_{\mathrm{cal,GB},N}}{S^2_{\mathrm{cal,CR},N}}=\frac{S_N^2(\tau)/N}{V^2_{\mathrm{cal},N}+S_N^2(\tau)/N}\times \frac{S^2_N(P_{\mathcal L_N}\tau)}{S^2_N(\tau)} \ ,
\]
{\FRTred so the relative reduction equals the heterogeneity share of the
calibrated CR target times the fraction of heterogeneity explained
by calibration. If $S_N^2(\tau)=0$, the targets coincide.

These two comparisons concern different features of the predictions.
For example, calibration may explain much of $q-g$ but little
of $\tau$. It then improves precision even though calibrated CR
and GB yield nearly the same variance target. Conversely, if
$g$ is already close to $P_{\mathcal L_N}q$, recalibration adds
little precision, yet GB can still have a noticeably smaller variance
target than CR if the features explain treatment-effect variation.}

We next consider the permutation distribution of the recalibrated and studentized statistics.
For every permuted assignment $Z^\pi$, hold the original
feature matrix $\widehat L$ fixed and refit both arm-specific
OLS regressions, obtaining $\widehat f_{z,i}^\pi
=
\widehat a_z^\pi+
(\widehat b_z^\pi)^T\widehat L_i.$ Let $\widehat g_{\mathrm{cal}}^\pi
=
p_{0,N}\widehat f_1^\pi+
p_{1,N}\widehat f_0^\pi,
\widehat\tau_{\mathrm{cal}}^\pi
=
\widehat\tau(
Y,Z^\pi;\widehat f_1^\pi,\widehat f_0^\pi).$ Compute
\begin{align*}
{\FRTred (\widehat S_{\mathrm{cal,CR},N}^\pi)^2}
&=
\frac{
\widehat S_1^2(
Y-\widehat g_{\mathrm{cal}}^\pi;Z^\pi)
}{N_1}
+
\frac{
\widehat S_0^2(
Y-\widehat g_{\mathrm{cal}}^\pi;Z^\pi)
}{N_0},\\
{\FRTred (\widehat S_{\mathrm{cal,GB},N}^\pi)^2}
&=
\frac{
\widehat S_1^2(Y-\widehat f_1^\pi;Z^\pi)
}{N_1}
+
\frac{
\widehat S_0^2(Y-\widehat f_0^\pi;Z^\pi)
}{N_0},
\end{align*}
and
\[
T_{\mathrm{cal},a,N}^\pi
=
\frac{\widehat\tau_{\mathrm{cal}}^\pi}
{(\widehat S^\pi_{\mathrm{cal},a,N})},
a\in\{\mathrm{CR},\mathrm{GB}\}.
\]

\begin{theorem}[Recalibrated permutation limits]
\label{thm:calibration}
Under Assumptions
\ref{assumption:treatment proportion}--%
\ref{assumption:calibration}, for
$a\in\{\mathrm{CR},\mathrm{GB}\}$,
\[
\sup_t
\left|
P_\pi\left(
T_{\mathrm{cal},a,N}^\pi\le t
\mid\mathcal F_N
\right)
-\Phi(t)
\right|
\xrightarrow{p}0.
\]
Let
\[
p_{\mathrm{cal},a,N}
=
P_\pi\left(
|T_{\mathrm{cal},a,N}^\pi|
\ge |T_{\mathrm{cal},a,N}|
\mid\mathcal F_N
\right).
\]
Under $H_{0N}:\tau_N=0$, for $\alpha\in(0,1)$,
\[
\PNASonly{\begin{gathered}}\lim_{N\to\infty}
P(p_{\mathrm{cal},a,N}\le\alpha)
=
2\left\{
1-\Phi\left(
\frac{q_\alpha}{c_{\mathrm{cal},a}}
\right)
\right\}
\le\alpha,
\LayoutChoice{\qquad}{\\}
q_\alpha=\Phi^{-1}(1-\alpha/2).\PNASonly{\end{gathered}}
\]
\end{theorem}

Let $\widehat f_{\mathrm{pool},i}$ denote the fitted value
for unit $i$ from the pooled OLS regression of $Y_i$ on an
intercept and $\widehat L_i$, ignoring treatment assignment.
By Eq.~S19 in the proof of Theorem~3,
\begin{align*}
\widehat\tau_{\mathrm{cal}}^\pi
&=\Delta_\pi(Y-\widehat g_{\mathrm{cal}}^\pi)\\
&=\Delta_\pi(Y-\widehat f_{\mathrm{pool}})
+o_{P_\pi}(N^{-1/2}).
\end{align*}
Both permuted arms are random samples from the same set of
pairs $(Y_i,\widehat L_i)$. Hence both arm-specific
regressions approach the pooled regression. Moreover, since
\[
\Delta_\pi(Y-a-b^T\widehat L)
=\Delta_\pi Y-b^T\Delta_\pi\widehat L,
\]
the remainder is the inner product of the difference
between the pooled slope and the weighted average of the
refitted slopes, of order $o_{P_\pi}(1)$, and the
imbalance $\Delta_\pi\widehat L$, of order
$O_{P_\pi}(N^{-1/2})$.

The leading term $\Delta_\pi(Y-\widehat f_{\mathrm{pool}})$
is a difference in means of a single fixed residual array,
with exact conditional variance
\[
D_{\mathrm{cal},N}^2
:=\left(\frac{1}{N_1}+\frac{1}{N_0}\right)
S_N^2(Y-\widehat f_{\mathrm{pool}}).
\]
Since both $\widehat f_z^\pi$ and
$\widehat g_{\mathrm{cal}}^\pi$ approach
$\widehat f_{\mathrm{pool}}$, CR and GB studentization
use asymptotically equivalent residuals. Consequently,
for each $a\in\{\mathrm{CR},\mathrm{GB}\}$,
\[
N\left\{(\widehat S_{\mathrm{cal},a,N}^\pi)^2
-D_{\mathrm{cal},N}^2\right\}=o_{P_\pi}(1)
\]
in probability with respect to the original assignment
and any fitting randomness. Refitting the linear
regressions thus resolves the variance mismatch for GB
without refitting the underlying prediction models.

\subsection{A hybrid approach} \label{subsec: cal-min}
{\FRTred We fit the two calibration regressions once under $Z$ as in
Section~\ref{subsec:linear calibration}. The observed statistic is
\[
 T_{\mathrm{cal},\min,N}=\frac{\widehat\tau_{\mathrm{cal}}}
 {\min\{\widehat S_{\mathrm{cal,CR},N},\widehat S_{\mathrm{cal,GB},N}\}}.
\]
For each reassignment, hold $\widehat f_1,\widehat f_0$ fixed and
recompute the AIPW estimate and both standard errors:
\begin{align*}
 \widetilde\tau_{\mathrm{cal}}^\pi
 &=\widehat\tau(Y,Z^\pi;\widehat f_1,\widehat f_0)
 =\Delta_\pi(Y-\widehat g_{\mathrm{cal}}),\\
 (\widetilde S_{\mathrm{cal,CR},N}^\pi)^2
 &=\frac{\widehat S_1^2(Y-\widehat g_{\mathrm{cal}};Z^\pi)}{N_1}+\frac{\widehat S_0^2(Y-\widehat g_{\mathrm{cal}};Z^\pi)}{N_0},\\
 (\widetilde S_{\mathrm{cal,GB},N}^\pi)^2
 &=\frac{\widehat S_1^2(Y-\widehat f_1;Z^\pi)}{N_1}+\frac{\widehat S_0^2(Y-\widehat f_0;Z^\pi)}{N_0}.
\end{align*}
The permuted statistic is
\[
 T_{\mathrm{cal},\min,N}^\pi
 =\frac{\widetilde\tau_{\mathrm{cal}}^\pi}
 {\min\{\widetilde S_{\mathrm{cal,CR},N}^\pi,\widetilde S_{\mathrm{cal,GB},N}^\pi\}}.
\]
\begin{corollary}\label{col:min cal}
    Under the conditions of Theorem \ref{thm:calibration}, we have
    \[
\sup_t
\left|
P_\pi\left(
T_{\mathrm{cal},\min,N}^\pi\le t
\mid\mathcal F_N
\right)
-\Phi(t)
\right|
\xrightarrow{p}0.
\]
Let
\[
p_{\mathrm{cal},\min,N}
=
P_\pi\left(
|T_{\mathrm{cal},\min,N}^\pi|
\ge |T_{\mathrm{cal},\min,N}|
\mid\mathcal F_N
\right).
\]
Under $H_{0N}:\tau_N=0$, for $\alpha\in(0,1)$,
\[
\PNASonly{\begin{gathered}}\lim_{N\to\infty}
P(p_{\mathrm{cal},\min,N}\le\alpha)
=
2\left\{
1-\Phi\left(
\frac{q_\alpha}{c_{\mathrm{cal},\mathrm{GB}}}
\right)
\right\}
\le\alpha,
\LayoutChoice{\qquad}{\\}
q_\alpha=\Phi^{-1}(1-\alpha/2).\PNASonly{\end{gathered}}
\]
\label{corollary: cal,min}
\end{corollary}

To understand this result, let
$\widehat\delta_{\mathrm{cal}}=\widehat f_1-\widehat f_0$.
Within each treatment arm $z$, the OLS residual
$Y-\widehat f_z$ is orthogonal to both the intercept
and $\widehat\delta_{\mathrm{cal}}$. Consequently,
\[
{\FRTred \widehat S_{\mathrm{cal,CR},N}^2-\widehat S_{\mathrm{cal,GB},N}^2
 =\frac{p_{1,N}^2}{N_1}
 \widehat S_1^2(\widehat\delta_{\mathrm{cal}};Z)+\frac{p_{0,N}^2}{N_0}
 \widehat S_0^2(\widehat\delta_{\mathrm{cal}};Z),}
\]
which is non-negative.  

It follows that $T_{\mathrm{cal},\min,N}
=T_{\mathrm{cal},\mathrm{GB},N}$ exactly on the observed
assignment. Under reassignment, however, when the calibrated
predictions are held fixed, the residuals need neither average
to zero nor be orthogonal to $\widehat\delta_{\mathrm{cal}}$
within the permuted arms. Thus, both the AIPW residual
corrections in the numerator and the minimum standard error
in the denominator must be recomputed under each reassignment.

Although their permutation distributions may differ in
finite samples, the two tests have identical observed
statistics and asymptotically standard normal reference
distributions. They therefore have the same limiting
rejection probability under the weak null.

\section{Local power analysis}
{\FRTred Consider a family of finite-population sequences indexed by
$\zeta\in\mathbb R$ with fixed limiting variance components and}
\begin{align}
   \sqrt N\,\tau_N\longrightarrow \zeta. \label{eq:local_alterntaive}
\end{align}
{\FRTred For example, such a family can be constructed by starting with a finite population satisfying the weak null and adding a constant \(\zeta/\sqrt N\) to each treatment potential outcome \(Y_i(1)\), while keeping the control potential outcomes, covariates, and oracle predictions unchanged. For a two-sided test $a$ at level $\alpha$, write
$\beta_a(\zeta)=\lim_{N\to\infty}P_{\zeta,N}(p_{a,N}\le\alpha)$
when the limit exists. Here $P_{\zeta,N}$ averages over the original
assignment and any fitting randomness.}
\begin{theorem}[Local power analysis]
\label{thm:local_power}
{\FRTred Under Eq.~\ref{eq:local_alterntaive}, suppose
Assumptions~\ref{assumption:treatment proportion}--\ref{assumption:calibration}
hold for each $\zeta$ with the same limiting variance components.
Let $q_\alpha=\Phi^{-1}(1-\alpha/2)$ for $\alpha\in(0,1)$, and
suppose $v_{\mathrm{unadj}}^2=\lim_N S_N^2(q)/(p_{1,N}p_{0,N})>0$
for the unadjusted test.}

Define $H=\lim_{N\to\infty}S_N^2(\tau),
E=\lim_{N\to\infty}S_N^2(\eta),
R=\lim_{N\to\infty}S_N^2(\eta_{\mathrm{cal}})$.
For $\sigma>0$ and $k>0$, define
\[
\mathcal B(\zeta;\sigma,k)
=
\Phi\!\left(-\frac{q_\alpha}{k}-\frac{\zeta}{\sigma}\right)
+
1-\Phi\!\left(\frac{q_\alpha}{k}-\frac{\zeta}{\sigma}\right).
\]
{\FRTred Equivalently, for $U\sim N(0,1)$,
$\mathcal B(\zeta;\sigma,k)
=P(|U+\zeta/\sigma|>q_\alpha/k)$.}

\noindent
\textup{(i) Local power functions.}
{\FRTred Let $v_a$ be the standard deviation of the limiting law of the
centered, $\sqrt N$-scaled estimator, $s_a$ the limit in probability of
$\sqrt N$ times its standard error, and $\kappa_a$ the standard
deviation of the limiting permutation distribution. Then
\[
\PNASonly{\begin{gathered}}
 \beta_a(\zeta)=
 \mathcal B\!\left(\zeta;v_a,\frac{v_a}{\kappa_a s_a}\right),
\LayoutChoice{\] where \[}{\quad\text{where}\\[3pt]}
\setlength{\arraycolsep}{3.5pt}
\LayoutChoice{}{\scalebox{0.9}}{\ensuremath{%
\begin{array}{lccc}
\hline
 a & v_a & s_a^2 & \kappa_a\\
\hline
\text{Unadjusted}&v_{\mathrm{unadj}}&v_{\mathrm{unadj}}^2+H&1\\
\mathrm{CR}&v&v^2+H&1\\
\mathrm{GB}&v&v^2+E&\rho\\
\mathrm{EIF}&v&s_{\mathrm{EIF}}^2&\rho_{\mathrm{EIF}}\\
\text{Minimum}&v&v^2+\min\{E,H\}&1\\
\text{Calibrated CR}&v_{\mathrm{cal}}&v_{\mathrm{cal}}^2+H&1\\
\text{Calibrated GB}&v_{\mathrm{cal}}&v_{\mathrm{cal}}^2+R&1\\
\text{Calibrated minimum}&v_{\mathrm{cal}}&v_{\mathrm{cal}}^2+R&1\\
\hline
\end{array}%
}}
\PNASonly{\end{gathered}}
\]
Write $\beta_{\mathrm{cal}}=\beta_{\mathrm{cal},\mathrm{GB}}
=\beta_{\mathrm{cal},\min}$.}

\noindent
\textup{(ii) Monotonicity and power comparisons for a common estimator.}
For every fixed $\zeta\in\mathbb R$,
$\mathcal B(\zeta;\sigma,k)$ is strictly increasing in $k$
for fixed $\sigma$, and nonincreasing in $\sigma$ for fixed $k$.
The latter monotonicity is strict when $\zeta\neq0$. Consequently, for every $\zeta\in\mathbb R$, $\beta_{\min}(\zeta)\ge\beta_{\mathrm{CR}}(\zeta),
\beta_{\mathrm{cal},\min}(\zeta)=\beta_{\mathrm{cal},\mathrm{GB}}(\zeta)
\ge\beta_{\mathrm{cal},\mathrm{CR}}(\zeta).$
The first inequality is strict if $E<H$, and the second
is strict if $R<H$. 

\noindent
\textup{(iii) Uniform or eventual dominance of calibrated GB and
calibrated minimum.}  
For $j\in\{\mathrm{CR},\min,\mathrm{unadj}\}$, let
$v_j=v$ for frozen CR and frozen minimum, and
$v_j=v_{\mathrm{unadj}}$ for the unadjusted test.
Write $c_{\mathrm{unadj}}=
v_{\mathrm{unadj}}/\sqrt{v_{\mathrm{unadj}}^2+H}$.
Then exactly one of the following holds:

\begin{enumerate}
\item[(a)] If $c_{\mathrm{cal},\mathrm{GB}}\ge c_j$ and
$(v_{\mathrm{cal}},c_{\mathrm{cal},\mathrm{GB}})\ne(v_j,c_j)$,
then $\beta_{\mathrm{cal}}(\zeta)>\beta_j(\zeta)$
for every $\zeta\ne0$.

\item[(b)] If
$(v_{\mathrm{cal}},c_{\mathrm{cal},\mathrm{GB}})=(v_j,c_j)$,
then $\beta_{\mathrm{cal}}(\zeta)=\beta_j(\zeta)$
for every $\zeta\in\mathbb R$.

\item[(c)] If $c_{\mathrm{cal},\mathrm{GB}}<c_j$,
there exists a unique $\zeta_j^\star>0$ such that
$$
\beta_{\mathrm{cal}}(\zeta)
\begin{cases}
<\beta_j(\zeta), & |\zeta|<\zeta_j^\star,\\
=\beta_j(\zeta), & |\zeta|=\zeta_j^\star,\\
>\beta_j(\zeta), & |\zeta|>\zeta_j^\star.
\end{cases}
$$
\end{enumerate}

\end{theorem}

{\FRTred On the scale of $\sqrt N$ times the estimated effect, the
limiting rejection event in Theorem~\ref{thm:local_power}(i) is
\[
   |\zeta+v_a U|>q_\alpha\kappa_a s_a.
\]
Thus $v_a$ describes the variability of the estimator, whereas
the cutoff depends on both the standard error and the spread of
the permutation reference. At the null the rejection probability
depends only on the ratio $v_a/(\kappa_a s_a)$. Away from the
null, the standardized shift $\zeta/v_a$ also matters.

Although part~(i) gives local power functions for all}
{\FRTred the tests considered, we exclude the frozen GB and EIF tests from the}
power comparisons because neither is guaranteed to control asymptotic
type~I error under the weak null. The comparisons in
Theorem~\ref{thm:local_power}(ii) hold the estimator fixed and vary
only its studentization. In particular, minimum studentization is
uniformly at least as powerful as CR studentization, and both
calibrated GB and calibrated minimum studentization are uniformly
at least as powerful as calibrated CR studentization.

The power comparisons across estimators in
Theorem~\ref{thm:local_power}(iii) are more nuanced. Although linear
calibration cannot increase the limiting sampling variance, it can make the
test more conservative under the weak null. The condition
$c_{\mathrm{cal},\mathrm{GB}}\ge c_j$ requires that the proportional
reduction in the heterogeneity term underlying the variance estimator
be at least as large as the proportional reduction in the sampling
variance. To see this, let $H_j=H$ for
$j\in\{\mathrm{CR},\mathrm{unadj}\}$ and $H_j=\min\{E,H\}$ for
$j=\min$. For $H_j>0$, we have
\[
\begin{gathered}
c_{\mathrm{cal},\mathrm{GB}}\geq c_j
\iff
\frac{v_{\mathrm{cal}}^2}{v_{\mathrm{cal}}^2+R}
\geq
\frac{v_j^2}{v_j^2+H_j}
\PNASonly{\\[3pt]}
\iff
\LaTeXunderbrace{
  \quad\frac{H_j-R}{H_j\vphantom{v_j^2}}\quad
}_{\substack{
  \text{Proportional reduction}\\
  \text{in heterogeneity}
}}
\geq
\LaTeXunderbrace{
  \quad\frac{v_j^2-v_{\mathrm{cal}}^2}{v_j^2}\quad
}_{\substack{
  \text{Proportional reduction}\\
  \text{in sampling variance}
}}.
\end{gathered}
\]
Intuitively, calibration improves estimation precision by explaining variation in the residual $q-g$ for AIPW with frozen predictions, or in $q$ for the unadjusted estimator. Explaining additional treatment-effect heterogeneity, on the other hand, mitigates the conservativeness of the test.
When the latter improvement is sufficiently large relative to the
former, calibration improves precision without increasing
conservativeness, resulting in uniform power dominance unless
the two power functions coincide.

Conversely, when the proportional reduction in sampling variance
exceeds that in the heterogeneity term, calibration improves precision
at the expense of increased conservativeness. Consequently, the
calibrated tests have lower power for local alternatives close to
the null. Theorem~\ref{thm:local_power}(iii)(c) establishes that
the precision advantage eventually outweighs the increased
conservativeness, with exactly one crossover in the power curves
as $|\zeta|$ increases. Thus, none of the competing tests
{\FRTred can uniformly dominate the calibrated GB or calibrated minimum test.
When $H_j=0$, we also have $R=0$ since $0\le R\le H_j$,
and both tests have limiting size $\alpha$. In this case,
any gain in estimation precision from calibration translates
directly into a power gain for every nonzero local alternative.}

For testing the weak null, we recommend either refitting the linear
calibration under each reassignment and using GB studentization,
or calibrating once and applying minimum studentization to the
frozen calibrated predictions. Both procedures keep the base
predictions fixed and achieve the same limiting local power.
The latter additionally avoids refitting the calibration
regressions under each reassignment. In contrast, AIPW with frozen predictions without calibration need not improve estimation precision
over the unadjusted estimator and therefore offers no general
guarantee of a power advantage even for sufficiently large local
alternatives.

\section{Numerical study}

\subsection{Simulations}
\label{sec:simulation-external}
{\FRTred We generate trial data with sample size $N\in\{100,300,500\}$ and $N_1=N_0=N/2$.
Trial covariates are mutually independent, with
$X_1,\ldots,X_5\sim N(0,1)$ and
$B_1,B_2\sim\operatorname{Bernoulli}(0.5)$. Define}
\[
\PNASonly{\begin{gathered}}{\FRTred h_i=1.5\,\mathbf{1}(X_{1i}>0)+1.5\,\mathbf{1}(X_{2i}>0),}\LayoutChoice{\qquad}{\\}
h_i^c=h_i-M_N(h),\qquad \mu_i=1+0.5X_{3i},\PNASonly{\end{gathered}}
\]
and generate
\[
Y_i(0)=\mu_i-\tfrac12h_i^c+\epsilon_i,\qquad
Y_i(1)=\mu_i+\tfrac12h_i^c+\tau^*+\epsilon_i,
\]
{\FRTred where the $\epsilon_i$ are independent $N(0,0.5^2)$ draws independent
of the covariates. Thus $\tau_i=\tau^*+h_i^c$ and $\tau_N=\tau^*$
exactly. We use $\tau^*=0$ for the weak null and
$\tau^*\in\{0.1,0.2\}$ for two alternatives.}

We learn predictions from an external observational sample that
differs from the trial in covariate distribution and treatment
assignment. 
For each $N$, we independently generate one external population of $1000$ units from the same potential-outcome model, with heterogeneity $h^c$ centered within that population. Its mutually independent covariates instead satisfy $X_1,\ldots,X_5\sim\operatorname{Uniform}(-2,2)$ and $B_1,B_2\sim\operatorname{Bernoulli}(0.3)$. External treatment assignments are generated independently with
\[
P(Z_i=1\mid X_i,B_i)=\operatorname{expit}(0.1+X_{1i}-X_{2i}+B_{1i}).
\]
For each effect scenario, separate outcome models are fitted in the two external treatment arms, using $X_1,\ldots,X_5,B_1,B_2$. We compare three prediction strategies: no adjustment ($\widehat m_1=\widehat m_0=0$), external linear regression with main effects, and external random forests with $200$ trees, two candidate variables at each split, and minimum node size five. The models are fitted once per scenario, and their trial predictions remain fixed across trial assignments and permutations.

For each $N$, the trial and external populations and the external treatment assignments are held fixed. We generate $1000$ complete trial assignments and reuse them across effect scenarios and prediction strategies.  We compare 7 procedures: GB, CR, EIF, minimum studentization, calibrated GB, calibrated CR, calibrated minimum. The calibration features consist solely of the two arm-specific predictions. We use $4000$ permutations with the Monte Carlo $+1$ correction for two-sided permutation tests, and $2\Phi(-|T|)$ for normal-reference tests, all at level $0.05$. The same permutation draws are used across prediction strategies within each repetition. 

\paragraph{Type I error.}
{\FRTred With external linear predictions, both CR and GB rejected less
often than the nominal $5\%$ (Table~\ref{tab:type1}). With random
forests, the GB normal-reference test rejected in $3.5$--$4.8\%$
of trials, but its permutation counterpart rejected in
$7.1$--$7.8\%$. This contrast illustrates how a conservative
standard error can yield an anti-conservative permutation test. The three
remedies gave rates of $3.2$--$5.2\%$ with random forests,
whereas CR remained conservative ($0.4$--$1.0\%$). The CR and EIF permutation tests had identical rejection
rates, as predicted by
Proposition~\ref{prop2} for a balanced design.

For example, at $N=500$ the random-forest GB statistic rejected in
$4.1\%$ of trials with normal critical values and in $7.1\%$ with
permutation critical values. Only the reference distribution changed.
Recomputing the minimum in each permutation gave a rejection rate
of $4.1\%$, compared with $4.3\%$ for refitted calibration with GB
and $4.5\%$ for calibration with minimum studentization.}

\begin{table}[htbp]
\centering
\caption{Empirical Type I error (\%) under the weak null in the external-prediction experiment at the nominal $5\%$ level.}
\label{tab:type1}
\small
\resizebox{\ifdim\width>\linewidth\linewidth\else\width\fi}{!}{%
\begin{tabular}{lrrrrrr}
\toprule
& \multicolumn{2}{c}{$N=100$} & \multicolumn{2}{c}{$N=300$} & \multicolumn{2}{c}{$N=500$}\\
\cmidrule(lr){2-3}\cmidrule(lr){4-5}\cmidrule(lr){6-7}
Test & Perm. & Normal & Perm. & Normal & Perm. & Normal\\
\midrule
\multicolumn{7}{l}{\textit{No adjustment}}\\
Neyman & 1.7 & 1.8 & 1.4 & 1.4 & 1.8 & 1.8 \\
\midrule
\multicolumn{7}{l}{\textit{External linear}}\\
GB & 4.2 & 2.9 & 3.0 & 1.3 & 3.1 & 2.0 \\
CR & 1.0 & 0.8 & 0.2 & 0.2 & 0.8 & 0.8 \\
EIF & 1.0 & 0.8 & 0.2 & 0.2 & 0.8 & 0.7 \\
Minimum & 2.8 & 2.9 & 1.3 & 1.3 & 2.0 & 2.0 \\
Calibrated GB & 2.5 & 3.1 & 1.5 & 1.6 & 2.2 & 2.4 \\
Calibrated CR & 0.7 & 1.0 & 0.2 & 0.2 & 0.8 & 0.8 \\
Calibrated minimum & 3.2 & 3.1 & 1.5 & 1.6 & 2.3 & 2.4 \\
\midrule
\multicolumn{7}{l}{\textit{External RF}}\\
GB & 7.3 & 4.8 & 7.8 & 3.5 & 7.1 & 4.1 \\
CR & 1.0 & 1.0 & 0.4 & 0.4 & 0.4 & 0.5 \\
EIF & 1.0 & 1.0 & 0.4 & 0.4 & 0.4 & 0.4 \\
Minimum & 4.5 & 4.8 & 3.2 & 3.5 & 4.1 & 4.1 \\
Calibrated GB & 4.5 & 5.3 & 3.9 & 4.1 & 4.3 & 4.4 \\
Calibrated CR & 1.0 & 1.2 & 0.2 & 0.2 & 0.5 & 0.6 \\
Calibrated minimum & 5.2 & 5.3 & 3.9 & 4.1 & 4.5 & 4.4 \\
\bottomrule
\end{tabular}%
}
\par\medskip
\begin{minipage}{0.95\linewidth}
\footnotesize
\textit{Note.} Each entry uses $1{,}000$ repetitions. Each permutation test uses $4{,}000$ permutations per repetition. Minimum uses the smaller of the GB and CR standard errors for each assignment. Calibrated GB and calibrated CR refit the calibration regressions for each permutation. Calibrated minimum holds the observed calibration fits fixed and recomputes the smaller standard error for each permutation.
\end{minipage}
\end{table}

\paragraph{Power.}
{\FRTred At $N=500$ and $\tau^\ast=0.1$ with random forests,
power was $20.7\%$ without adjustment and $26.3\%$ for CR and EIF
(Table~\ref{tab:power}). Minimum, calibrated GB, and calibrated
minimum achieved $50.0\%$, $50.3\%$, and $50.6\%$, respectively.
Frozen GB reached $59.1\%$, but its null rejection rate was $7.1\%$.
By comparison, recalibrating while retaining CR changed power by
only $0.2$ percentage points, from $26.3\%$ to $26.5\%$.
In this setting, the large gain came primarily from changing
the studentization, not from improving the estimator.

Among the three remedies, calibrated minimum had the highest
empirical power  in all 12 settings. At $N=100$
and $\tau^\ast=0.2$ with random forests, for example, power was
$33.6\%$ for minimum, $36.5\%$ for calibrated GB and $39.8\%$
for calibrated minimum. At $N=500$, all three attained $98.2\%$.

\begin{table}[htbp]
\centering
\caption{Empirical permutation power (\%) in the external-prediction experiment at the nominal $5\%$ level.}
\label{tab:power}
\small
\resizebox{\linewidth}{!}{%
\begin{tabular}{lrrrrrr}
\toprule
& \multicolumn{3}{c}{$\tau^\ast=0.1$} & \multicolumn{3}{c}{$\tau^\ast=0.2$}\\
\cmidrule(lr){2-4}\cmidrule(lr){5-7}
Test & $N=100$ & $N=300$ & $N=500$ & $N=100$ & $N=300$ & $N=500$\\
\midrule
\multicolumn{7}{l}{\textit{No adjustment}}\\
Neyman & 3.6 & 11.6 & 20.7 & 11.7 & 54.7 & 77.4 \\
\midrule
\multicolumn{7}{l}{\textit{External linear}}\\
GB & 12.2 & 42.8 & 50.9 & 36.7 & 96.1 & 99.0 \\
CR / EIF & 3.3 & 14.1 & 28.3 & 17.7 & 78.0 & 95.4 \\
Minimum & 8.2 & 30.2 & 43.6 & 29.1 & 91.0 & 98.1 \\
Calibrated GB & 8.3 & 29.7 & 44.1 & 29.3 & 91.3 & 98.2 \\
Calibrated CR & 3.9 & 13.5 & 28.1 & 18.4 & 78.2 & 95.6 \\
Calibrated minimum & 9.7 & 30.4 & 44.3 & 31.7 & 91.6 & 98.2 \\
\midrule
\multicolumn{7}{l}{\textit{External RF}}\\
GB & 15.4 & 50.0 & 59.1 & 41.9 & 96.3 & 99.1 \\
CR / EIF & 3.7 & 13.4 & 26.3 & 17.5 & 72.6 & 93.9 \\
Minimum & 10.3 & 37.9 & 50.0 & 33.6 & 92.5 & 98.2 \\
Calibrated GB & 11.8 & 37.2 & 50.3 & 36.5 & 92.4 & 98.2 \\
Calibrated CR & 3.6 & 13.5 & 26.5 & 18.0 & 73.1 & 93.8 \\
Calibrated minimum & 13.6 & 37.9 & 50.6 & 39.8 & 92.7 & 98.2 \\
\bottomrule
\end{tabular}%
}
\par\medskip
\begin{minipage}{0.95\linewidth}
\footnotesize
\textit{Note.} Each entry uses $1{,}000$ repetitions and $4{,}000$ permutations per test. CR and EIF share a row because their permutation $p$-values agree in every repetition. Power uses the nominal $5\%$ cutoff without adjustment for differences in empirical Type I error. 
\end{minipage}
\end{table}

\subsection{\FRTtitle{A synthetic trial with LLM predictions}}

\subsubsection{Synthetic data generation}

We construct a synthetic finite population using the ACTG175 data in R package \texttt{speff2trial} \citep{speff2trial},
restricting the original observations to treatment arms 0 (zidovudine alone) and 1 (zidovudine  plus didanosine).
The outcome is CD4+ T-cell count measured at 20 ± 5 weeks after randomization. Baseline covariates included demographic characteristics, body weight, clinical and functional status, HIV-related risk factors, prior antiretroviral treatment history, and CD4+ and CD8+ T-cell counts.

{\FRTred We fit two Wasserstein generative adversarial networks (WGANs)
\citep{athey2024using}. The first generates baseline covariate
vectors. The second estimates the conditional outcome distributions
in the two randomized arms, which are the conditional
marginal distributions of $Y(0)$ and $Y(1)$. For each synthetic participant, we generated \(Y_i(0)\) and \(Y_i(1)\) by applying the fitted conditional outcome generator to the same baseline covariates under the two treatment conditions using independent standard normal latent draws.}

{\FRTred We obtained zero-shot predictions from GPT-6 Astra. A standardized
prompt supplied the synthetic baseline covariates and their coding,
the ACTG175 setting, treatment regimens, and outcome definition and
timing. It requested nonnegative follow-up CD4 predictions under
zidovudine alone ($\widehat m_{0,i}$) and zidovudine plus didanosine
($\widehat m_{1,i}$), without browsing, fitting a separate model, or
adding noise. The LLM received neither generated potential outcomes
nor labeled examples. More details can be found in Supplemental Material~\ref{supp:more details on real data}.

\subsubsection{Randomization experiments}

{\FRTred The fixed synthetic population had $\tau_N=63.422$. We drew
$1{,}000$ independent assignments of 50 units to each arm and
compared the seven tests in Table~\ref{tab:synthetic-frt-power}.
The Lin-type test \citep{zhao2021covariate} refits a fully
interacted regression on the baseline covariates for each assignment.
It uses the calibrated estimator with these covariates as features
and an HC0 standard error asymptotically equivalent to GB.}

\begin{table}[htbp]
\centering
\caption{Empirical rejection rates for the synthetic ACTG175 population at the nominal $5\%$ level, based on $1{,}000$ repetitions and $4{,}000$ permutations per repetition.}
\label{tab:synthetic-frt-power}
\resizebox{\ifdim\width>\linewidth\linewidth\else\width\fi}{!}{%
\begin{tabular}{lr}
\toprule
Method & Rejection rate (\%), $N=100$ \\
\midrule
Unadjusted & 72.6 \\
CR & 93.7 \\
GB & 93.9 \\
Minimum & 93.7 \\
Calibrated GB & 92.8 \\
Calibrated minimum & 94.0 \\
Lin-type regression, HC0 & 88.7 \\
\bottomrule
\end{tabular}%
}
\end{table}
{\FRTred The five prediction-based tests had similar empirical power
($92.8$--$94.0\%$), compared with $72.6\%$ without adjustment
and $88.7\%$ for Lin's test. The similarity among the frozen
tests reflects how little treatment-effect heterogeneity the
predictions captured.}
Across the 100 units, the predicted contrast
$\widehat\delta_i=\widehat m_{1,i}-\widehat m_{0,i}$ has standard
deviation $10.59$, which is small compared with the standard
deviation of individual treatment effects, $134.06$. Consequently,
the predictions remove little of the treatment-effect
heterogeneity, with $S_N^2(\tau)/N=179.72$ and
$S_N^2(\eta)/N=178.56$, compared with $V_N^2=228.48$.
Because the CR and GB variance estimators target
$V_N^2+S_N^2(\tau)/N$ and $V_N^2+S_N^2(\eta)/N$, respectively,
the two studentizations are numerically almost identical.
Across the 1,000 randomizations,
$\widehat S_{\mathrm{GB},N}/\widehat S_{\mathrm{CR},N}$ was within
$2\%$ of one. Regarding the permutation distribution,
$D^2_{\mathrm{GB},N}-D^2_{\mathrm{CR},N}
=S_N^2(\widehat\delta)/N=1.12$, compared with
$D^2_{\mathrm{CR},N}=459.21$ in the first randomization.
Consequently, $\rho_N=0.9988$, suggesting that the GB permutation
distribution is close to the standard normal distribution.
The FRTs based on GB, CR, and minimum studentization therefore
yield nearly identical rejection rates.

Calibrated GB and calibrated minimum also perform similarly to
the other three prediction-based FRTs. Calibration lowers the
oracle sampling variance from $V_N^2=228.48$ to
$V_{\mathrm{cal},N}^2=210.04$, but the heterogeneity term
decreases only slightly, from $S_N^2(\eta)/N=178.56$ to
$S_N^2(\eta_{\mathrm{cal}})/N=176.60$. The calibrated GB
variance target, $386.64$, is therefore approximately $5\%$
below the GB target of $407.04$. Both estimators have mean
estimates close to the true average treatment effect of $63.42$,
with $63.31$ for GB and $63.12$ for calibrated GB. Calibration
reduces the mean standard error from $20.14$ to $19.43$ and
increases the median absolute test statistic from $3.13$ to
$3.23$. However, refitting the calibration regressions within
each permutation also increases the median permutation cutoff
from $1.98$ to $2.05$. These two effects largely offset each
other, resulting in a slightly lower rejection rate for
calibrated GB. In comparison, calibrated minimum yields exactly
the same observed test statistic as calibrated GB but has a
lower median permutation cutoff of $1.99$. Also,
calibrated minimum rejects in all 928 randomizations in which
calibrated GB rejects and in 12 additional randomizations,
increasing empirical power from $92.8\%$ to $94.0\%$.

The prediction-based FRTs are more powerful than the unadjusted
FRT because the predictions explain a substantial proportion
of the outcome variation. The unadjusted test compares the two
arm means of $Y$, whereas the AIPW statistic compares the arm
means of the residuals $\widehat r=Y-\widehat g$. In the fixed
population, this adjustment reduces the oracle sampling variance
from $427.99$ for the unadjusted estimator to $V_N^2=228.48$
for the AIPW estimator, a reduction of approximately $47\%$.

The prediction-based FRTs also achieved higher empirical power
than the Lin-type regression FRT, despite the greater prognostic
value of the baseline covariates in this population. Under the
oracle finite-population regression, Lin's adjustment would
reduce the sampling variance to $169.27$, compared with
$V_N^2 = 228.48$ for the AIPW estimator with frozen predictions.
However, estimating 14 regression coefficients in each arm
using only 50 observations eroded this efficiency advantage.
Across the 1,000 randomizations, the empirical standard
deviation of Lin's estimator was $16.50$, compared with
$15.19$ for the AIPW estimator. The permutation reference
distributions also differed substantially. Although the
HC0-studentized Lin statistic had a larger median absolute
value than the prediction-based CR statistic ($3.58$ versus
$3.12$), its median permutation cutoff was also considerably
higher ($2.40$ versus $1.99$). Together, these findings help
explain the lower empirical power of Lin's test.

\section{Discussion}
We studied tests of the weak null hypothesis of zero average treatment
effect that keep machine predictions frozen across treatment reassignments.
Under Fisher's sharp null of no effect for any unit, reassignment leaves
all outcomes unchanged. Conditional 
on the covariates and auxiliary
randomness independent of assignment, the observed statistic and those computed by the same rule
under independent reassignments drawn from the same design are exchangeable, \emph{i.e.} their joint
distribution is unchanged by relabeling which draw is observed.  This guarantees finite-sample validity of FRT (Section~S6).  Predictions that are unchanged by reassignment can be held fixed without
disturbing this exchangeability. By contrast, freezing a prediction model trained on
the observed treatment labels singles out the observed assignment, so
finite-sample validity is no longer guaranteed. Refitting all
treatment-dependent steps under each reassignment restores exchangeability
and hence the finite-sample guarantee.

{\FRTred Under our regularity conditions, freezing treatment-aware predictions
nevertheless preserves asymptotic validity under the sharp null
even for GB and EIF. To see why, note that $S_N^2(\tau)=0$ and
$q-g=r(1)=r(0)=r$. Hence $V_N^2=S_{\mathrm{CR},N}^2$, and the mixture variance
$S^2_{\mathrm{mix},N}(r,r)$ has the same limit as $S_N^2(r)$.
It follows that $v^2=s_{\mathrm{CR}}^2=d_{\mathrm{CR}}^2$
and $c_{\mathrm{CR}}^2=1$.

For GB, $\eta=-\delta$, so the excess variance over CR is the
same under sampling and permutation:}
\[
s^2_{\mathrm{GB}}- s^2_{\mathrm{CR}}= d^2_{\mathrm{GB}}- d^2_{\mathrm{CR}}= \lim_{N\to\infty}S^2_N(\delta) \ ,
\]
{\FRTred For EIF, $p_{0,N}e(1)+p_{1,N}e(0)=q-g=r$. Thus
Proposition~\ref{prop:variance} and Theorem~\ref{thm:permutation}
give}
\[
s^2_{\mathrm{EIF}}- s^2_{\mathrm{CR}}= d^2_{\mathrm{EIF}}- d^2_{\mathrm{CR}}= \lim_{N\to\infty}\frac{\{M_N(r)\}^2}{p_{1,N}p_{0,N}} \ .
\]
Therefore, $\rho^2=c_{\mathrm{GB}}^2$ and $\rho^2_{\mathrm{EIF}}=c_{\mathrm{EIF}}^2$.  By Corollary~\ref{cor:weak-null}, under the sharp null each of the FRTs based on $T_{\mathrm{CR},N}$, $T_{\mathrm{GB},N}$, and
$T_{\mathrm{EIF},N}$ has rejection probability converging to $\alpha$.

The situation is fundamentally different under the weak null. Even with externally obtained predictions that are invariant to reassignment, accurate prediction of individual treatment effects does not guarantee valid randomization inference. Indeed, the very information that reduces the conservativeness of a variance estimator under sampling can make the randomization reference distribution overly concentrated. Our results highlight the importance of evaluating studentization under both the sampling and randomization distributions. As increasingly sophisticated prediction models become available, the proposed methods offer a way to harness their predictive information for more powerful randomization tests without refitting the underlying prediction models.

\section*{Data, Materials, and Software Availability}
The ACTG175 dataset is publicly available through the R package \texttt{speff2trial}. All code for the numerical studies, together with the synthetic data, the prompt used to obtain large language model predictions, and
the resulting predictions, is available at \url{https://github.com/wangrui24/FRT-with-predictions}.

\section*{Acknowledgment}
The authors are partially supported by the US National Institutes of Health.  The authors used Claude Code (Anthropic, Opus 5.5, 5.6) and Codex (OpenAI, Astra 6, 6.3) to assist with mathematical verification, code development, and manuscript preparation.

\bibliographystyle{apalike}
\bibliography{references}

@article{wu2021randomization,
  title={Randomization tests for weak null hypotheses in randomized experiments},
  author={Wu, Jason and Ding, Peng},
  journal={Journal of the American Statistical Association},
  volume={116},
  number={536},
  pages={1898--1913},
  year={2021},
  publisher={Taylor \& Francis}
}

@article{zhao2021covariate,
  title={Covariate-adjusted {Fisher} randomization tests for the average treatment effect},
  author={Zhao, Anqi and Ding, Peng},
  journal={Journal of Econometrics},
  volume={225},
  number={2},
  pages={278--294},
  year={2021},
  publisher={Elsevier}
}

@article{Robins01091994,
author = {James M. Robins and Andrea Rotnitzky and Lue Ping Zhao},
title = {Estimation of Regression Coefficients When Some Regressors are not Always Observed},
journal = {Journal of the American Statistical Association},
volume = {89},
number = {427},
pages = {846--866},
year = {1994},
publisher = {Taylor \& Francis},
doi = {10.1080/01621459.1994.10476818},


URL = { 
    
        https://doi.org/10.1080/01621459.1994.10476818
    
    

},
eprint = { 
    
        https://doi.org/10.1080/01621459.1994.10476818
    
    

}

}

@article{guo2023generalized,
  title={The generalized {Oaxaca-Blinder} estimator},
  author={Guo, Kevin and Basse, Guillaume},
  journal={Journal of the American Statistical Association},
  volume={118},
  number={541},
  pages={524--536},
  year={2023},
  publisher={Taylor \& Francis}
}

@article{Lin2013,
author = {Winston Lin},
title = {{Agnostic notes on regression adjustments to experimental data: Reexamining Freedman’s critique}},
volume = {7},
journal = {The Annals of Applied Statistics},
number = {1},
publisher = {Institute of Mathematical Statistics},
pages = {295 -- 318},
year = {2013},
doi = {10.1214/12-AOAS583},
URL = {https://doi.org/10.1214/12-AOAS583}
}

@article{Cohen2024noharmcali,
    author = {Cohen, P L and Fogarty, C B},
    title = {No-harm calibration for generalized {Oaxaca–Blinder} estimators},
    journal = {Biometrika},
    volume = {111},
    number = {1},
    pages = {331-338},
    year = {2024},
    month = {03},
    issn = {1464-3510},
    doi = {10.1093/biomet/asad036},
    url = {https://doi.org/10.1093/biomet/asad036},
    eprint = {https://academic.oup.com/biomet/article-pdf/111/1/331/56665720/asad036.pdf},
}

@article{neyman1923application,
  author  = {Neyman, Jerzy},
  title   = {On the application of probability theory to
             agricultural experiments: {E}ssay on principles},
  journal = {Roczniki Nauk Rolniczych},
  volume  = {10},
  pages   = {1--51},
  year    = {1923},
  note    = {In Polish. English translation of Section 9
             by D. M. Dabrowska and T. P. Speed,
             Statistical Science 5, 465--472 (1990)}
}

@article{lu2025conditional,
  title={Conditional cross-fitting for unbiased machine-learning-assisted covariate adjustment in randomized experiments},
  author={Lu, Xin and Shi, Lei and Liu, Hanzhong and Ding, Peng},
  journal={arXiv preprint arXiv:2508.15664},
  year={2025}
}

@book{Imbens_Rubin_2015, place={Cambridge}, title={Causal Inference for Statistics, Social, and Biomedical Sciences: An Introduction}, publisher={Cambridge University Press}, author={Imbens, Guido W. and Rubin, Donald B.}, year={2015}}

@book{fisher1935design,
  author    = {Fisher, Ronald A.},
  title     = {The Design of Experiments},
  year      = {1935},
  edition   = {1st},
  address   = {Edinburgh and London},
  publisher = {Oliver and Boyd}
}

@article{han2024introduction,
  title={An introduction to permutation processes (version 0.5)},
  author={Han, Fang},
  journal={arXiv preprint arXiv:2407.09664},
  year={2024}
}

@article{chung2013exact,
  title   = {Exact and asymptotically robust permutation tests},
  author  = {Chung, EunYi and Romano, Joseph P.},
  journal = {The Annals of Statistics},
  volume  = {41},
  number  = {2},
  pages   = {484--507},
  year    = {2013},
  doi     = {10.1214/13-AOS1090}
}

@article{angelopoulos2023prediction,
  title={Prediction-powered inference},
  author={Angelopoulos, Anastasios N and Bates, Stephen and Fannjiang, Clara and Jordan, Michael I and Zrnic, Tijana},
  journal={Science},
  volume={382},
  number={6671},
  pages={669--674},
  year={2023},
  publisher={American Association for the Advancement of Science}
}

@article{rubin1980comment,
  author  = {Rubin, Donald B.},
  title   = {Comment on ``Randomization Analysis of Experimental Data: The {Fisher} Randomization Test'' by {D. Basu}},
  journal = {Journal of the American Statistical Association},
  year    = {1980},
  volume  = {75},
  number  = {371},
  pages   = {591--593}
}

@Manual{speff2trial,
    title = {speff2trial: Semiparametric Efficient Estimation for a Two-Sample Treatment
Effect},
    author = {Michal Juraska and with contributions from Peter B. Gilbert and Xiaomin Lu and Min Zhang and Marie Davidian and Anastasios A. Tsiatis},
    year = {2022},
    note = {R package version 1.0.5},
    url = {https://CRAN.R-project.org/package=speff2trial},
  }

@article{li2017general,
  title={General forms of finite population central limit theorems with applications to causal inference},
  author={Li, Xinran and Ding, Peng},
  journal={Journal of the American Statistical Association},
  volume={112},
  number={520},
  pages={1759--1769},
  year={2017},
  publisher={Taylor \& Francis}
}

@article{welch1947generalization,
  title     = {The generalization of `{Student's}' problem when several different population variances are involved},
  author    = {Welch, Bernard L.},
  journal   = {Biometrika},
  volume    = {34},
  number    = {1--2},
  pages     = {28--35},
  year      = {1947},
  publisher = {Oxford University Press}
}

@article{xu2026BKA,
    author = {Xu, Z and Witten, D and Shojaie, A},
    title = {Semiparametrically efficient semi-supervised statistical inference},
    journal = {Biometrika},
    volume = {113},
    number = {4},
    pages = {asag050},
    year = {2026},
    month = {12},
    issn = {1464-3510},
    doi = {10.1093/biomet/asag050},
    url = {https://doi.org/10.1093/biomet/asag050},
    eprint = {https://academic.oup.com/biomet/article-pdf/113/4/asag050/72608649/asag050.pdf},
}

@article{rosenbaum2002covariance,
  title={Covariance adjustment in randomized experiments and observational studies},
  author={Rosenbaum, Paul R},
  journal={Statistical Science},
  volume={17},
  number={3},
  pages={286--327},
  year={2002},
  publisher={Institute of Mathematical Statistics}
}

@article{ji2026predictions,
  title={Predictions as Surrogates: Revisiting Surrogate Outcomes in the Age of {AI}},
  author={Ji, Wenlong and Lei, Lihua and Zrnic, Tijana},
  journal={Biometrika},
  volume={113},
  number={4},
  pages={asag053},
  year={2026},
  publisher={Oxford University Press}
}

@article{gagnon2023precise,
  title={Precise unbiased estimation in randomized experiments using auxiliary observational data},
  author={Gagnon-Bartsch, Johann A and Sales, Adam C and Wu, Edward and Botelho, Anthony F and Erickson, John A and Miratrix, Luke W and Heffernan, Neil T},
  journal={Journal of Causal Inference},
  volume={11},
  number={1},
  pages={20220011},
  year={2023},
  publisher={De Gruyter}
}

@article{ding2018randomization,
  title={A randomization-based perspective on analysis of variance: a test statistic robust to treatment effect heterogeneity},
  author={Ding, Peng and Dasgupta, Tirthankar},
  journal={Biometrika},
  volume={105},
  number={1},
  pages={45--56},
  year={2018},
  publisher={Oxford University Press}
}

@article{song2026demystifying,
	author = {Song, Yilin and Kluger, Dan M. and Parikh, Harsh and Gu, Tian},
	journal = {Harvard Data Science Review},
	number = {4},
	year = {2026},
	month = {nov 13},
	note = {https://hdsr.mitpress.mit.edu/pub/dwrc1xcp},
	publisher = {The MIT Press},
	title = {Demystifying {Prediction}-{Powered} {Inference}},
	volume = {8},
}

@article{athey2024using,
  title={Using {Wasserstein} generative adversarial networks for the design of {Monte Carlo} simulations},
  author={Athey, Susan and Imbens, Guido W and Metzger, Jonas and Munro, Evan},
  journal={Journal of Econometrics},
  volume={240},
  number={2},
  pages={105076},
  year={2024},
  publisher={Elsevier}
}

\newpage
\begin{center}
\Large Supplementary material: \PaperTitle
\end{center}
\renewcommand{\thesection}{S\arabic{section}}
\setcounter{page}{1}
\setcounter{section}{0}
\renewcommand{\thefigure}{S.\arabic{figure}}
\setcounter{figure}{0}
\renewcommand{\thetable}{S\arabic{table}}
\setcounter{table}{0}
\renewcommand{\thetheorem}{S\arabic{theorem}}
\setcounter{theorem}{0}
\renewcommand{\theproposition}{S\arabic{proposition}}
\setcounter{proposition}{0}
\renewcommand{\thelemma}{S\arabic{lemma}}
\setcounter{lemma}{0}
\renewcommand{\theremark}{S\arabic{remark}}
\setcounter{remark}{0}
\renewcommand{\theassumption}{S\arabic{assumption}}
\setcounter{assumption}{0}
\renewcommand{\thecorollary}{S\arabic{corollary}}
\setcounter{corollary}{0}
\setcounter{equation}{0}
\renewcommand{\theequation}{S\arabic{equation}}
\ifdefined\theHsection\renewcommand{\theHsection}{supp.\arabic{section}}\fi
\ifdefined\theHtheorem\renewcommand{\theHtheorem}{supp.\arabic{theorem}}\fi
\ifdefined\theHproposition\renewcommand{\theHproposition}{supp.\arabic{proposition}}\fi
\ifdefined\theHlemma\renewcommand{\theHlemma}{supp.\arabic{lemma}}\fi
\ifdefined\theHremark\renewcommand{\theHremark}{supp.\arabic{remark}}\fi
\ifdefined\theHassumption\renewcommand{\theHassumption}{supp.\arabic{assumption}}\fi
\ifdefined\theHcorollary\renewcommand{\theHcorollary}{supp.\arabic{corollary}}\fi
\ifdefined\theHequation\renewcommand{\theHequation}{supp.\arabic{equation}}\fi

\section{Notation and preliminary results}
\subsection{Notation reminder}
All arrays are triangular arrays indexed by $N$; the index $N$ on individual entries is suppressed. The potential outcomes $Y_i(1),Y_i(0)$ and covariates $X_i$ are fixed, and
\begin{align*}
[N]&=\{1,\ldots,N\},\qquad N_0=N-N_1,\qquad p_{z,N}=N_z/N,\\
\mathcal Z_N&=\{w\in\{0,1\}^N:\textstyle\sum_iw_i=N_1\},\qquad Z\sim\operatorname{Unif}(\mathcal Z_N),\\
Y_i&=Z_iY_i(1)+(1-Z_i)Y_i(0),\qquad \tau_i=Y_i(1)-Y_i(0),\qquad
\tau_N=N^{-1}\sum_i\tau_i.
\end{align*}
For scalar arrays $a,b$, products and powers are entrywise. Write
\begin{align*}
M_N(a)&=N^{-1}\sum_i a_i,\qquad \|a\|_N^2=N^{-1}\sum_i a_i^2,\\
S_N(a,b)&=(N-1)^{-1}\sum_i\{a_i-M_N(a)\}\{b_i-M_N(b)\},\qquad
S_N^2(a)=S_N(a,a).
\end{align*}

For a scalar array $a$ and $w\in \mathcal{Z}_N$, define
\begin{align*}
&\widehat{M}_{z}(a;w)=\frac1{N_z}\sum_{i:w_i=z}a_i,\\
&\widehat{S}_z^2(a;w)=(N_z-1)^{-1}\sum_{i:w_i=z}\{a_i-\widehat{M}_z(a;w)\}^2.
\end{align*}
Write $\widehat M_z(a)=\widehat M_z(a;Z)$.

For $J\subseteq[N]$ with $|J|\geq2$, define
\begin{align*}
M_J(a)&=|J|^{-1}\sum_{i\in J}a_i,\\
S_J(a,b)&=(|J|-1)^{-1}\sum_{i\in J}\{a_i-M_J(a)\}\{b_i-M_J(b)\},\qquad
S_J^2(a)=S_J(a,a).
\end{align*}
Thus $\widehat{M}_{z}(a;w)=M_{J_z(w)}(a)$ and $\widehat{S}_z^2(a;w)=S_{J_z(w)}^2(a)$, where $J_z(w)=\{i:w_i=z\}$. For vector arrays, $\|a\|_N^2=N^{-1}\sum_i\|a_i\|_2^2$ and $S_N(a,b)$ is the corresponding covariance matrix.

The oracle predictions $m_z$ are deterministic; the fitted predictions $\widehat m_z$ may depend on the observed data. Define
\begin{align*}
&q_i
= p_{0,N}Y_i(1)+p_{1,N}Y_i(0),
&
g_i
&= p_{0,N}m_{1,i}+p_{1,N}m_{0,i},
&
\widehat g_i
&= p_{0,N}\widehat m_{1,i}+p_{1,N}\widehat m_{0,i},
\\
&r_i(z)
= Y_i(z)-g_i,
&
r_i
&= r_i(Z_i),
&
\widehat r_i
&= Y_i-\widehat g_i,
\\
&e_i(z)
= Y_i(z)-m_{z,i},
&
e_i
&= e_i(Z_i),
&
\widehat e_i
&= Y_i-\widehat m_{Z_i,i},
\\
&\delta_i
= m_{1,i}-m_{0,i},
& \widehat{\delta}_i
  &= \widehat{m}_{1,i}-\widehat{m}_{0,i},&
\eta_i
&= e_i(1)-e_i(0)
 = \tau_i-\delta_i.
\end{align*}

For generic prediction arrays $u_1,u_0$,
\[
\widehat\tau(Y,w;u_1,u_0)=\frac{1}{N}\sum_{i=1}^N\left\{
\frac{w_i(Y_i-u_{1,i})}{p_{1,N}}-
\frac{(1-w_i)(Y_i-u_{0,i})}{p_{0,N}}+u_{1,i}-u_{0,i}\right\}.
\]
The observed estimator is $\widehat\tau=\widehat\tau(Y,Z;\widehat m_1,\widehat m_0)$. Its population variance targets are
\begin{align*}
&S_{\mathrm{CR},N}^2=\frac{S_N^2(r(1))}{N_1}+\frac{S_N^2(r(0))}{N_0},\\
&S_{\mathrm{GB},N}^2=\frac{S_N^2(e(1))}{N_1}+\frac{S_N^2(e(0))}{N_0},\\
&V_N^2=S_{\mathrm{CR},N}^2-\frac{S_N^2(\tau)}N
=S_{\mathrm{GB},N}^2-\frac{S_N^2(\eta)}N.
\end{align*}

The variance estimators and the test statistics are defined as
\begin{align*}
\widehat S_{\mathrm{CR},N}^2&=\frac{\widehat S_1^2(\widehat r;Z)}{N_1}
                  +\frac{\widehat S_0^2(\widehat r;Z)}{N_0},\\
\widehat S_{\mathrm{GB},N}^2&=\frac{\widehat S_1^2(Y-\widehat m_1;Z)}{N_1}
                  +\frac{\widehat S_0^2(Y-\widehat m_0;Z)}{N_0},\\
T_{\mathrm{CR},N}&=\widehat\tau/\widehat S_{\mathrm{CR},N},\\
T_{\mathrm{GB},N}&=\widehat\tau/\widehat S_{\mathrm{GB},N}.
\end{align*}

Let $\mathcal F_N$ contain the observed data, fitted predictions, and auxiliary fitting randomness. Given $\mathcal F_N$, $Z^\pi$ is a fresh uniform assignment from $\mathcal Z_N$. Write
$\Delta_\pi a=\widehat M_1(a;Z^\pi)-\widehat M_0(a;Z^\pi)$. For frozen predictions,
\begin{align*}
&\widehat\tau^\pi=\widehat\tau(Y,Z^\pi;\widehat m_1,\widehat m_0)=\Delta_\pi\widehat r,\\
 &(\widehat S^\pi_{\mathrm{CR},N})^2=\frac{\widehat S_1^2(\widehat r;Z^\pi)}{N_1}
                  +\frac{\widehat S_0^2(\widehat r;Z^\pi)}{N_0},\\
&(\widehat S^\pi_{\mathrm{GB},N})^2=\frac{\widehat S_1^2(Y-\widehat m_1;Z^\pi)}{N_1}
                  +\frac{\widehat S_0^2(Y-\widehat m_0;Z^\pi)}{N_0},\\
&T^\pi_{\mathrm{CR},N}=\widehat\tau^\pi/\widehat S^\pi_{\mathrm{CR},N},\\
&T^\pi_{\mathrm{GB},N}=\widehat\tau^\pi/\widehat S^\pi_{\mathrm{GB},N},\\
&D_{\mathrm{CR},N}^2=(N_1^{-1}+N_0^{-1})S_N^2(\widehat r),\\
&D_{\mathrm{GB},N}^2=\frac{S_N^2(Y-\widehat m_1)}{N_1} +\frac{S_N^2(Y-\widehat m_0)}{N_0},\\ &\rho_N^2=D_{\mathrm{CR},N}^2/D_{\mathrm{GB},N}^2.
\end{align*}
For two-sided tests, when the standard error is zero, define $T$
to be $0$, $+\infty$, or $-\infty$ according as the
numerator is zero, positive, or negative, respectively.

We denote the deterministic mixture variance in Section~3.2 by
\begin{align*}
S^2_{\mathrm{mix},N}(a(1),a(0))
&=\sum_{z=0}^1p_{z,N}M_N(a(z)^2)-\left\{\sum_{z=0}^1p_{z,N}M_N(a(z))\right\}^2\\
&=\frac{N-1}{N}\sum_{z=0}^1p_{z,N}S_N^2(a(z))+p_{1,N}p_{0,N}\{M_N(a(1))-M_N(a(0))\}^2.
\end{align*}

For calibration, let $\widehat L_i$ denote the feature vector defined in
Section~\ref{subsec:linear calibration}, and let $L_i$ denote its fixed oracle counterpart. These
vectors exclude the intercept and may contain arm-specific predictions
and selected baseline covariates. A common prediction enters only once.
For $z\in\{0,1\}$, let $f_z$ be the vector of fitted values from the
finite-population OLS regression of $Y_i(z)$ on an intercept and $L_i$.
Write $\epsilon(z)=Y(z)-f_z$ and
$\eta_{\mathrm{cal}}=\epsilon(1)-\epsilon(0)$. Then
\[
S_{\mathrm{cal},\mathrm{GB},N}^2
=
\frac{S_N^2(\epsilon(1))}{N_1}
+
\frac{S_N^2(\epsilon(0))}{N_0},
\qquad
V_{\mathrm{cal},N}^2
=
S_{\mathrm{cal},\mathrm{GB},N}^2
-
\frac{S_N^2(\eta_{\mathrm{cal}})}{N}.
\]
The fitted array $\widehat f_z$ is obtained by regressing the observed
outcome $Y_i$ on an intercept and $\widehat L_i$ among units with $Z_i=z$
and evaluating the fitted regression for all $N$ units. In Section~\ref{subsec:linear calibration} only, for each permuted
assignment $Z^\pi$, we hold the observed outcomes and the entire feature
matrix $\widehat L$ fixed and repeat this procedure among units with
$Z_i^\pi=z$ to obtain $\widehat f_z^\pi$. In Section~4.3, the calibrated predictions $\widehat f_z$ are held fixed.

\subsection{A result on conditional cross-fitting}

\begin{proposition}
    Suppose treatment is assigned according to complete randomization, with \(p_{z,N}\to p_z\in(0,1)\), for \(z=0,1\). Consider the split-by-treatment conditional cross-fitting procedure of \citet{lu2025conditional}, for compatible fold sizes, so that the two folds satisfy $\frac{N_z^{[q]}}{N^{[q]}}=p_{z,N}, q=1,2,z=0,1.$ Suppose further that, for \(q=1,2\) and \(z=0,1\), $\left\|\widehat m_z^{[-q]}-m_z\right\|_N=o_p(1).$ Then the cross-fitted predictions \(\widehat m_{z,i}=\widehat m_z^{[-q]}(X_i)\) for \(i\in S^{[q]}\) satisfy

    \[
    \|\widehat m_z-m_z\|_N=o_p(1)
    \]
    and
\[
\frac1{\sqrt N}\sum_{i=1}^N
\left\{1-\frac{1(Z_i=z)}{p_{z,N}}\right\}
(\widehat m_{z,i}-m_{z,i})
=o_p(1).
\]
\end{proposition}
\begin{proof}
    The $L_2$ convergence follows from the triangle inequality. Fix $z\in\{0,1\}$. By Proposition 2 of \citet{lu2025conditional},
conditional on $(S^{[1]},S^{[2]})$, the treatment assignments in
the two folds are independent complete randomizations. Moreover,
for $i\in S^{[q]}$,
\[
P(Z_i=z\mid S^{[1]},S^{[2]})
=\frac{N_z^{[q]}}{N^{[q]}}
=p_{z,N}.
\]
Their conditional variance condition (Assumption 2 of \citet{lu2025conditional}) also holds:
by their Lemma S1(ii), for any fixed array $(a_i)_{i=1}^N$,
\[
\operatorname{Var}\!\left(
\frac1N\sum_{i\in S^{[q]}}
\frac{\mathbf 1(Z_i=z)}{p_{z,N}}a_i
\,\middle|\,S^{[1]},S^{[2]}
\right)
\le
\frac{2(1-p_{z,N})}{p_{z,N}N^2}
\sum_{i\in S^{[q]}}a_i^2.
\]
The coefficient is uniformly bounded for all sufficiently large $N$.

For each $q$, let $\mathcal G_q$ be the $\sigma$-field generated by the fold memberships, the training
fold data and the independent fitting randomness. Conditional on $\mathcal G_q$,
the validation errors $b_i=\widehat m_z^{[-q]}(X_i)-m_{z,i}$ are fixed
and the assignment in fold $q$ is still completely randomized. Thus
\[
U_{q,z}=\frac1{\sqrt N}\sum_{i\in S^{[q]}}
\left\{1-\frac{\mathbf 1(Z_i=z)}{p_{z,N}}\right\}b_i
\]
has conditional mean zero and
\[
\operatorname{Var}(U_{q,z}\mid\mathcal G_q)
\le \frac{C}{N}\sum_{i\in S^{[q]}}b_i^2
\le C\|\widehat m_z^{[-q]}-m_z\|_N^2=o_p(1).
\]
For each $\varepsilon>0$, conditional Chebyshev's inequality bounds
$P(|U_{q,z}|>\varepsilon\mid\mathcal G_q)$ by
$\min\{1,\operatorname{Var}(U_{q,z}\mid\mathcal G_q)/\varepsilon^2\}$.
This bound converges to zero in probability and is bounded by one,
so its expectation tends to zero. Hence $U_{q,z}=o_p(1)$.
Summing over $q=1,2$ and using the definition of the cross-fitted
predictions proves the claim.
\end{proof}

\subsection{Probability conventions}
All unqualified probability statements are with respect to the original complete randomization and any auxiliary fitting randomness. Conditional permutation probability and expectation are denoted by $P_\pi$ and $\mathbbm E_\pi$. We write $R_N=o_{P_\pi}(1)$ in probability to mean that, for every $\varepsilon>0$,
\[
P_\pi(|R_N|>\varepsilon\mid\mathcal F_N)\xrightarrow{p}0.
\]
The analogous conditional tightness convention defines $O_{P_\pi}(1)$.

\subsection{Sampling moments and perturbations}
\begin{lemma}[Sampling moments and $L_2$ perturbations]
\label{lem:sampling-moments}
Fix $c\in(0,1/2)$. For each $N$, let $c\leq n/N\leq1-c$ and $I\sim\operatorname{Unif}\{w\in\{0,1\}^N:\textstyle\sum_iw_i=n\},J(I)=\{i:I_i=1\}$. The following statements hold as $N\to\infty$.
\begin{enumerate}
\item \textnormal{Sampling moments.} For deterministic arrays $a,b$ satisfying
\[\sup_N\{M_N(a^4)+M_N(b^4)\}<\infty,\]
we have
\begin{align*}
&M_{J(I)}(a)-M_N(a)=O_p(N^{-1/2}),\\
&M_{J(I)}(b)-M_N(b)=O_p(N^{-1/2}),\\
&M_{J(I)}(ab)-M_N(ab)=O_p(N^{-1/2}),\\
&S_{J(I)}(a,b)-S_N(a,b)=O_p(N^{-1/2}).
\end{align*}
Taking $b=a$ gives the rates for second moments and variances.

\item \textnormal{Uniform perturbations.} Let $a,b,\widehat a,\widehat b$ be possibly random arrays, not necessarily independent of $I$, with
\[
\|a\|_N+\|b\|_N=O_p(1),\qquad
\|\widehat a-a\|_N+\|\widehat b-b\|_N=o_p(1).
\]
For $\mathcal J_N(c)=\{J\subseteq[N]:|J|\geq cN,\ |J|\geq2\}$,
\begin{align*}
\sup_{J\in\mathcal J_N(c)}|M_J(\widehat a)-M_J(a)|&=o_p(1),\\
\sup_{J\in\mathcal J_N(c)}|M_J(\widehat b)-M_J(b)|&=o_p(1),\\
\sup_{J\in\mathcal J_N(c)}|M_J(\widehat a\widehat b)-M_J(ab)|&=o_p(1),\\
\sup_{J\in\mathcal J_N(c)}|S_J(\widehat a,\widehat b)-S_J(a,b)|&=o_p(1).
\end{align*}
These include $J=[N]$. Taking $b=a$ and $\widehat b=\widehat a$ gives the second-moment and variance perturbations.

\item \textnormal{Observed mixture.} Let $Z\sim\operatorname{Unif}(\mathcal Z_N)$ with $c\leq p_{1,N}\leq1-c$. For deterministic $a(1),a(0)$ satisfying
\[
\sup_N\sum_{z=0}^1M_N(a(z)^4)<\infty,\qquad
 a_i=Z_i a_i(1)+(1-Z_i)a_i(0),
\]
we have
\begin{align*}
M_N(a)-\sum_{z=0}^1p_{z,N}M_N(a(z))&=O_p(N^{-1/2}),\\
M_N(a^2)-\sum_{z=0}^1p_{z,N}M_N(a(z)^2)&=O_p(N^{-1/2}),\\
S_N^2(a)-S^2_{\mathrm{mix},N}(a(1),a(0))&=O_p(N^{-1/2}).
\end{align*}
\end{enumerate}
\end{lemma}
\begin{proof}
For any deterministic array $v$, simple random sampling gives
\begin{equation}
\mathbbm E[M_{J(I)}(v)]=M_N(v),\quad
\operatorname{Var}[M_{J(I)}(v)]
=\left(\frac1n-\frac1N\right)S_N^2(v).
\label{eq:srs-moments}
\end{equation}
For part 1, the moment assumption implies
\begin{align*}
    & M_N(a^2)+M_N(b^2)=O(1),\\
    & M_N(a^2b^2)\leq[M_N(a^4)M_N(b^4)]^{1/2}=O(1).
\end{align*}
Apply \eqref{eq:srs-moments} to $v=a,b,ab$. Each variance is $O(N^{-1})$, so Chebyshev's inequality proves the first three rates.  For the fourth rate, let $J=J(I)$, $\mu_a=M_N(a)$, $\mu_b=M_N(b)$ and $\Delta_a=M_J(a)-M_N(a),
\Delta_b=M_J(b)-M_N(b),
\Delta_{ab}=M_J(ab)-M_N(ab)$. The first three conclusions of the lemma imply
\begin{align*}
    &\Delta_a=O_p(N^{-1/2}),\\
&\Delta_b=O_p(N^{-1/2}),\\
&\Delta_{ab}=O_p(N^{-1/2}).
\end{align*}
The bounded fourth-moment assumption gives
\begin{align*}
    &|M_{N}(a)|
\leq M_N(|a|)
\leq [M_N(a^4)]^{1/4}
=O(1),\\
&|M_{N}(b)|
\leq [M_N(b^4)]^{1/4}
=O(1).
\end{align*}

Consequently, $M_J(a) = O_p(1)$, $M_J(b) = O_p(1)$. Expanding the product of sample means yields
\begin{align*}
M_J(a)M_J(b)-\mu_a\mu_b
&=(\mu_a+\Delta_a)(\mu_b+\Delta_b)-\mu_a\mu_b\\
&=\mu_a\Delta_b+\mu_b\Delta_a+\Delta_a\Delta_b\\
&=O_p(N^{-1/2})+O_p(N^{-1/2})+O_p(N^{-1})\\
&=O_p(N^{-1/2}).
\end{align*}

Define
\begin{align*}
    & C_J=M_J(ab)-M_J(a)M_J(b),\\
& C_N=M_N(ab)-M_N(a)M_N(b).
\end{align*}
It follows that
\begin{align*}
C_J-C_N
&=\Delta_{ab}
  -\mu_a\Delta_b-\mu_b\Delta_a-\Delta_a\Delta_b=O_p(N^{-1/2}).
\end{align*}
Moreover, Cauchy--Schwarz gives
\[
|M_N(ab)|
\leq [M_N(a^2)M_N(b^2)]^{1/2}
=O(1),
\]
so $C_N=O(1)$. 

Using the covariance identities $S_J(a,b)=\frac{n}{n-1}C_J,$ $S_N(a,b)=\frac{N}{N-1}C_N,$ we obtain the exact decomposition
\begin{align*}
S_J(a,b)-S_N(a,b)
&=\frac{n}{n-1}(C_J-C_N)
 +\left\{\frac{n}{n-1}-\frac{N}{N-1}\right\}C_N.
\end{align*}
Therefore, we have $S_J(a,b)-S_N(a,b) = O_p(N^{-1/2})$.

For part 2, put $d=\widehat a-a$, $e=\widehat b-b$. For every array $v$ and $J\in\mathcal J_N(c)$, the deterministic inequalities $M_J(v^2)\leq c^{-1}\|v\|_N^2$, 
$|M_J(v)|\leq c^{-1/2}\|v\|_N$ bound the two mean perturbations uniformly. Cauchy--Schwarz also gives
\begin{align*}
\sup_{J\in\mathcal J_N(c)}|M_J(\widehat a\widehat b)-M_J(ab)|
&\leq c^{-1}\{\|a\|_N\|e\|_N+\|b\|_N\|d\|_N+\|d\|_N\|e\|_N\}\\
&=o_p(1).
\end{align*}
Since the means are uniformly $O_p(1)$, applying these bounds to
$S_J(a,b)=\frac{|J|}{|J|-1}\{M_J(ab)-M_J(a)M_J(b)\}$ and its
perturbed counterpart proves the uniform covariance bound in part 2.

For part 3, for $k=1,2$, $M_N(a^k)=\sum_{z=0}^1p_{z,N}M_{J_z(Z)}(a(z)^k).$ Part 1 gives the first two asserted moment rates. Put $\mu_N=\sum_zp_{z,N}M_N(a(z))$ and  $\nu_N=\sum_zp_{z,N}M_N(a(z)^2)$. Since $\mu_N=O(1)$,
\[
S_N^2(a)=\frac N{N-1}(\nu_N-\mu_N^2)+O_p(N^{-1/2}).
\]
Since $\nu_N-\mu_N^2=S^2_{\mathrm{mix},N}(a(1),a(0))=O(1)$,
the factor $N/(N-1)$ changes this term by only $O(N^{-1})$,
which is absorbed into the $O_p(N^{-1/2})$ remainder.
This proves the last assertion.
\end{proof}

\begin{lemma}[A deterministic studentized random-partition limit]
\label{lem:partition}
Let $a=(a_i)_{i=1}^N$ be deterministic, $p_{1,N}\to p_1\in(0,1)$, $S_N^2(a)\to\sigma_a^2>0$ and $\frac{\max_i\{a_i-M_N(a)\}^2}{N}\to0.$ For $W$ uniform on $\mathcal Z_N$, let
$D_a^2=(N_1^{-1}+N_0^{-1})S_N^2(a)$. Then
\begin{align*}
    & \frac{ \widehat{M}_1(a;W)-\widehat{M}_0(a;W)}{D_a}\rightsquigarrow N(0,1),\\
    &\widehat{S}_z^2(a;W)-S_N^2(a)\xrightarrow{P_W}0.
\end{align*}
More generally, a deterministic array with bounded second moments and maximum squared centered entry $o(N)$ has sample variance consistent in absolute error, without requiring a positive limiting variance.
\end{lemma}
\begin{proof}
Let $u_i=a_i-M_N(a)$. The no-dominant-unit condition is
$\max_i u_i^2/\sum_{i=1}^N u_i^2\to0$. For a uniform permutation $\pi$ of $[N]$,
$\sum_i W_i u_i$ has the same distribution as $\sum_i d_{i,\pi(i)}$, where
$d_{ij}=u_i\{\mathbf 1(j\le N_1)-p_{1,N}\}$. All row and column sums vanish.
By \eqref{eq:srs-moments}, the variance of this sum is
$\sigma_N^2=N_1N_0 S_N^2(a)/N$. Since both arm fractions have positive limits,
$\max_{i,j}|d_{ij}|/\sigma_N\le\max_i|u_i|/\sigma_N\to0$.
The combinatorial CLT therefore applies (Corollary 3.2 of
\citet{han2024introduction}; see also \citet{li2017general}). The identity
\[
\widehat{M}_1(a;W)-\widehat{M}_0(a;W)
=\left(\frac1{N_1}+\frac1{N_0}\right)\sum_i W_i u_i
\]
and \eqref{eq:srs-moments} give its variance exactly as $D_a^2$ and hence the claimed normal limit.

For completeness, consistency of studentization needs no fourth-moment assumption here. Equation \eqref{eq:srs-moments} applied to $u_i^2$ gives
\begin{align*}
\operatorname{Var}_W\left(\frac1{N_z}\sum_{i:W_i=z}u_i^2\right)
&\leq\left(\frac1{N_z}-\frac1N\right)\frac1{N-1}\sum_i u_i^4\\
&\leq O(N^{-1})\max_i u_i^2\frac1{N-1}\sum_i u_i^2=o(1).
\end{align*}
Its expectation is $M_N(u^2)$. Also $\widehat{M}_z(u;W)=O_{P_W}(N^{-1/2})$ whenever the second moments are bounded. Therefore
\[
\widehat S_z^2(a;W)=\frac{N_z}{N_z-1}
\left[\frac1{N_z}\sum_{i:W_i=z}u_i^2-\widehat{M}_z(u;W)^2\right]
=S_N^2(a)+o_{P_W}(1).
\]
The last argument also proves the final assertion when the limiting variance is zero or has not been specified. The CLT is used only when the variance has a positive limit.
\end{proof}

\begin{lemma}
  [Conditional finite-population CLT in probability]  Let \(A_N=(A_{N,1},\ldots,A_{N,N})\) be a possibly random array measurable with respect to \(\mathcal F_N\). Conditional on \(\mathcal F_N\), let \(Z^\pi\) be a uniform complete-randomization assignment with \(N_1/N\to p_1\in(0,1)\).
Suppose
\[
S_N^2(A_N)\xrightarrow{p}\sigma^2>0
\]

and
\[
\frac1N\max_{1\le i\le N}
\{A_{N,i}-M_N(A_N)\}^2
\xrightarrow{p}0.
\]

Define
\[
D_N^2
=
\left(\frac1{N_1}+\frac1{N_0}\right)S_N^2(A_N).
\]

Then
\[
{
\sup_{t\in\mathbb R}
\left|
P_\pi\left(
\frac{
\widehat M_1(A_N;Z^\pi)
-\widehat M_0(A_N;Z^\pi)
}{D_N}\le t
\;\middle|\;\mathcal F_N
\right)
-\Phi(t)
\right|
\xrightarrow{p}0.
}
\]
\label{lemma:conditional finite-population CLT}
\end{lemma}

\begin{proof}[Proof of Lemma S3]
Throughout, $W$ is a uniform draw from $\mathcal Z_N$, independent of everything else. On the
event $\{D_N=0\}$ the ratio is set to $0$; this event is asymptotically negligible.

For a deterministic $a\in\mathbb R^N$ put
$u_i=a_i-M_N(a)$ and $D_N^2(a)=(N_1^{-1}+N_0^{-1})S_N^2(a)$. Since
$N_1\widehat M_1(a;w)+N_0\widehat M_0(a;w)=NM_N(a)$,
\begin{equation}\label{eq:S3-contrast}
\widehat M_1(a;w)-\widehat M_0(a;w)=\Bigl(\frac1{N_1}+\frac1{N_0}\Bigr)\sum_{i=1}^N w_iu_i .
\end{equation}
Define $X_N(a,w)=(\widehat M_1(a;w)-\widehat M_0(a;w))/D_N(a)$ if $D_N(a)>0$ and $X_N(a,w)=0$
otherwise. Also define
\begin{align*}
    H_N(a;t)&=P(X_N(a,W)\le t)=|\mathcal Z_N|^{-1}\sum_{w\in\mathcal Z_N}\mathbf 1\{X_N(a,w)\le t\},\\
\kappa_N(a)&=\sup_{t\in\mathbb R}|H_N(a;t)-\Phi(t)|.
\end{align*}
For each $t$, $a\mapsto H_N(a;t)$ is Borel. For each $a$, $t\mapsto H_N(a;t)-\Phi(t)$ is
right-continuous. So the supremum can be taken over rational $t$, and $\kappa_N$ is Borel.
Conditional on $\mathcal F_N$, $Z^\pi$ is uniform on $\mathcal Z_N$ and independent of the
$\mathcal F_N$-measurable array $A_N$. Therefore, $P_\pi(X_N(A_N,Z^\pi)\le t\mid\mathcal F_N)=H_N(A_N;t)$ almost surely, for all
rational $t$ at once. Hence
\[
\sup_{t\in\mathbb R}\Bigl| P_\pi\Bigl(\frac{\widehat M_1(A_N;Z^\pi)-\widehat M_0(A_N;Z^\pi)}{D_N}\le t\Bigm|\mathcal F_N\Bigr)-\Phi(t)\Bigr|
=\kappa_N(A_N)\quad\text{a.s.},
\]
and it suffices to show that $\kappa_N(A_N)\xrightarrow{p}0$.

 A sequence of random variables converges to $0$ in
probability if and only if every subsequence has a further subsequence along which it converges to
$0$ almost surely. Fix a subsequence $\{N'\}$. Both $S_N^2(A_N)$ and $\frac1N\max_{1\le i\le N}
\{A_{N,i}-M_N(A_N)\}^2$ converge in probability, so
there is a further subsequence $\{N''\}\subseteq\{N'\}$ and an event $\Omega_0$ with
$\mathbb P(\Omega_0)=1$ on which, along $\{N''\}$,
\begin{equation}\label{eq:S3-as}
S_N^2(A_N)\to\sigma^2>0,\qquad \frac1N\max_{1\le i\le N}\{A_{N,i}-M_N(A_N)\}^2\to0 .
\end{equation}

Fix $\omega\in\Omega_0$ and set
$a_N=A_N(\omega)$, a deterministic array, with $u_i=a_{N,i}-M_N(a_N)$. By \eqref{eq:S3-as},
$D_N(a_N)>0$ for all large $N''$, and
\[
\frac{\max_iu_i^2}{\sum_{i=1}^Nu_i^2}
=\frac{N^{-1}\max_iu_i^2}{(N-1)N^{-1}S_N^2(a_N)}\longrightarrow\frac{0}{\sigma^2}=0 .
\]
This is the Lindeberg-type condition. Together with $N_1/N\to p_1\in(0,1)$, the
combinatorial CLT for simple random sampling (Lemma~\ref{lem:partition}, i.e.\ Corollary~3.2 of \citet{han2024introduction}) applies to
$\sum_iW_iu_i$. Lemma~\ref{lem:partition} is stated for a full sequence, but its proof uses only these limits, so it
holds along $\{N''\}$. By \eqref{eq:S3-contrast} and \eqref{eq:srs-moments},
$\operatorname{Var}(\widehat M_1(a_N;W)-\widehat M_0(a_N;W))=D_N^2(a_N)$. Hence
$X_N(a_N,W)\rightsquigarrow N(0,1)$ along $\{N''\}$.

$\Phi$ is continuous, so by P\'olya's theorem weak convergence of
$H_N(a_N;\cdot)$ to $\Phi$ is uniform in $t$. That is, $\kappa_{N''}(A_{N''}(\omega))\to0$. This
holds for every $\omega\in\Omega_0$, so $\kappa_{N''}(A_{N''})\to0$ almost surely. Therefore,
$\kappa_N(A_N)\xrightarrow{p}0$, completing the proof.
\end{proof}

To deal with permuted studentized-test statistics, we will use the following conditional Slutsky lemma:
\begin{lemma}[Conditional Slutsky for studentized permutation statistics]\label{lem:S4-slutsky}
Let $X_N$ and $R_N$ be measurable functions of $(\mathcal F_N,Z^\pi)$.
\begin{enumerate}
\item[(a)] Suppose that
\[
\kappa_N:=\sup_{t\in\mathbb R}\bigl| P_\pi(X_N\le t\mid\mathcal F_N)-\Phi(t)\bigr|\xrightarrow{p}0,
\]
and that $R_N-k=o_{P_\pi}(1)$ in probability for a constant $k\in(0,\infty)$. Then
\[
\sup_{t\in\mathbb R}\bigl| P_\pi(R_NX_N\le t\mid\mathcal F_N)-\Phi(t/k)\bigr|\xrightarrow{p}0 .
\]
\item[(b)] Under the conditions of (a),
\[
\sup_{t\ge0}\Bigl| P_\pi(|R_NX_N|\ge t\mid\mathcal F_N)-2(1-\Phi(t/k))\Bigr|\xrightarrow{p}0 .
\]
\end{enumerate}
\end{lemma}

\begin{proof}
All probabilities $ P_\pi(\cdot)$ below are conditional on $\mathcal F_N$; we suppress this.

\emph{Part (a).} For $K>0$, we have
\[
P_\pi(|X_N|>K)\le\{1-\mathbb P_\pi(X_N\le K)\}+\mathbb P_\pi(X_N\le-K)
\le2\{1-\Phi(K)\}+2\kappa_N .
\]
Therefore, $X_N$ is tight.

Let $\Delta_N=R_NX_N-kX_N=(R_N-k)X_N$. For $\varepsilon,K>0$, we have
\[
 P_\pi(|\Delta_N|>\varepsilon)\le\mathbb P_\pi(|X_N|>K)+ P_\pi(|R_N-k|>\varepsilon/K)
\le2\{1-\Phi(K)\}+2\kappa_N+\mathbb P_\pi(|R_N-k|>\varepsilon/K).
\]
Given $\eta>0$, choose $K$ with $2\{1-\Phi(K)\}<\eta/2$. Then
$ P\{  P_\pi(|\Delta_N|>\varepsilon)>\eta\}\le
  P\{2\kappa_N+  P_\pi(|R_N-k|>\varepsilon/K)>\eta/2\}\to0$. Hence
$\Delta_N=o_{P_\pi}(1)$ in probability.

For every $t\in\mathbb R$ and $\varepsilon>0$,
\[
  P_\pi(kX_N\le t-\varepsilon)- P_\pi(|\Delta_N|>\varepsilon)
\le  P_\pi(R_NX_N\le t)
\le  P_\pi(kX_N\le t+\varepsilon)+  P_\pi(|\Delta_N|>\varepsilon).
\]
Since $  P_\pi(kX_N\le s)= P_\pi(X_N\le s/k)$ lies within $\kappa_N$ of $\Phi(s/k)$, and
$|\Phi((t\pm\varepsilon)/k)-\Phi(t/k)|\le\varepsilon/(k\sqrt{2\pi})$,
\[
\sup_t\bigl|  P_\pi(R_NX_N\le t)-\Phi(t/k)\bigr|
\le\kappa_N+\frac{\varepsilon}{k\sqrt{2\pi}}+ P_\pi(|\Delta_N|>\varepsilon).
\]
Given $\eta>0$, take $\varepsilon$ with $\varepsilon/(k\sqrt{2\pi})<\eta/2$. The probability that the
left side exceeds $\eta$ is at most $\mathbb P\{\kappa_N+\mathbb P_\pi(|\Delta_N|>\varepsilon)>\eta/2\}\to0$.

\emph{Part (b).} Let $G_N(t)=  P_\pi(R_NX_N\le t)$ and
$\gamma_N=\sup_t|G_N(t)-\Phi(t/k)|$, so $\gamma_N\xrightarrow{p}0$ by (a). Since $\Phi$ is continuous,
the left limits also satisfy $|G_N(t-)-\Phi(t/k)|\le\gamma_N$. For $t>0$,
$\mathbb P_\pi(|R_NX_N|\ge t)=1-G_N(t-)+G_N(-t)$, so
\[
\bigl| P_\pi(|R_NX_N|\ge t)-2\{1-\Phi(t/k)\}\bigr|\le2\gamma_N .
\]
At $t=0$ both tail probabilities equal $1$. Taking the supremum over $t\ge0$ proves (b).

\end{proof}

\section{Sampling distribution of AIPW}
\subsection{Proof of Lemma \ref{lemma: asymptotic property of AIPW}}
\begin{proof}
Write the estimator with oracle predictions as $\widehat\tau^{\mathrm{or}}=\widehat\tau(Y,Z;m_1,m_0)$. Direct expansion using $p_{z,N}=N_z/N$ yields
\begin{equation}
\widehat\tau^{\mathrm{or}}=\widehat{M}_1(r(1);Z) -\widehat{M}_0(r(0);Z), r_i(1)-r_i(0)=\tau_i.
\label{eq:oracle-residual-identity}
\end{equation}
Equivalently,
\[
\widehat\tau^{\mathrm{or}}=\widehat{M}_1(e(1);Z) -\widehat{M}_0(e(0);Z)+M_N(m_1-m_0).
\]
The complete-randomization covariance formula for differences of two sample means gives
\begin{align*}
\operatorname{Var}(\widehat\tau^{\mathrm{or}})
&=\frac{S_N^2(r(1))}{N_1}+\frac{S_N^2(r(0))}{N_0}-\frac{S_N^2(\tau)}N\\
&=\frac{S_N^2(e(1))}{N_1}+\frac{S_N^2(e(0))}{N_0}-\frac{S_N^2(\eta)}N
=V_N^2.
\end{align*}
Both representations are exact, noticing that $M_N(m_1-m_0)$ is deterministic.

Define the centered deterministic score
\[
A_{N,i}=\frac{r_i(1)-M_N(r(1))}{p_{1,N}}
       +\frac{r_i(0)-M_N(r(0))}{p_{0,N}}.
\]
Then we have
\begin{align*}
    &\widehat\tau^{\mathrm{or}}-\tau_N=\frac1N\sum_{i=1}^NZ_iA_{N,i} = p_{1,N}p_{0,N}\left[\widehat{M}_1(A_N;Z) - \widehat{M}_0(A_N;Z)\right],  \\
    &NV_N^2=p_{1,N}p_{0,N}S_N^2(A_N).
\end{align*}
Since $p_{1,N}p_{0,N}A_{N,i}=q_i-g_i-M_N(q-g)$, these identities give
the centered form of Eq.~2 and its variance:
\[
\widehat\tau^{\mathrm{or}}-\tau_N=\widehat M_1(q-g)-\widehat M_0(q-g),
\qquad V_N^2=\frac{S_N^2(q-g)}{Np_{1,N}p_{0,N}}.
\]
The average fourth moment of $A_N$ is bounded by Assumptions \ref{assumption:treatment proportion} and \ref{assumption:moments}. Thus $\max_i A_{N,i}^2=O(N^{1/2})=o(N)$. Assumption \ref{assumption:Nondegenerate sampling variance} bounds $S_N^2(A_N)$ away from zero. Lemma \ref{lem:partition} therefore gives
$(\widehat\tau^{\mathrm{or}}-\tau_N)/V_N\rightsquigarrow N(0,1)$.

Finally, with $d_{z,i}=\widehat m_{z,i}-m_{z,i}$,
\begin{align*}
\sqrt N(\widehat\tau-\widehat\tau^{\mathrm{or}})
={}&\frac1{\sqrt N}\sum_{i=1}^N\left(1-\frac{Z_i}{p_{1,N}}\right)d_{1,i}
-\frac1{\sqrt N}\sum_{i=1}^N\left(1-\frac{1-Z_i}{p_{0,N}}\right)d_{0,i}
=o_p(1).
\end{align*}
Since $NV_N^2\to v^2>0$, the unscaled difference $\widehat\tau-\widehat\tau^{\mathrm{or}}$ is $o_p(V_N)$. Slutsky's theorem completes the proof.
\end{proof}

\subsection{Proof of Lemma \ref{lemma:variance-consistency}}
\begin{proof}
Lemma \ref{lem:sampling-moments}(1) gives
\[
\widehat{S}_z^2(r(z);Z)-S_N^2(r(z))=o_p(1),
\widehat{S}_z^2(e(z);Z)-S_N^2(e(z))=o_p(1).
\]
The relevant fourth moments are bounded. Stability implies
$\|\widehat g-g\|_N=o_p(1)$ and $\|\widehat m_z-m_z\|_N=o_p(1)$, so part 2 of that lemma allows replacement by the fitted residuals in the appropriate observed arms. Multiplication by $N/N_z$ proves
$N(\widehat S_{a,N}^2-S_{a,N}^2)=o_p(1)$.
The moment limits imply $NS_{a,N}^2\to s^2_a>0$. Ratio consistency and the sampling limits follow from Lemma \ref{lemma: asymptotic property of AIPW} and Slutsky's theorem. Subtracting the two identities of $V_N^2$ gives
\[
N(S_{\mathrm{CR},N}^2-S_{\mathrm{GB},N}^2)
=S_N^2(\tau)-S_N^2(\tau-\delta)
=2S_N(\tau,\delta)-S_N^2(\delta).
\]
\end{proof}

\subsection{Proof of Proposition \ref{prop:variance}: EIF variance estimation}
\begin{proof}
Define the oracle scores by $\psi_i(z)=\frac{z e_i(1)}{p_{1,N}}-\frac{(1-z)e_i(0)}{p_{0,N}}+\delta_i,\phi_i(z)=\psi_i(z)-\tau_N$. The empirical scores
\[
\widehat\phi_i=\frac{Z_i(Y_i-\widehat m_{1,i})}{p_{1,N}}
-\frac{(1-Z_i)(Y_i-\widehat m_{0,i})}{p_{0,N}}
+\widehat m_{1,i}-\widehat m_{0,i}-\widehat\tau
\]
sum to zero exactly. Thus their sample variance divided by $N$ is
$\widehat S_{\mathrm{EIF},N}^2=(N(N-1))^{-1}\sum_i\widehat\phi_i^2$. To derive the deterministic target, first write the two possible centered scores explicitly:
\[
\phi_i(1)=\frac{e_i(1)}{p_{1,N}}+\delta_i-\tau_N,
\qquad
\phi_i(0)=-\frac{e_i(0)}{p_{0,N}}+\delta_i-\tau_N.
\]
Then we have $\phi_i(Z_i) = Z_i\phi_i(1)+(1-Z_i)\phi_i(0)$. Therefore by Lemma \ref{lem:sampling-moments} we have
\begin{align*}
\mathbbm{E}\left[\frac{1}{N(N-1)}\sum_{i=1}^N\phi_i(Z_i)^2\right]
=\frac{1}{N-1}\sum_{z=0}^1p_{z,N}M_N(\phi(z)^2).
\end{align*}
Define this quantity as $S_{\mathrm{EIF},N}^2=Q_{\mathrm{EIF},N}/(N-1)$, where
$Q_{\mathrm{EIF},N}=\sum_{z=0}^1p_{z,N}M_N(\phi(z)^2)$.  Expanding each square separately yields
\begin{align*}
p_{1,N}M_N(\phi(1)^2)=\frac{M_N(e(1)^2)}{p_{1,N}}
 +2M_N(e(1)(\delta-\tau_N))+p_{1,N}M_N((\delta-\tau_N)^2),\\
p_{0,N}M_N(\phi(0)^2)
=\frac{M_N(e(0)^2)}{p_{0,N}}
 -2M_N(e(0)(\delta-\tau_N))+p_{0,N}M_N((\delta-\tau_N)^2).
\end{align*}
Adding these identities, using $p_{1,N}+p_{0,N}=1$ and
$\eta=e(1)-e(0)$, gives
\begin{align}
Q_{\mathrm{EIF},N}
&=\frac{M_N(e(1)^2)}{p_{1,N}}+\frac{M_N(e(0)^2)}{p_{0,N}}+2M_N((\delta-\tau_N)\eta)
 +M_N((\delta-\tau_N)^2),\notag\\
S_{\mathrm{EIF},N}^2&=\frac{Q_{\mathrm{EIF},N}}{N-1}.
\label{eq:eif-target-correct}
\end{align}

The sampling expansion gives $\widehat\tau-\tau_N=o_p(1)$. Stability and allocation fractions bounded away from zero imply
$\|\widehat\phi-\phi(Z)\|_N=o_p(1)$.
The oracle score arrays have bounded fourth moments. Lemma \ref{lem:sampling-moments}, followed by Cauchy--Schwarz for this perturbation, gives
$M_N(\widehat\phi^2)=Q_{\mathrm{EIF},N}+o_p(1)$.
Consequently $N(\widehat S_{\mathrm{EIF},N}^2-S_{\mathrm{EIF},N}^2)=o_p(1)$.

For the comparison, observe the pointwise identities
$\psi_i(1)=r_i(1)/p_{1,N}$ and $\psi_i(0)=-r_i(0)/p_{0,N}$.
Writing $\mu_z=M_N(r(z))$, we have $\mu_1-\mu_0=\tau_N$, and hence
\[
Q_{\mathrm{EIF},N}=\frac{M_N(r(1)^2)}{p_{1,N}}+\frac{M_N(r(0)^2)}{p_{0,N}}-\tau_N^2.
\]
Subtracting the CR target and using
$M_N(a^2)=(N-1)S_N^2(a)/N+M_N(a)^2$ yields the exact identity
\begin{align}
N(S_{\mathrm{EIF},N}^2-S_{\mathrm{CR},N}^2)
&=\frac{N}{N-1}\left\{\frac{\mu_1^2}{p_{1,N}}+\frac{\mu_0^2}{p_{0,N}}-(\mu_1-\mu_0)^2\right\}\notag\\
&=\frac{N}{N-1}\frac{\{p_{0,N}M_N(e(1))+p_{1,N}M_N(e(0))\}^2}{p_{1,N}p_{0,N}}\geq0.
\label{eq:eif-cr-exact}
\end{align}
Since $NS_{\mathrm{CR},N}^2\geq NV_N^2\to v^2>0$, the scaled EIF target
$NS_{\mathrm{EIF},N}^2$ has a positive limit $s_{\mathrm{EIF}}^2$. Ratio consistency follows.
By Lemma~\ref{lemma: asymptotic property of AIPW} and Slutsky's theorem,
\[
\frac{\widehat\tau-\tau_N}{\widehat S_{\mathrm{EIF},N}}
\rightsquigarrow N(0,c_{\mathrm{EIF}}^2),\qquad
c_{\mathrm{EIF}}^2=v^2/s_{\mathrm{EIF}}^2\leq1.
\]
Under $H_{0N}$, this gives $T_{\mathrm{EIF},N}\rightsquigarrow N(0,c_{\mathrm{EIF}}^2)$.
\end{proof}

\section{Frozen-prediction permutation distributions}
\subsection{Proof of Theorem \ref{thm:permutation}}
\begin{proof}
Write
$\widehat\delta=\widehat m_1-\widehat m_0$. We first establish several algebraic identities. Since $\widehat r=Y-p_{0,N}\widehat m_1-p_{1,N}\widehat m_0$,
\begin{align}
    &Y-\widehat m_1=\widehat r-p_{1,N}\widehat\delta,\qquad Y-\widehat m_0=\widehat r+p_{0,N}\widehat\delta, \label{eq:T1-shift}\\
    &\widehat\tau^\pi=\widehat M_1(\widehat r;Z^\pi)-\widehat M_0(\widehat r;Z^\pi),\qquad
\mathbb E_\pi(\widehat\tau^\pi\mid\mathcal F_N)=0,\qquad
\operatorname{Var}_\pi(\widehat\tau^\pi\mid\mathcal F_N)=D^2_{\mathrm{CR},N},\label{eq:T1-num}\\
    &ND^2_{\mathrm{GB},N}=ND^2_{\mathrm{CR},N}+S_N^2(\widehat\delta),\label{eq:T1-GB}\\
    &N(\widehat S^\pi_{\mathrm{EIF},N})^2=\frac{N}{N-1}\Bigl[\frac{\widehat M_1(\widehat r^2;Z^\pi)}{p_{1,N}}
+\frac{\widehat M_0(\widehat r^2;Z^\pi)}{p_{0,N}}-(\widehat\tau^\pi)^2\Bigr].\label{eq:T1-EIF}
\end{align}

Unbiasedness of the sample variance under simple random sampling gives
$\mathbb E_\pi[(\widehat S^\pi_{a,N})^2\mid\mathcal F_N]=D^2_{a,N}$ for $a=\mathrm{CR},\mathrm{GB}$. For $a=\mathrm{EIF}$,
take conditional expectations in \eqref{eq:T1-EIF}. Each arm mean of
$\widehat r^2$ has conditional expectation $M_N(\widehat r^2)$, and
\eqref{eq:T1-num} gives $\mathbb E_\pi[(\widehat\tau^\pi)^2\mid\mathcal F_N]=D^2_{\mathrm{CR},N}$. Thus
\[
\mathbb E_\pi[(\widehat S^\pi_{\mathrm{EIF},N})^2\mid\mathcal F_N]
=\frac{1}{N-1}\left\{\frac{M_N(\widehat r^2)}{p_{1,N}p_{0,N}}-D^2_{\mathrm{CR},N}\right\}
=D^2_{\mathrm{EIF},N}.
\]

We then derive some bounds for moments. Let
$\mathcal B_N=\{\widehat r,\ Y-\widehat m_1,\ Y-\widehat m_0\}$. Each $\widehat a\in\mathcal B_N$ has an oracle
counterpart $a\in\{r,\ Y-m_1,\ Y-m_0\}$. This counterpart is an observed mixture
$a_i=Z_ia_i(1)+(1-Z_i)a_i(0)$ of deterministic arrays with $\sup_N\sum_zM_N(a(z)^4)<\infty$, by
Assumption~\ref{assumption:moments}. Uniformly in $Z$, $M_N(a^2)=O(1)$ and
$N^{-1}\max_ia_i^2\le N^{-1/2}\{\sum_zM_N(a(z)^4)\}^{1/2}=O(N^{-1/2})$. Assumption~\ref{assumption:stability} gives
$\|\widehat a-a\|_N=o_p(1)$. Since $\max_i(\widehat a_i-a_i)^2\le N\|\widehat a-a\|_N^2$,
\begin{equation}\label{eq:T1-max}
M_N(\widehat a^2)=O_p(1),\qquad N^{-1}\max_i\widehat a_i^2\le2N^{-1}\max_ia_i^2+2\|\widehat a-a\|_N^2=o_p(1).
\end{equation}

Now we derive the variance targets. By Lemma~\ref{lem:sampling-moments}(2)--(3) and Assumption~\ref{assumption:limits of finite-population quantities},
$S_N^2(\widehat r)=S^2_{\mathrm{mix},N}(r(1),r(0))+o_p(1)\xrightarrow{p}\ell_{\mathrm{CR}}:=\lim_{N\rightarrow \infty}S^2_{\mathrm{mix},N}(r(1),r(0))$, so
$ND^2_{\mathrm{CR},N}=S_N^2(\widehat r)/(p_{1,N}p_{0,N})\xrightarrow{p}d^2_{\mathrm{CR}}=\ell_{\mathrm{CR}}/(p_1p_0)$.
Suppose $\ell_{\mathrm{CR}}=0$. The three terms of $S^2_{\mathrm{mix},N}$ are nonnegative, so $S_N^2(r(z))\to0$
for $z=0,1$. Then $0\le NV_N^2\le S_N^2(r(1))/p_{1,N}+S_N^2(r(0))/p_{0,N}\to0$, contradicting
Assumption~\ref{assumption:Nondegenerate sampling variance}. Hence $d^2_{\mathrm{CR}}>0$.

By Lemma~\ref{lem:sampling-moments}(2), Assumption~\ref{assumption:stability} and Assumption~\ref{assumption:limits of finite-population quantities},
$S_N^2(\widehat\delta)=S_N^2(\delta)+o_p(1)\xrightarrow{p}\lim_NS_N^2(\delta)$. So \eqref{eq:T1-GB} gives
$ND^2_{\mathrm{GB},N}\xrightarrow{p}d^2_{\mathrm{GB}}=d^2_{\mathrm{CR}}+\lim_NS_N^2(\delta)$ and
$\rho_N^2\xrightarrow{p}\rho^2\in(0,1]$.
To see that this limit agrees with the definition of
$d_{\mathrm{GB}}^2$ in Theorem~1, note that
\[
\begin{aligned}
&\sum_{z=0}^1 p_{z,N}^{-1}
S_{\mathrm{mix},N}^2(Y(1)-m_z,Y(0)-m_z)\\
&\quad =
\frac{S_{\mathrm{mix},N}^2(r(1),r(0))}
     {p_{1,N}p_{0,N}}
+\frac{N-1}{N}S_N^2(\delta).
\end{aligned}
\]

For EIF, write $M_N(\widehat r^2)=\frac{N-1}{N}S_N^2(\widehat r)+M_N(\widehat r)^2$. By Lemma~\ref{lem:sampling-moments}(2)--(3),
$M_N(\widehat r)\xrightarrow{p}\mu:=\lim_N\{p_{1,N}M_N(r(1))+p_{0,N}M_N(r(0))\}$, which exists by
Assumption~\ref{assumption:limits of finite-population quantities}. Since $D^2_{\mathrm{CR},N}=O_p(N^{-1})$,
\[
ND^2_{\mathrm{EIF},N}=\frac{N}{N-1}\left[\frac{M_N(\widehat r^2)}{p_{1,N}p_{0,N}}-D^2_{\mathrm{CR},N}\right]
\xrightarrow{p}d^2_{\mathrm{CR}}+\frac{\mu^2}{p_1p_0}=d^2_{\mathrm{EIF}}\ge d^2_{\mathrm{CR}}>0,
\]
and $\rho^2_{\mathrm{EIF},N}\xrightarrow{p}\rho^2_{\mathrm{EIF}}\in(0,1]$. This proves the first part
of the theorem.

By \eqref{eq:T1-max} and the inequality $|M_N(\widehat r)|\le\max_i|\widehat r_i|$, the array
$A_N=\widehat r$ satisfies the hypotheses of Lemma~\ref{lemma:conditional finite-population CLT}:
$S_N^2(\widehat r)\xrightarrow{p}\ell_{\mathrm{CR}}>0$, and
$N^{-1}\max_i\{\widehat r_i-M_N(\widehat r)\}^2\le4N^{-1}\max_i\widehat r_i^2\xrightarrow{p}0$. With
$X_N=\widehat\tau^\pi/D_{\mathrm{CR},N}$, \eqref{eq:T1-num} and Lemma~\ref{lemma:conditional finite-population CLT} give
\begin{equation}\label{eq:T1-XN}
\sup_t\bigl| P_\pi(X_N\le t\mid\mathcal F_N)-\Phi(t)\bigr|\xrightarrow{p}0 .
\end{equation}

Fix $b\in\mathcal B_N$ and $z\in\{0,1\}$. Conditional on
$\mathcal F_N$, $b$ is fixed. So \eqref{eq:srs-moments}, Chebyshev and the bounds $S_N^2(v)\le\frac{N}{N-1}M_N(v^2)$
and $M_N(b^4)\le\max_ib_i^2\,M_N(b^2)$ give, for $\varepsilon,K>0$,
\begin{align*}
 P_\pi\bigl(|\widehat M_z(b^2;Z^\pi)-M_N(b^2)|>\varepsilon\bigm|\mathcal F_N\bigr)
&\le\frac{1}{\varepsilon^2}\frac{N}{N_z}\frac{N}{N-1}\Bigl(\frac1N\max_ib_i^2\Bigr)M_N(b^2),\\
 P_\pi\bigl(N^{1/2}|\widehat M_z(b;Z^\pi)-M_N(b)|>K\bigm|\mathcal F_N\bigr)
&\le\frac{1}{K^2}\frac{N}{N_z}\frac{N}{N-1}M_N(b^2).
\end{align*}
By \eqref{eq:T1-max}, the first bound is $o_p(1)$ and the second is small uniformly once $K$ is
large. Hence, in probability,
\begin{equation}\label{eq:T1-arm}
\widehat M_z(b^2;Z^\pi)-M_N(b^2)=o_{P_\pi}(1),\qquad \widehat M_z(b;Z^\pi)-M_N(b)=O_{P_\pi}(N^{-1/2}).
\end{equation}
Write $\widehat S_z^2(b;w)=\frac{N_z}{N_z-1}\{\widehat M_z(b^2;w)-\widehat M_z(b;w)^2\}$ and
$S_N^2(b)=\frac{N}{N-1}\{M_N(b^2)-M_N(b)^2\}$. Then \eqref{eq:T1-arm} and
$|M_N(b)|\le M_N(b^2)^{1/2}=O_p(1)$ give $\widehat S_z^2(b;Z^\pi)-S_N^2(b)=o_{P_\pi}(1)$. Since
$N/N_z\to1/p_z$,
\[
N\{(\widehat S^\pi_{\mathrm{CR},N})^2-D^2_{\mathrm{CR},N}\}
=\sum_z\frac{N}{N_z}\{\widehat S_z^2(\widehat r;Z^\pi)-S_N^2(\widehat r)\}=o_{P_\pi}(1),
\]
\[
N\{(\widehat S^\pi_{\mathrm{GB},N})^2-D^2_{\mathrm{GB},N}\}
=\sum_z\frac{N}{N_z}\{\widehat S_z^2(Y-\widehat m_z;Z^\pi)-S_N^2(Y-\widehat m_z)\}=o_{P_\pi}(1).
\]
For EIF, subtract the conditional mean from \eqref{eq:T1-EIF}:
\[
N\{(\widehat S^\pi_{\mathrm{EIF},N})^2-D^2_{\mathrm{EIF},N}\}
=\frac{N}{N-1}\Bigl[\sum_z\frac{\widehat M_z(\widehat r^2;Z^\pi)-M_N(\widehat r^2)}{p_{z,N}}
-\{(\widehat\tau^\pi)^2-D^2_{\mathrm{CR},N}\}\Bigr]=o_{P_\pi}(1).
\]
Here $(\widehat\tau^\pi)^2=O_{P_\pi}(N^{-1})$ by Chebyshev and \eqref{eq:T1-num}, and
$D^2_{\mathrm{CR},N}=O_p(N^{-1})$. Thus, for $a\in\{\mathrm{CR},\mathrm{GB},\mathrm{EIF}\}$,
\begin{equation}\label{eq:T1-den}
N\{(\widehat S^\pi_{a,N})^2-D^2_{a,N}\}=o_{P_\pi}(1)\quad\text{in probability}.
\end{equation}

We now show the convergence of variance ratios. Fix $a$ and let $\kappa_{a,N}=D_{\mathrm{CR},N}/D_{a,N}$. This is
$\mathcal F_N$-measurable, and $\kappa_{a,N}\xrightarrow{p}\kappa_a$ with
$(\kappa_{\mathrm{CR}},\kappa_{\mathrm{GB}},\kappa_{\mathrm{EIF}})=(1,\rho,\rho_{\mathrm{EIF}})$. Put
$U_{a,N}=(\widehat S^\pi_{a,N})^2/D^2_{a,N}$. By \eqref{eq:T1-den} and
$ND^2_{a,N}\xrightarrow{p}d^2_a>0$, for every $\varepsilon>0$,
\[
P_\pi(|U_{a,N}-1|>\varepsilon\mid\mathcal F_N)
\le\mathbf 1\{ND^2_{a,N}<d^2_a/2\}
+ P_\pi\bigl(N|(\widehat S^\pi_{a,N})^2-D^2_{a,N}|>\varepsilon d^2_a/2\bigm|\mathcal F_N\bigr)
\xrightarrow{p}0 .
\]
For $|u-1|\le1/2$, $|u^{-1/2}-1|\le2|u-1|$. The event
$\{\widehat S^\pi_{a,N}=0\}=\{U_{a,N}=0\}$ lies in $\{|U_{a,N}-1|>1/2\}$. Hence
$D_{a,N}/\widehat S^\pi_{a,N}-1=o_{P_\pi}(1)$ in probability, and
\begin{equation}\label{eq:T1-ratio}
R_{a,N}:=\frac{D_{\mathrm{CR},N}}{\widehat S^\pi_{a,N}}
=\kappa_{a,N}\frac{D_{a,N}}{\widehat S^\pi_{a,N}}
=\kappa_a+o_{P_\pi}(1)\quad\text{in probability},
\end{equation}
because $\kappa_{a,N}=O_p(1)$ and $\kappa_{a,N}-\kappa_a=o_p(1)$ is $\mathcal F_N$-measurable.

 On $\{D_{\mathrm{CR},N}>0,\ \widehat S^\pi_{a,N}>0\}$ we have
$T^\pi_{a,N}=R_{a,N}X_N$ exactly. By \eqref{eq:T1-ratio}, the complement has
conditional probability $o_p(1)$. By
\eqref{eq:T1-XN} and \eqref{eq:T1-ratio}, Lemma~\ref{lem:S4-slutsky}(a) applies with $k=\kappa_a$:
\[
\sup_t\bigl| P_\pi(T^\pi_{a,N}\le t\mid\mathcal F_N)-\Phi(t/\kappa_a)\bigr|\xrightarrow{p}0,
\qquad a\in\{\mathrm{CR},\mathrm{GB},\mathrm{EIF}\}.
\]
Since $\kappa_{\mathrm{CR}}=1$, $\kappa_{\mathrm{GB}}=\rho$ and $\kappa_{\mathrm{EIF}}=\rho_{\mathrm{EIF}}$, this proves the
theorem.
\end{proof}
\subsection{Proof of Corollary \ref{cor:weak-null}}
\begin{proof}
By Theorem~\ref{thm:permutation} and Lemma~\ref{lem:S4-slutsky}(b),
\[
p_{a,N}=2\{1-\Phi(|T_{a,N}|/\kappa_a)\}+o_p(1),\qquad
(\kappa_{\mathrm{CR}},\kappa_{\mathrm{GB}},\kappa_{\mathrm{EIF}})=(1,\rho,\rho_{\mathrm{EIF}}).
\]
The uniform bound permits evaluation at the observed $|T_{a,N}|$ without
an independence assumption. Under $H_{0N}$, Lemma~\ref{lemma:variance-consistency}
and Proposition~\ref{prop:variance} give $T_{a,N}\rightsquigarrow N(0,c_a^2)$.
By continuity,
\[
P(p_{a,N}\le\alpha)\longrightarrow 2\{1-\Phi(q_\alpha \kappa_a/c_a)\}.
\]
For CR this limit is at most $\alpha$ since $c_{\mathrm{CR}}\le 1$.
For $B$ independent reassignments, the conditional variance of the
Monte Carlo exceedance fraction is at most $1/(4B)$ and the $+1$
correction changes it by at most $1/(B+1)$. The same limit follows as $B\to\infty$.
\end{proof}

\subsection{Proof of Proposition 2: balanced-design rank equivalence}
\begin{proof}
Fix $w\in\mathcal Z_N$. Throughout, $p_{1,N}=p_{0,N}=1/2$ and
$\widehat r_i=Y_i-(\widehat m_{1,i}+\widehat m_{0,i})/2$. By the identity for $\widehat\tau^\pi$,
$\widehat\tau(Y,w;\widehat m_1,\widehat m_0)=\widehat M_1(\widehat r;w)-\widehat M_0(\widehat r;w)$. Since $N_1=N_0$,
$M_N(\widehat r)=[\widehat M_1(\widehat r;w)+\widehat M_0(\widehat r;w)]/2$. So the two arm means of $\widehat r$ are
$M_N(\widehat r)\pm\widehat\tau(Y,w;\widehat m_1,\widehat m_0)/2$.

Split the total centered sum of squares of $\widehat r$ into within-arm and
between-arm parts. Each arm has $N/2$ units and its mean differs from $M_N(\widehat r)$ by
$\widehat\tau(Y,w;\widehat m_1,\widehat m_0)/2$, so
\[
NM_N\{(\widehat r-M_N(\widehat r))^2\}
=\Bigl(\frac N2-1\Bigr)\bigl\{\widehat S_1^2(\widehat r;w)+\widehat S_0^2(\widehat r;w)\bigr\}
+\frac N4\,\widehat\tau(Y,w;\widehat m_1,\widehat m_0)^2 .
\]
Since $\widehat S^2_{\mathrm{CR},N}=\{\widehat S_1^2(\widehat r;w)+\widehat S_0^2(\widehat r;w)\}/(N/2)$ under $w$, and
$(N/2)(N/2-1)=N(N-2)/4$,
\begin{equation}\label{eq:P2-CR}
\widehat S^2_{\mathrm{CR},N}=\frac{4M_N\{(\widehat r-M_N(\widehat r))^2\}-\widehat\tau(Y,w;\widehat m_1,\widehat m_0)^2}{N-2}.
\end{equation}

With $p_{1,N}=p_{0,N}=1/2$, the term inside the square in
$\widehat S^2_{\mathrm{EIF},N}$, before $\widehat\tau(Y,w;\widehat m_1,\widehat m_0)$ is subtracted, is
\[
2(Y_i-\widehat m_{1,i})+\widehat m_{1,i}-\widehat m_{0,i}=2\widehat r_i\quad(w_i=1),\qquad
-2(Y_i-\widehat m_{0,i})+\widehat m_{1,i}-\widehat m_{0,i}=-2\widehat r_i\quad(w_i=0).
\]
These terms average to $\widehat M_1(\widehat r;w)-\widehat M_0(\widehat r;w)=\widehat\tau(Y,w;\widehat m_1,\widehat m_0)$,
and their squares average to $4M_N(\widehat r^{\,2})$. Hence
\begin{equation}\label{eq:P2-EIF}
\widehat S^2_{\mathrm{EIF},N}=\frac{4M_N(\widehat r^{\,2})-\widehat\tau(Y,w;\widehat m_1,\widehat m_0)^2}{N-1}.
\end{equation}
If $\widehat r$ is constant, the numerator is zero for every assignment.
Under the convention in Section~S1.1 both absolute statistics are zero,
so all assignments tie and both $p$-values equal one. Otherwise, dividing
$\widehat\tau(Y,w;\widehat m_1,\widehat m_0)^2$ by \eqref{eq:P2-CR} and
\eqref{eq:P2-EIF} gives the stated identities, with a nonzero numerator
over zero interpreted as $+\infty$.

By \eqref{eq:P2-CR}, for every $w$,
\[
0\le\widehat\tau(Y,w;\widehat m_1,\widehat m_0)^2\le4M_N\{(\widehat r-M_N(\widehat r))^2\}
\le4M_N(\widehat r^{\,2}),
\]
because $(N-2)\widehat S^2_{\mathrm{CR},N}\ge0$ and
$M_N(\widehat r^{\,2})=M_N\{(\widehat r-M_N(\widehat r))^2\}+M_N(\widehat r)^2$. For any $A>0$, the function
$x\mapsto x/(A-x)$ is strictly increasing on $0\le x<A$; set its value at $x=A$ to $+\infty$.
Both squared statistics are therefore strictly increasing functions of
$\widehat\tau(Y,w;\widehat m_1,\widehat m_0)^2$ on its whole range. This gives the stated equivalences.
The Monte Carlo $p$-values are also identical when the same reassignments are used.
\end{proof}

\subsection{Proof of Proposition \ref{prop:mininal} and Corollary \ref{corollary:minimal}}

\begin{proof}[Proof of Proposition \ref{prop:mininal}]
By Lemma~\ref{lemma:variance-consistency}, $N\widehat S^2_{\mathrm{CR},N}\xrightarrow{p}s^2_{\mathrm{CR}}$ and
$N\widehat S^2_{\mathrm{GB},N}\xrightarrow{p}s^2_{\mathrm{GB}}$. Since
$NS^2_{\mathrm{CR},N}=NV_N^2+S_N^2(\tau)$ and $NS^2_{\mathrm{GB},N}=NV_N^2+S_N^2(\eta)$, both limits are
at least $v^2>0$. The map $(x,y)\mapsto\min(x,y)$ is continuous, so
\[
N\widehat S^2_{\min,N}=\min\{N\widehat S^2_{\mathrm{CR},N},N\widehat S^2_{\mathrm{GB},N}\}
\xrightarrow{p}\min\{s^2_{\mathrm{GB}},s^2_{\mathrm{CR}}\}\ge v^2>0 .
\]
Hence $V_N/\widehat S_{\min,N}\xrightarrow{p}v/\min\{s^2_{\mathrm{GB}},s^2_{\mathrm{CR}}\}^{1/2}=c_{\min}$. By
Lemma~\ref{lemma: asymptotic property of AIPW}, $(\widehat\tau-\tau_N)/V_N\rightsquigarrow N(0,1)$. Slutsky's theorem gives
\[
\frac{\widehat\tau-\tau_N}{\widehat S_{\min,N}}
=\frac{\widehat\tau-\tau_N}{V_N}\cdot\frac{V_N}{\widehat S_{\min,N}}\rightsquigarrow N(0,c^2_{\min}),
\]
where $c^2_{\min}=\max\{v^2/s^2_{\mathrm{GB}},v^2/s^2_{\mathrm{CR}}\}\le1$, because each ratio is at
most $1$.
\end{proof}

\begin{proof}[Proof of Corollary \ref{corollary:minimal}]
 For real numbers, $|\min(x_1,x_2)-\min(y_1,y_2)|\le\max_j|x_j-y_j|$. Hence,
by \eqref{eq:T1-den} for $a=\mathrm{CR},\mathrm{GB}$,
\[
N\bigl[(\widehat S^\pi_{\min,N})^2-\min\{D^2_{\mathrm{CR},N},D^2_{\mathrm{GB},N}\}\bigr]=o_{P_\pi}(1)
\quad\text{in probability}.
\]
By \eqref{eq:T1-GB}, $ND^2_{\mathrm{GB},N}=ND^2_{\mathrm{CR},N}+S_N^2(\widehat m_1-\widehat m_0)\ge ND^2_{\mathrm{CR},N}$
for every $N$. So the minimum equals $D^2_{\mathrm{CR},N}$ exactly, even when $d^2_{\mathrm{GB}}=d^2_{\mathrm{CR}}$.
Since $ND^2_{\mathrm{CR},N}\xrightarrow{p}d^2_{\mathrm{CR}}>0$ by Theorem~\ref{thm:permutation}, for every $\varepsilon>0$,
\[
P_\pi\Bigl(\Bigl|\frac{(\widehat S^\pi_{\min,N})^2}{D^2_{\mathrm{CR},N}}-1\Bigr|>\varepsilon
\Bigm|\mathcal F_N\Bigr)
\le\mathbf 1\{ND^2_{\mathrm{CR},N}<d^2_{\mathrm{CR}}/2\}
+P_\pi\bigl(N|(\widehat S^\pi_{\min,N})^2-D^2_{\mathrm{CR},N}|>\varepsilon d^2_{\mathrm{CR}}/2
\bigm|\mathcal F_N\bigr)\xrightarrow{p}0 .
\]
For $|x-1|\le1/2$ we have $|x^{-1/2}-1|\le2|x-1|$, and the event $\{\widehat S^\pi_{\min,N}=0\}$ is
contained in $\{|(\widehat S^\pi_{\min,N})^2/D^2_{\mathrm{CR},N}-1|>1/2\}$. Therefore
$D_{\mathrm{CR},N}/\widehat S^\pi_{\min,N}-1=o_{P_\pi}(1)$ in probability.

On $\{D_{\mathrm{CR},N}>0,\ \widehat S^\pi_{\min,N}>0\}$,
\[
T^\pi_{\min,N}=\frac{D_{\mathrm{CR},N}}{\widehat S^\pi_{\min,N}} \frac{\widehat\tau^\pi}{D_{\mathrm{CR},N}} .
\]
The complement has conditional probability $o_p(1)$. By \eqref{eq:T1-XN} (Lemma~\ref{lemma:conditional finite-population CLT} with
$A_N=\widehat r$), $\widehat\tau^\pi/D_{\mathrm{CR},N}$ has a standard normal conditional limit. Lemma~\ref{lem:S4-slutsky}(a)
with $k=1$ then gives
\[
\sup_t\bigl|\mathbb P_\pi(T^\pi_{\min,N}\le t\mid\mathcal F_N)-\Phi(t)\bigr|\xrightarrow{p}0 .
\]
This step does not use $H_{0N}$. It concerns $T^\pi_{\min,N}$, in which the minimum is recomputed
under each permuted assignment, not $T^\pi_{\mathrm{GB},N}$.

Lemma~\ref{lem:S4-slutsky}(b) with $k=1$, evaluated at the observed value
$t=|T_{\min,N}|$, gives
\[
p_{\min,N}=2\{1-\Phi(|T_{\min,N}|)\}+o_p(1).
\]
Under
$H_{0N}$, Proposition~\ref{prop:mininal} gives $T_{\min,N}\rightsquigarrow G_{\min}\sim N(0,c^2_{\min})$ with
$c_{\min}>0$. By continuous mapping and Slutsky's theorem,
$p_{\min,N}\rightsquigarrow2\{1-\Phi(|G_{\min}|)\}$, and this limit has a continuous distribution.
Hence, for $\alpha\in(0,1)$ and $q_\alpha=\Phi^{-1}(1-\alpha/2)$,
\[
\lim_{N\to\infty}\mathbb P(p_{\min,N}\le\alpha)=\mathbb P(|G_{\min}|\ge q_\alpha)
=2\Bigl\{1-\Phi\Bigl(\frac{q_\alpha}{c_{\min}}\Bigr)\Bigr\}\le\alpha,
\]
where the last inequality uses $c_{\min}\le1$.
\end{proof}

\section{Linear calibration}

This section proves Theorems \ref{theorem: cali AIPW} and \ref{thm:calibration} and Corollary~\ref{col:min cal}. Throughout, $\widehat L$ consists of coordinates of
$(\widehat m_1,\widehat m_0,X)$ and $L$ of the corresponding coordinates of $(m_1,m_0,X)$
(Section~\ref{subsec:linear calibration}). As in Section~\ref{subsec:linear calibration}, $f_z$ is the finite-population OLS fit of $Y(z)$ on an intercept
and $L$, $\epsilon(z)=Y(z)-f_z$, $\eta_{\mathrm{cal}}=\epsilon(1)-\epsilon(0)$ and
$g_{\mathrm{cal}}=p_{0,N}f_1+p_{1,N}f_0$. For singular fits, use the same prespecified
rule for every assignment, for example, the minimum-norm least-squares
solution with the intercept included in a fixed parametrization. Write
\begin{align*}
   & R_i=(1,L_i^T)^T,\quad \widehat R_i=(1,\widehat L_i^T)^T,\quad
Q_N=M_N(RR^T),\\
&t_{z,N}=M_N(RY(z)),\quad \theta_{z,N}=(a_{z,N},b_{z,N}^T)^T, 
\end{align*}
so that $\theta_{z,N}=Q_N^{-1}t_{z,N}$. We apply $M_N$ and $\widehat M_z$ entrywise to vector- and
matrix-valued arrays. For example, $\widehat M_z(\widehat R\widehat R^T;w)=N_z^{-1}\sum_{i:w_i=z}\widehat R_i\widehat R_i^T$,
where $\widehat R\widehat R^T$ denotes the array of unit-level outer products.

Because $S_N(L,L)\to\Sigma_L>0$ and the moments converge (Assumptions~\ref{assumption:limits of finite-population quantities} and
\ref{assumption:calibration}), $Q_N\to Q$. The Schur complement of the intercept entry of $Q$ is
$\Sigma_L$, so $Q$ is positive definite. Consequently $\theta_{z,N}$ converges and is bounded. For
all large $N$, $S_N(L,L)$ is nonsingular and $f_z=P_{\mathcal L_N}Y(z)$.

\subsection{Proof of Theorem \ref{theorem: cali AIPW}}
\begin{proof}
We first establish the consistency of the calibration coefficients. Let
$\widehat\theta_z=(\widehat a_z,\widehat b_z^T)^T$. Within arm $z$ we have $Y=Y(z)$, so the empirical
normal equations are $\widehat Q_z\widehat\theta_z=\widehat t_z$, where
$\widehat Q_z=\widehat M_z(\widehat R\widehat R^T;Z)$ and $\widehat t_z=\widehat M_z(\widehat RY(z);Z)$.
Lemma~\ref{lem:sampling-moments}(1), applied to products of coordinates of $L$ and $Y(z)$, gives
$\widehat M_z(RR^T;Z)-Q_N=o_p(1)$ and $\widehat M_z(RY(z);Z)-t_{z,N}=o_p(1)$. Assumption~\ref{assumption:stability} gives
$\|\widehat L-L\|_N=o_p(1)$, so Lemma~\ref{lem:sampling-moments}(2) yields
$\widehat Q_z-Q_N=o_p(1)$ and $\widehat t_z-t_{z,N}=o_p(1)$. Hence $\widehat Q_z$ is nonsingular with
probability tending to one, and $\widehat\theta_z-\theta_{z,N}=o_p(1)$. The decomposition
\begin{equation}\label{eq:T2-fdiff}
\widehat f_{z,i}-f_{z,i}=(\widehat a_z-a_{z,N})+(\widehat b_z-b_{z,N})^TL_i+\widehat b_z^T(\widehat L_i-L_i),
\end{equation}
together with $\|L\|_N=O(1)$ and $\widehat b_z=O_p(1)$, gives $\|\widehat f_z-f_z\|_N=o_p(1)$.

Next, we establish first-order equivalence to oracle calibration. For a scalar or vector array
$a$, define
\[
G_{z,N}(a)=\frac1{\sqrt N}\sum_{i=1}^N\Bigl\{1-\frac{\mathbf 1\{Z_i=z\}}{p_{z,N}}\Bigr\}a_i .
\]
For every array $a$, $G_{z,N}(1)=0$ and $p_{1,N}G_{1,N}(a)+p_{0,N}G_{0,N}(a)=0$. Moreover,
$G_{z,N}(L)=\sqrt N\{M_N(L)-\widehat M_z(L;Z)\}=O_p(1)$ by \eqref{eq:srs-moments}. For the
estimation error of the features:
\begin{itemize}
\item the coordinates taken from $X$ have zero error;
\item Assumption~\ref{assumption:Vanishing second-order reminder} gives $G_{z,N}(\widehat m_z-m_z)=o_p(1)$;
\item the identity relating $G_{1,N}$ and $G_{0,N}$, with Assumption~\ref{assumption:treatment proportion},
gives $G_{1-z,N}(\widehat m_z-m_z)=o_p(1)$.
\end{itemize}
Hence $G_{z,N}(\widehat L-L)=o_p(1)$ for $z=0,1$. Applying $G_{z,N}$ to \eqref{eq:T2-fdiff},
\[
G_{z,N}(\widehat f_z-f_z)=(\widehat b_z-b_{z,N})^TG_{z,N}(L)+\widehat b_z^TG_{z,N}(\widehat L-L)=o_p(1).
\]
Let $\widehat\tau_{\mathrm{cal}}^{\,\mathrm{or}}=\widehat\tau(Y,Z;f_1,f_0)$. By Eq.~1,
$\sqrt N(\widehat\tau_{\mathrm{cal}}-\widehat\tau_{\mathrm{cal}}^{\,\mathrm{or}})
=G_{1,N}(\widehat f_1-f_1)-G_{0,N}(\widehat f_0-f_0)$ exactly. Therefore
$\widehat\tau_{\mathrm{cal}}=\widehat\tau_{\mathrm{cal}}^{\,\mathrm{or}}+o_p(N^{-1/2})$.

Now we prove part (i). The population normal equations give $M_N(\epsilon(z))=0$ and
$M_N(L\epsilon(z))=0$; in particular $M_N(f_1-f_0)=\tau_N$. Hence
$\widehat\tau_{\mathrm{cal}}^{\,\mathrm{or}}-\tau_N=\widehat M_1(\epsilon(1);Z)-\widehat M_0(\epsilon(0);Z)$.
Its exact randomization variance, by the complete-randomization formula used in the proof of
Lemma~\ref{lemma: asymptotic property of AIPW}, is $V^2_{\mathrm{cal},N}$. Define the deterministic array
$A_{N,i}=\epsilon_i(1)/p_{1,N}+\epsilon_i(0)/p_{0,N}$. Since $M_N(A_N)=0$,
\[
\widehat\tau_{\mathrm{cal}}^{\,\mathrm{or}}-\tau_N
=p_{1,N}p_{0,N}\{\widehat M_1(A_N;Z)-\widehat M_0(A_N;Z)\},\qquad
NV^2_{\mathrm{cal},N}=p_{1,N}p_{0,N}S_N^2(A_N).
\]
Assumption~\ref{assumption:calibration} gives $S_N^2(A_N)\to v^2_{\mathrm{cal}}/(p_1p_0)>0$. The
bounded coefficients, the bounded fourth moments of $L$ and $Y(z)$, and
Assumption~\ref{assumption:treatment proportion} give $M_N(A_N^4)=O(1)$, so
$N^{-1}\max_iA_{N,i}^2\le N^{-1}\{\sum_iA_{N,i}^4\}^{1/2}=O(N^{-1/2})$. Lemma~\ref{lem:partition}
yields $(\widehat\tau_{\mathrm{cal}}^{\,\mathrm{or}}-\tau_N)/V_{\mathrm{cal},N}\rightsquigarrow N(0,1)$,
and the first-order equivalence above together with Slutsky's theorem proves part (i).

Now we prove part (ii). The oracle arrays $\epsilon(z)$ and $Y(z)-g_{\mathrm{cal}}$ have bounded
fourth moments. Also
$\|\widehat g_{\mathrm{cal}}-g_{\mathrm{cal}}\|_N\le\|\widehat f_1-f_1\|_N+\|\widehat f_0-f_0\|_N=o_p(1)$.
For GB, Lemma~\ref{lem:sampling-moments}(1) gives
$\widehat S_z^2(\epsilon(z);Z)-S_N^2(\epsilon(z))=o_p(1)$. Lemma~\ref{lem:sampling-moments}(2) and
$\|\widehat f_z-f_z\|_N=o_p(1)$ replace $\epsilon(z)$ by $Y(z)-\widehat f_z$. Within arm $z$,
$Y(z)-\widehat f_z=Y-\widehat f_z$. Hence
\[
N\bigl(\widehat S^2_{\mathrm{cal},\mathrm{GB},N}-S^2_{\mathrm{cal},\mathrm{GB},N}\bigr)
=\sum_{z=0}^1\frac1{p_{z,N}}\bigl\{\widehat S_z^2(Y-\widehat f_z;Z)-S_N^2(\epsilon(z))\bigr\}=o_p(1).
\]
For CR, the same argument with $Y(z)-g_{\mathrm{cal}}$ and $\widehat g_{\mathrm{cal}}$ gives
$\widehat S_z^2(Y-\widehat g_{\mathrm{cal}};Z)-S_N^2(Y(z)-g_{\mathrm{cal}})=o_p(1)$, and so
$N(\widehat S^2_{\mathrm{cal},\mathrm{CR},N}-S^2_{\mathrm{cal},\mathrm{CR},N})=o_p(1)$.

Now we prove part (iii). The GB identity
$S^2_{\mathrm{cal},\mathrm{GB},N}=V^2_{\mathrm{cal},N}+S_N^2(\eta_{\mathrm{cal}})/N$ is the definition of
$V^2_{\mathrm{cal},N}$ in Assumption~\ref{assumption:calibration}. For CR, Eq.~3 in
Section~2.4, applied to the calibrated oracle predictions $f_1,f_0$, gives
$\widehat\tau_{\mathrm{cal}}^{\,\mathrm{or}}=\widehat M_1(Y(1)-g_{\mathrm{cal}};Z)-\widehat M_0(Y(0)-g_{\mathrm{cal}};Z)$.
The two arrays differ by $\tau$, so the complete-randomization formula gives
$S^2_{\mathrm{cal},\mathrm{CR},N}=V^2_{\mathrm{cal},N}+S_N^2(\tau)/N$. Both targets, multiplied by $N$,
converge by Assumption~\ref{assumption:limits of finite-population quantities} and the convergence of $\theta_{z,N}$. So for
$a\in\{\mathrm{CR},\mathrm{GB}\}$, $NS^2_{\mathrm{cal},a,N}\to s^2_{\mathrm{cal},a}\ge v^2_{\mathrm{cal}}>0$.
Part~(ii) then gives
$V_{\mathrm{cal},N}/\widehat S_{\mathrm{cal},a,N}\xrightarrow{p}v_{\mathrm{cal}}/s_{\mathrm{cal},a}=c_{\mathrm{cal},a}\in(0,1]$.
With part (i) and Slutsky's theorem,
$(\widehat\tau_{\mathrm{cal}}-\tau_N)/\widehat S_{\mathrm{cal},a,N}\rightsquigarrow N(0,c^2_{\mathrm{cal},a})$.
Under $H_{0N}$ the same limit holds for $T_{\mathrm{cal},a,N}$.

Lastly we prove part (iv). Write $P_{\mathcal L_N}$ for the finite-population least-squares
projection onto $\mathcal L_N$ under $\langle a,b\rangle_N=N^{-1}\sum_ia_ib_i$. Since
$f_z=P_{\mathcal L_N}Y(z)$, linearity gives $g_{\mathrm{cal}}=P_{\mathcal L_N}q$, and the span
condition gives $g\in\mathcal L_N$. For any deterministic common adjustment $h$, the contrast
$\widehat M_1(Y(1)-h;Z)-\widehat M_0(Y(0)-h;Z)$ has centered value
$N^{-1}\sum_i(Z_i-p_{1,N})(q_i-h_i)/(p_{1,N}p_{0,N})$. Its exact variance is therefore
\[
\mathcal V_N(h)=\frac{S_N^2(q-h)}{Np_{1,N}p_{0,N}} .
\]
In particular, $V_N^2=\mathcal V_N(g)$ and $V^2_{\mathrm{cal},N}=\mathcal V_N(g_{\mathrm{cal}})$. In the
decomposition $q-g=(q-g_{\mathrm{cal}})+(g_{\mathrm{cal}}-g)$, the first summand is orthogonal to
$\mathcal L_N$ and has mean zero, because $\mathcal L_N$ contains the intercept. The second
summand lies in $\mathcal L_N$. Hence
$S_N^2(q-g)=S_N^2(q-g_{\mathrm{cal}})+S_N^2(g_{\mathrm{cal}}-g)$, and
\[
V_N^2-V^2_{\mathrm{cal},N}=\frac{S_N^2(g_{\mathrm{cal}}-g)}{Np_{1,N}p_{0,N}}\ge0 .
\]
For GB, $Y(z)-m_z=\epsilon(z)+(f_z-m_z)$ with $f_z-m_z\in\mathcal L_N$. Projection orthogonality and
$M_N(\epsilon(z))=0$ give $S_N^2(Y(z)-m_z)=S_N^2(\epsilon(z))+S_N^2(f_z-m_z)$, so
\[
S^2_{\mathrm{GB},N}-S^2_{\mathrm{cal},\mathrm{GB},N}=\frac{S_N^2(f_1-m_1)}{N_1}+\frac{S_N^2(f_0-m_0)}{N_0}\ge0 .
\]
Finally, $S^2_{\mathrm{CR},N}=V_N^2+S_N^2(\tau)/N$ and
$S^2_{\mathrm{cal},\mathrm{CR},N}=V^2_{\mathrm{cal},N}+S_N^2(\tau)/N$. So
$S^2_{\mathrm{CR},N}-S^2_{\mathrm{cal},\mathrm{CR},N}=V_N^2-V^2_{\mathrm{cal},N}\ge0$.
\end{proof}

\subsection{Proof of Theorem \ref{thm:calibration}}
\begin{proof}
Conditional on $\mathcal F_N$, the arrays $(Y_i,\widehat L_i)_{i=1}^N$ are fixed and $Z^\pi$ is
uniform on $\mathcal Z_N$.
\begin{itemize}
\item Let $\widehat\theta_*=(\widehat a_*,\widehat b_*^T)^T$ be the coefficients of the pooled OLS
regression of $Y$ on an intercept and $\widehat L$, so that
$\widehat f_{\mathrm{pool},i}=\widehat a_*+\widehat b_*^T\widehat L_i$.
\item Let $\widehat\theta^\pi_z=(\widehat a^\pi_z,(\widehat b^\pi_z)^T)^T$ be the coefficients of the
arm-$z$ regression under $Z^\pi$.
\item Let $\theta_{*,N}=p_{1,N}\theta_{1,N}+p_{0,N}\theta_{0,N}$, $f_*=p_{1,N}f_1+p_{0,N}f_0$ and
$\delta_f=f_1-f_0$.
\end{itemize}

We first present some algebraic facts. Suppose the arm-specific regressions under $Z^\pi$ are
nonsingular. Each one includes an intercept, so its residuals average to zero within its arm,
and $\widehat\tau^\pi_{\mathrm{cal}}=M_N(\widehat f^\pi_1-\widehat f^\pi_0)$. Substitute
$\widehat a^\pi_z=\widehat M_z(Y;Z^\pi)-(\widehat b^\pi_z)^T\widehat M_z(\widehat L;Z^\pi)$, and use
$M_N(\widehat L)-\widehat M_1(\widehat L;Z^\pi)=-p_{0,N}\{\widehat M_1(\widehat L;Z^\pi)-\widehat M_0(\widehat L;Z^\pi)\}$
and
$M_N(\widehat L)-\widehat M_0(\widehat L;Z^\pi)=p_{1,N}\{\widehat M_1(\widehat L;Z^\pi)-\widehat M_0(\widehat L;Z^\pi)\}$.
The same computation applies to the pooled fit. Subtracting the two,
\begin{equation}\label{eq:T3-ols}
\widehat\tau^\pi_{\mathrm{cal}}
=\widehat M_1(Y-\widehat f_{\mathrm{pool}};Z^\pi)-\widehat M_0(Y-\widehat f_{\mathrm{pool}};Z^\pi)
-\bigl(p_{0,N}\widehat b^\pi_1+p_{1,N}\widehat b^\pi_0-\widehat b_*\bigr)^T
\{\widehat M_1(\widehat L;Z^\pi)-\widehat M_0(\widehat L;Z^\pi)\}.
\end{equation}
By \eqref{eq:srs-moments}, the leading term has conditional mean $0$ and conditional variance
$D^2_{\mathrm{cal},N}$. Moreover, within arm $z$ of $Z^\pi$,
$Y-\widehat f^\pi_z=(Y-\widehat f_{\mathrm{pool}})-(\widehat f^\pi_z-\widehat f_{\mathrm{pool}})$ and
$Y-\widehat g^\pi_{\mathrm{cal}}=(Y-\widehat f_{\mathrm{pool}})-(\widehat g^\pi_{\mathrm{cal}}-\widehat f_{\mathrm{pool}})$.
In addition,
$\|\widehat f^\pi_z-\widehat f_{\mathrm{pool}}\|_N\le|\widehat a^\pi_z-\widehat a_*|+\|\widehat b^\pi_z-\widehat b_*\|\,\|\widehat L\|_N$.

We then derive moment bounds. Assumptions \ref{assumption:stability}, \ref{assumption:moments} and \ref{assumption:limits of finite-population quantities} give $\|\widehat L-L\|_N=o_p(1)$,
$\sup_NM_N(\|L\|^4)<\infty$, and convergence of the first and second moments of
$(Y(0),Y(1),L)$. Lemma~\ref{lem:sampling-moments}(1), applied within each arm, gives
$M_N(Y^k)=\sum_zp_{z,N}M_N(Y(z)^k)+o_p(1)$ for $k=1,2$, and
$M_N(LY)=\sum_zp_{z,N}M_N(LY(z))+o_p(1)$. Lemma~\ref{lem:sampling-moments}(2) and the
Cauchy--Schwarz bound $\|M_N\{(\widehat L-L)Y\}\|\le\|\widehat L-L\|_N\,M_N(Y^2)^{1/2}$ replace $L$
by $\widehat L$. For the maxima, $\max_i\|\widehat L_i-L_i\|^2\le N\|\widehat L-L\|_N^2$, and bounded
fourth moments give $N^{-1}\max_i\{Y_i^2+\|L_i\|^2\}=O(N^{-1/2})$. Hence
\begin{equation}\label{eq:T3-max}
\begin{gathered}
M_N(\widehat R\widehat R^T)=Q_N+o_p(1),\qquad
M_N(\widehat RY)=p_{1,N}t_{1,N}+p_{0,N}t_{0,N}+o_p(1)=Q_N\theta_{*,N}+o_p(1),\\
M_N(Y^2)+M_N(\|\widehat L\|^2)=O_p(1),\qquad
N^{-1}\max_i\{Y_i^2+\|\widehat L_i\|^2\}=o_p(1).
\end{gathered}
\end{equation}

Now we derive the variance target. The pooled normal equations
$M_N(\widehat R\widehat R^T)\widehat\theta_*=M_N(\widehat RY)$, together with \eqref{eq:T3-max} and
$Q_N\to Q>0$, give $\widehat\theta_*-\theta_{*,N}=o_p(1)$. With $\|\widehat L-L\|_N=o_p(1)$, this
gives $\|\widehat f_{\mathrm{pool}}-f_*\|_N=o_p(1)$. The array $Y-f_*$ is the observed mixture of
$Y(1)-f_*=\epsilon(1)+p_{0,N}\delta_f$ and $Y(0)-f_*=\epsilon(0)-p_{1,N}\delta_f$. Projection
orthogonality gives $M_N(\epsilon(z))=0$ and $S_N(\epsilon(z),\delta_f)=0$, because
$\delta_f\in\mathcal L_N$; also $M_N(\delta_f)=\tau_N$. Lemma~\ref{lem:sampling-moments}(3), followed
by Lemma~\ref{lem:sampling-moments}(2) to replace $f_*$ by $\widehat f_{\mathrm{pool}}$,
gives, after absorbing the $O(N^{-1})$ normalization difference into the remainder,
\begin{align*}
S_N^2(Y-\widehat f_{\mathrm{pool}})
&=p_{1,N}S_N^2(\epsilon(1))+p_{0,N}S_N^2(\epsilon(0))\\
&\quad+p_{1,N}p_{0,N}\left\{S_N^2(\delta_f)+\tau_N^2\right\}+o_p(1)
\xrightarrow{p}q_{\mathrm{cal}},
\end{align*}
where the deterministic terms converge by Assumption~\ref{assumption:limits of finite-population quantities}. Hence
\begin{equation}\label{eq:T3-target}
ND^2_{\mathrm{cal},N}=\frac{S_N^2(Y-\widehat f_{\mathrm{pool}})}{p_{1,N}p_{0,N}}
\xrightarrow{p}\frac{q_{\mathrm{cal}}}{p_1p_0}.
\end{equation}
Moreover $q_{\mathrm{cal}}>0$. Otherwise every term is nonnegative, so $S_N^2(\epsilon(z))\to0$
for $z=0,1$. Then
$0\le NV^2_{\mathrm{cal},N}\le S_N^2(\epsilon(1))/p_{1,N}+S_N^2(\epsilon(0))/p_{0,N}\to0$,
contradicting $NV^2_{\mathrm{cal},N}\to v^2_{\mathrm{cal}}>0$.

We next show that the permuted coefficients approach the pooled ones. Each entry $v_i$ of
$\widehat R_i\widehat R_i^T$ or $\widehat R_iY_i$ is a product of two coordinates of
$(1,Y_i,\widehat L_i^T)$, so $v_i^2\le(1+Y_i^2+\|\widehat L_i\|^2)^2$. Conditional on
$\mathcal F_N$, $v$ is fixed, so \eqref{eq:srs-moments} and Chebyshev give
\[
P_\pi\bigl(|\widehat M_z(v;Z^\pi)-M_N(v)|>\varepsilon\bigm|\mathcal F_N\bigr)
\le\frac{1}{\varepsilon^2}\frac{N}{N_z}\frac{N}{N-1}
\Bigl\{\frac1N\max_i(1+Y_i^2+\|\widehat L_i\|^2)\Bigr\}M_N(1+Y^2+\|\widehat L\|^2)\xrightarrow{p}0
\]
by \eqref{eq:T3-max}. Thus the arm-$z$ normal equations under $Z^\pi$,
$\widehat M_z(\widehat R\widehat R^T;Z^\pi)\widehat\theta^\pi_z=\widehat M_z(\widehat RY;Z^\pi)$, differ by
$o_{P_\pi}(1)$ from the pooled normal equations, whose solution is $\widehat\theta_*$. Since
$M_N(\widehat R\widehat R^T)\xrightarrow{p}Q>0$ and matrix inversion is continuous at $Q$, two things
follow. The permuted arm regressions are nonsingular with conditional probability tending to one
in probability. And $\widehat\theta^\pi_z-\widehat\theta_*=o_{P_\pi}(1)$. By the last algebraic fact,
$\|\widehat L\|_N=O_p(1)$ and
$\widehat g^\pi_{\mathrm{cal}}-\widehat f_{\mathrm{pool}}
=p_{0,N}(\widehat f^\pi_1-\widehat f_{\mathrm{pool}})+p_{1,N}(\widehat f^\pi_0-\widehat f_{\mathrm{pool}})$,
\begin{equation}\label{eq:T3-coef}
\|\widehat f^\pi_z-\widehat f_{\mathrm{pool}}\|_N=o_{P_\pi}(1)\ (z=0,1),\qquad
\|\widehat g^\pi_{\mathrm{cal}}-\widehat f_{\mathrm{pool}}\|_N=o_{P_\pi}(1)
\quad\text{in probability}.
\end{equation}

For the numerator, take $A_N=Y-\widehat f_{\mathrm{pool}}$ in Lemma~\ref{lemma:conditional finite-population CLT}. By \eqref{eq:T3-target},
$S_N^2(A_N)\xrightarrow{p}q_{\mathrm{cal}}>0$. Since
$\widehat f_{\mathrm{pool},i}^2\le2\widehat a_*^2+2\|\widehat b_*\|^2\|\widehat L_i\|^2$ with bounded
pooled coefficients, \eqref{eq:T3-max} gives $N^{-1}\max_iA_{N,i}^2=o_p(1)$. Hence
$N^{-1}\max_i\{A_{N,i}-M_N(A_N)\}^2\le4N^{-1}\max_iA_{N,i}^2\xrightarrow{p}0$. Lemma~S3 gives, for
$X_N=\{\widehat M_1(Y-\widehat f_{\mathrm{pool}};Z^\pi)-\widehat M_0(Y-\widehat f_{\mathrm{pool}};Z^\pi)\}/D_{\mathrm{cal},N}$,
\[
\sup_t\bigl|P_\pi(X_N\le t\mid\mathcal F_N)-\Phi(t)\bigr|\xrightarrow{p}0 .
\]
By \eqref{eq:T3-ols}, $\widehat\tau^\pi_{\mathrm{cal}}/D_{\mathrm{cal},N}=X_N-\Delta_N$, where
$\Delta_N$ is the last term of \eqref{eq:T3-ols} divided by $D_{\mathrm{cal},N}$. The coefficient
factor of $\Delta_N$ is $o_{P_\pi}(1)$ by the previous paragraph.
$\sqrt N\{\widehat M_1(\widehat L;Z^\pi)-\widehat M_0(\widehat L;Z^\pi)\}=O_{P_\pi}(1)$ by
\eqref{eq:srs-moments}, Chebyshev and $M_N(\|\widehat L\|^2)=O_p(1)$. And
$\sqrt N D_{\mathrm{cal},N}\xrightarrow{p}(q_{\mathrm{cal}}/p_1p_0)^{1/2}>0$. So
$\Delta_N=o_{P_\pi}(1)$ in probability. The sandwich bounds in the proof of Lemma~S4(a), with $k=1$
and $\Delta_N$ in place of $(R_N-k)X_N$, then give
\begin{equation}\label{eq:T3-XN}
\sup_t\bigl|P_\pi(\widehat\tau^\pi_{\mathrm{cal}}/D_{\mathrm{cal},N}\le t\mid\mathcal F_N)-\Phi(t)\bigr|
\xrightarrow{p}0 .
\end{equation}

For the denominators, fix $z$. The array $Y-\widehat f_{\mathrm{pool}}$ satisfies the moment and
maximum conditions above. So the conditional Chebyshev argument in the proof of Theorem~\ref{thm:permutation} gives
$\widehat S_z^2(Y-\widehat f_{\mathrm{pool}};Z^\pi)-S_N^2(Y-\widehat f_{\mathrm{pool}})=o_{P_\pi}(1)$. For
any arrays $b$, $c$ and any $w$, Cauchy--Schwarz gives
$|\widehat S_z^2(b-c;w)-\widehat S_z^2(b;w)|\le2\widehat S_z(b;w)\widehat S_z(c;w)+\widehat S_z^2(c;w)$,
with $\widehat S_z^2(c;w)\le N\|c\|_N^2/(N_z-1)$. Take $b=Y-\widehat f_{\mathrm{pool}}$, and
$c=\widehat f^\pi_z-\widehat f_{\mathrm{pool}}$ for GB or $c=\widehat g^\pi_{\mathrm{cal}}-\widehat f_{\mathrm{pool}}$
for CR. Then \eqref{eq:T3-coef} and $N/N_z\to1/p_z$ give, in probability,
\begin{equation}\label{eq:T3-den}
N\bigl\{(\widehat S^\pi_{\mathrm{cal},a,N})^2-D^2_{\mathrm{cal},N}\bigr\}=o_{P_\pi}(1),
\qquad a\in\{\mathrm{CR},\mathrm{GB}\}.
\end{equation}
Both studentizers therefore estimate the same target $D^2_{\mathrm{cal},N}$.

We now show the convergence of the variance ratio. Apply the ratio argument in the proof of
Theorem~\ref{thm:permutation}, with $D_{\mathrm{cal},N}$ in place of $D_{a,N}$ and $\kappa_{a,N}=1$. By \eqref{eq:T3-target}
and \eqref{eq:T3-den},
$D_{\mathrm{cal},N}/\widehat S^\pi_{\mathrm{cal},a,N}=1+o_{P_\pi}(1)$ in probability, and the event
$\{\widehat S^\pi_{\mathrm{cal},a,N}=0\}$ has conditional probability $o_p(1)$.

Consider the event that $D_{\mathrm{cal},N}>0$, $\widehat S^\pi_{\mathrm{cal},a,N}>0$, and both
permuted arm regressions are nonsingular. On it,
\[
T^\pi_{\mathrm{cal},a,N}
=\frac{D_{\mathrm{cal},N}}{\widehat S^\pi_{\mathrm{cal},a,N}}\cdot
\frac{\widehat\tau^\pi_{\mathrm{cal}}}{D_{\mathrm{cal},N}} .
\]
Its complement has conditional probability $o_p(1)$, so any fixed convention there is immaterial.
By \eqref{eq:T3-XN}, Lemma~\ref{lem:S4-slutsky}(a) with $k=1$ gives
\[
\sup_t\bigl|P_\pi(T^\pi_{\mathrm{cal},a,N}\le t\mid\mathcal F_N)-\Phi(t)\bigr|\xrightarrow{p}0,
\qquad a\in\{\mathrm{CR},\mathrm{GB}\}.
\]
This step does not use $H_{0N}$.

Lastly, Lemma~\ref{lem:S4-slutsky}(b) with $k=1$, evaluated at the observed value $t=|T_{\mathrm{cal},a,N}|$, gives
$p_{\mathrm{cal},a,N}=2\{1-\Phi(|T_{\mathrm{cal},a,N}|)\}+o_p(1)$. Under $H_{0N}$, Theorem~\ref{theorem: cali AIPW} gives
$T_{\mathrm{cal},a,N}\rightsquigarrow G_{\mathrm{cal},a}\sim N(0,c^2_{\mathrm{cal},a})$ with
$0<c_{\mathrm{cal},a}\le1$. By continuous mapping and Slutsky's theorem,
$p_{\mathrm{cal},a,N}\rightsquigarrow2\{1-\Phi(|G_{\mathrm{cal},a}|)\}$, which has a continuous
distribution. Hence, for $\alpha\in(0,1)$ and $q_\alpha=\Phi^{-1}(1-\alpha/2)$,
\[
\lim_{N\to\infty}P(p_{\mathrm{cal},a,N}\le\alpha)=P(|G_{\mathrm{cal},a}|\ge q_\alpha)
=2\Bigl\{1-\Phi\Bigl(\frac{q_\alpha}{c_{\mathrm{cal},a}}\Bigr)\Bigr\}\le\alpha .
\]
\end{proof}

\subsection{Proof of Corollary \ref{col:min cal}}
\begin{proof}
The statistics $T_{\mathrm{cal},\min,N}$ and $T^{\pi}_{\mathrm{cal},\min,N}$ are the
statistics $T_{\min,N}$ and $T^{\pi}_{\min,N}$ of Section \ref{subsec:minimum studentization} with
$(\widehat m_1,\widehat m_0)$ replaced by $(\widehat f_1,\widehat f_0)$. The arrays
$\widehat f_1,\widehat f_0$ are $\mathcal F_N$-measurable and are held fixed across
permutations. In particular, with $\widehat g_{\mathrm{cal}}=p_{0,N}\widehat f_1+p_{1,N}\widehat f_0$,
\begin{align*}
\widetilde\tau_{\mathrm{cal}}^\pi
&=\Delta_\pi(Y-\widehat g_{\mathrm{cal}}),\\
(\widetilde S_{\mathrm{cal},\mathrm{CR},N}^\pi)^2
&=\frac{\widehat S_1^2(Y-\widehat g_{\mathrm{cal}};Z^\pi)}{N_1}
+\frac{\widehat S_0^2(Y-\widehat g_{\mathrm{cal}};Z^\pi)}{N_0},\\
(\widetilde S_{\mathrm{cal},\mathrm{GB},N}^\pi)^2
&=\frac{\widehat S_1^2(Y-\widehat f_1;Z^\pi)}{N_1}
+\frac{\widehat S_0^2(Y-\widehat f_0;Z^\pi)}{N_0}.
\end{align*}
The minimum of these two standard errors is recomputed for each reassignment.
It therefore suffices to verify Assumptions \ref{assumption:treatment proportion}--\ref{assumption:Nondegenerate sampling variance} with
$(\widehat m_z,m_z)$ replaced by $(\widehat f_z,f_z)$, $z=0,1$, and then apply
Corollary \ref{corollary:minimal}.

Assumption \ref{assumption:treatment proportion} is unchanged. The proof of Theorem \ref{theorem: cali AIPW} shows that
$\|\widehat f_z-f_z\|_N=o_p(1)$ and
\[
G_{z,N}(\widehat f_z-f_z)
=\frac{1}{\sqrt N}\sum_{i=1}^N
\Bigl\{1-\frac{\mathbf 1\{Z_i=z\}}{p_{z,N}}\Bigr\}(\widehat f_{z,i}-f_{z,i})
=o_p(1),\qquad z=0,1,
\]
which are Assumptions \ref{assumption:stability} and \ref{assumption:Vanishing second-order reminder} for $(\widehat f_z,f_z)$.

For Assumptions \ref{assumption:moments} and \ref{assumption:limits of finite-population quantities}, recall that $f_{z,i}=a_{z,N}+b_{z,N}^{T}L_i$, where $L_i$
consists of coordinates of $(m_{1,i},m_{0,i},X_i)$ and
$\theta_{z,N}=(a_{z,N},b_{z,N}^{T})^{T}$ converges. Hence
\[
M_N(f_z^4)\le 8\bigl\{a_{z,N}^4+\|b_{z,N}\|^4M_N(\|L\|^4)\bigr\}=O(1),
\]
which gives Assumption \ref{assumption:moments}. The means and covariances of
$Y_i(0)$, $Y_i(1)$, $X_i$, $f_{1,i}$ and $f_{0,i}$ are continuous functions of
$\theta_{1,N},\theta_{0,N}$ and of the means and covariances of
$Y_i(0)$, $Y_i(1)$, $X_i$, $m_{1,i}$ and $m_{0,i}$, so they converge, which gives Assumption \ref{assumption:limits of finite-population quantities}.
Finally, the replacement turns $g$ into $g_{\mathrm{cal}}$ and $V_N^2$ into
$V_{\mathrm{cal},N}^2$, and $NV_{\mathrm{cal},N}^2\to v_{\mathrm{cal}}^2>0$ by
Assumption \ref{assumption:calibration}. This verifies Assumption \ref{assumption:Nondegenerate sampling variance}.

Corollary \ref{corollary:minimal} now gives
\[
\sup_t\Bigl|P_\pi\bigl(T^{\pi}_{\mathrm{cal},\min,N}\le t\mid\mathcal F_N\bigr)
-\Phi(t)\Bigr|\overset{p}{\longrightarrow}0 .
\]
 The replacement also turns $S_{\mathrm{CR},N}^2$ and
$S_{\mathrm{GB},N}^2$ into $S_{\mathrm{cal},\mathrm{CR},N}^2$ and
$S_{\mathrm{cal},\mathrm{GB},N}^2$, so $c_{\min}^2$ becomes
\[
\max\Bigl\{\frac{v_{\mathrm{cal}}^2}{s_{\mathrm{cal},\mathrm{GB}}^2},
\frac{v_{\mathrm{cal}}^2}{s_{\mathrm{cal},\mathrm{CR}}^2}\Bigr\}
=\max\{c_{\mathrm{cal},\mathrm{GB}}^2,c_{\mathrm{cal},\mathrm{CR}}^2\}.
\]
Since $f_1-f_0=P_{\mathcal L_N}\tau$ and
$\eta_{\mathrm{cal}}=(I-P_{\mathcal L_N})\tau$, projection orthogonality gives
\[
N\bigl(S_{\mathrm{cal},\mathrm{CR},N}^2-S_{\mathrm{cal},\mathrm{GB},N}^2\bigr)
=S_N^2(\tau)-S_N^2(\eta_{\mathrm{cal}})
=S_N^2(P_{\mathcal L_N}\tau)\ge 0 .
\]
Taking limits, $s_{\mathrm{cal},\mathrm{CR}}^2\ge s_{\mathrm{cal},\mathrm{GB}}^2$, so the
maximum equals $c_{\mathrm{cal},\mathrm{GB}}^2$. Therefore, under $H_{0N}$, Corollary \ref{corollary:minimal}
gives
\[
\lim_{N\to\infty}P(p_{\mathrm{cal},\min,N}\le\alpha)
=2\Bigl\{1-\Phi\Bigl(\frac{q_\alpha}{c_{\mathrm{cal},\mathrm{GB}}}\Bigr)\Bigr\}
\le\alpha ,
\]
where the inequality uses $c_{\mathrm{cal},\mathrm{GB}}\le 1$ from Theorem \ref{theorem: cali AIPW}.
\end{proof}

\section{Proof of Theorem \ref{thm:local_power}}
\begin{proof}
Fix $\zeta\in\mathbb R$ and consider the corresponding sequence of finite populations, along which
Assumptions \ref{assumption:treatment proportion}--\ref{assumption:calibration} hold and $\sqrt N\tau_N\to\zeta$. All limits below are taken along this
sequence. The procedures are $a\in\{\mathrm{unadj},\mathrm{CR},\mathrm{GB},\mathrm{EIF},\min,
(\mathrm{cal},\mathrm{GB}),(\mathrm{cal},\mathrm{CR}),(\mathrm{cal},\min)\}$.
The unadjusted test is the CR procedure with $\widehat m_1=\widehat m_0=0$. Write
$\widehat\tau_{a,N}$ for the numerator of procedure $a$ ($\widehat\tau$, or $\widehat\tau_{\mathrm{cal}}$
for the calibrated procedures) and $\widehat S_{a,N}$ for its standard error.

We first collect the sampling limits we have already derived. The variance identities give
$NS^2_{\mathrm{CR},N}=NV_N^2+S_N^2(\tau)\to v^2+H$ and
$NS^2_{\mathrm{GB},N}=NV_N^2+S_N^2(\eta)\to v^2+E$. By the identities in the proof of Theorem~\ref{theorem: cali AIPW}(iii),
$NS^2_{\mathrm{cal},\mathrm{CR},N}\to v^2_{\mathrm{cal}}+H$ and
$NS^2_{\mathrm{cal},\mathrm{GB},N}\to v^2_{\mathrm{cal}}+R$. By Lemma~\ref{lemma:variance-consistency}, Proposition~\ref{prop:variance},
Proposition~\ref{prop:mininal} and Theorem~\ref{theorem: cali AIPW}(ii), $N\widehat S^2_{a,N}\xrightarrow{p}s_a^2$, with $s_a^2$
given in the table below; in particular, by continuity of the minimum,
$N\widehat S^2_{\min,N}\xrightarrow{p}v^2+\min\{E,H\}$. Each $s_a^2\ge v_a^2>0$. Lemma~\ref{lemma: asymptotic property of AIPW} and
Theorem~\ref{theorem: cali AIPW}(i) give $\sqrt N(\widehat\tau_{a,N}-\tau_N)\rightsquigarrow N(0,v_a^2)$, so
$\sqrt N\widehat\tau_{a,N}\rightsquigarrow N(\zeta,v_a^2)$. Slutsky's theorem then gives
\[
T_{a,N}=\frac{\widehat\tau_{a,N}}{\widehat S_{a,N}}\rightsquigarrow T_{a,\infty}\sim
N\Bigl(\frac{\zeta}{s_a},\frac{v_a^2}{s_a^2}\Bigr).
\]

We next collect the permutation limits. Theorems~\ref{thm:permutation} and \ref{thm:calibration}  and the permutation limits in Corollaries \ref{corollary:minimal} and \ref{col:min cal} do not use
$H_{0N}$, so they hold along this sequence:
\[
\sup_t\bigl|P_\pi(T^\pi_{a,N}\le t\mid\mathcal F_N)-\Phi(t/\kappa_a)\bigr|\xrightarrow{p}0,
\]
where $\kappa_a$ is given in the table. Apply Lemma~\ref{lem:S4-slutsky}(b) with $X_N=T^\pi_{a,N}/\kappa_a$ and the
constant $R_N=\kappa_a$, and evaluate it at the observed value $t=|T_{a,N}|$:
\[
p_{a,N}=2\{1-\Phi(|T_{a,N}|/\kappa_a)\}+o_p(1).
\]
By continuous
mapping and Slutsky's theorem, $p_{a,N}\rightsquigarrow2\{1-\Phi(|T_{a,\infty}|/\kappa_a)\}$, which
has a continuous distribution. Hence
\[
\lim_{N\to\infty}P(p_{a,N}\le\alpha)=P(|T_{a,\infty}|\ge q_\alpha\kappa_a)
=\Phi\Bigl(\frac{-q_\alpha\kappa_as_a-\zeta}{v_a}\Bigr)
+1-\Phi\Bigl(\frac{q_\alpha\kappa_as_a-\zeta}{v_a}\Bigr)
=\mathcal B\Bigl(\zeta;v_a,\frac{v_a}{\kappa_as_a}\Bigr).
\]
The constants are
\[
\begin{array}{c|c|c|c}
a & v_a & s_a^2 & \kappa_a\\ \hline
\mathrm{unadj} & v_{\mathrm{unadj}} & v^2_{\mathrm{unadj}}+H & 1\\
\mathrm{CR} & v & v^2+H & 1\\
\mathrm{GB} & v & v^2+E & \rho\\
\mathrm{EIF} & v & s^2_{\mathrm{EIF}} & \rho_{\mathrm{EIF}}\\
\min & v & v^2+\min\{E,H\} & 1\\
\mathrm{cal,GB} & v_{\mathrm{cal}} & v^2_{\mathrm{cal}}+R & 1\\
\mathrm{cal,CR} & v_{\mathrm{cal}} & v^2_{\mathrm{cal}}+H & 1 \\
\mathrm{cal},\min & v_{\mathrm{cal}} & v_{\mathrm{cal}}^2+R & 1
\end{array}
\]
For the unadjusted row, $m_1=m_0=0$, so $V_N^2$ reduces to
$S_N^2(Y(1))/N_1+S_N^2(Y(0))/N_0-S_N^2(\tau)/N$ and $NV_N^2\to v^2_{\mathrm{unadj}}$. Substitution
proves part~(i).

To prove part (ii), let $\phi$ denote the standard normal density. For fixed $\zeta\in\mathbb R$,
$\sigma>0$ and $k>0$,
\[
\frac{\partial}{\partial k}\mathcal B(\zeta;\sigma,k)
=\frac{q_\alpha}{k^2}\Bigl\{\phi\Bigl(\frac{q_\alpha}{k}+\frac{\zeta}{\sigma}\Bigr)
+\phi\Bigl(\frac{q_\alpha}{k}-\frac{\zeta}{\sigma}\Bigr)\Bigr\}>0,
\]
so $\mathcal B$ is strictly increasing in $k$. For monotonicity in $\sigma$, use the symmetry
$\mathcal B(\zeta;\sigma,k)=\mathcal B(|\zeta|;\sigma,k)$. With $t=q_\alpha/k>0$ and
$d=|\zeta|/\sigma\ge0$,
\[
\frac{\partial}{\partial\sigma}\mathcal B(\zeta;\sigma,k)=-\frac{|\zeta|}{\sigma^2}\{\phi(t-d)-\phi(t+d)\}\le0 .
\]
Here $(t+d)^2-(t-d)^2=4td\ge0$, so $\phi(t-d)\ge\phi(t+d)$, with strict inequality when
$\zeta\ne0$. Hence $\mathcal B$ is strictly decreasing in $\sigma$ when $\zeta\ne0$, and does not
depend on $\sigma$ when $\zeta=0$.

The CR and minimum procedures share $v_a=v$, and
$v/\{v^2+\min(E,H)\}^{1/2}\ge v/(v^2+H)^{1/2}$, with strict inequality when $E<H$. Monotonicity
in $k$ gives $\beta_{\min}(\zeta)\ge\beta_{\mathrm{CR}}(\zeta)$, strictly when $E<H$.

For the calibrated procedures, projection orthogonality and the intercept in $\mathcal L_N$ give
$S_N^2(\tau)=S_N^2(P_{\mathcal L_N}\tau)+S_N^2\{(I-P_{\mathcal L_N})\tau\}$. Since
$\eta_{\mathrm{cal}}=(I-P_{\mathcal L_N})\tau$, taking limits yields $R\le H$. All three calibrated procedures share
$v_a=v_{\mathrm{cal}}$, and
$v_{\mathrm{cal}}/(v^2_{\mathrm{cal}}+R)^{1/2}\ge v_{\mathrm{cal}}/(v^2_{\mathrm{cal}}+H)^{1/2}$. Hence
$\beta_{\mathrm{cal},\min}(\zeta)=\beta_{\mathrm{cal},\mathrm{GB}}(\zeta)\ge\beta_{\mathrm{cal},\mathrm{CR}}(\zeta)$, strictly when $R<H$.
Since $\zeta$ was arbitrary, these comparisons hold for every $\zeta\in\mathbb R$.

We next prove part (iii). Fix $j\in\{\mathrm{CR},\min,\mathrm{unadj}\}$.
By part (i) and the table above, $\beta_{\mathrm{cal}}(\zeta)
=\mathcal{B}(\zeta;v_{\mathrm{cal}},c_{\mathrm{cal},\mathrm{GB}}),
\beta_j(\zeta)=\mathcal{B}(\zeta;v_j,c_j),$
where $c_{\mathrm{cal},\mathrm{GB}}=v_{\mathrm{cal}}/
s_{\mathrm{cal},\mathrm{GB}}$,
$s_{\mathrm{cal},\mathrm{GB}}^2=v_{\mathrm{cal}}^2+R$,
$c_j=v_j/s_j$ and $s_j^2=v_j^2+H_j$, with
$H_j=H$ for $j\in\{\mathrm{CR},\mathrm{unadj}\}$
and $H_j=\min\{E,H\}$ for $j=\min$.


We first show that
\begin{equation}\label{eq:cal-order}
v_{\mathrm{cal}}\le v_j,\qquad R\le H_j,\qquad
s_{\mathrm{cal,GB}}\le s_j .
\end{equation}
For $j\in\{\mathrm{CR},\min\}$, Theorem~\ref{theorem: cali AIPW}(iv) gives
$NV_{\mathrm{cal},N}^2\le NV_N^2$, and taking limits yields
$v_{\mathrm{cal}}\le v$. For $j=\mathrm{unadj}$, Eq.~2 with
$m_1=m_0=0$ gives $v_{\mathrm{unadj}}^2=\lim_N S_N^2(q)/(p_{1,N}p_{0,N})$. Since
$g_{\mathrm{cal}}=P_{\mathcal L_N}q$ and $\mathcal L_N$ contains the intercept,
$S_N^2(q)=S_N^2(q-g_{\mathrm{cal}})+S_N^2(g_{\mathrm{cal}})\ge
S_N^2(q-g_{\mathrm{cal}})$. Dividing by $p_{1,N}p_{0,N}$ and taking limits yields
$v_{\mathrm{cal}}\le v_{\mathrm{unadj}}$.
For the second inequality, $R\le H$ was shown in part (ii). Moreover,
$\delta=m_1-m_0\in\mathcal L_N$ by Assumption \ref{assumption:calibration}, so
$(I-P_{\mathcal L_N})\eta=(I-P_{\mathcal L_N})(\tau-\delta)
=(I-P_{\mathcal L_N})\tau=\eta_{\mathrm{cal}}$. Hence
$S_N^2(\eta)=S_N^2(P_{\mathcal L_N}\eta)+S_N^2(\eta_{\mathrm{cal}})
\ge S_N^2(\eta_{\mathrm{cal}})$, and $R\le E$. Thus $R\le\min\{E,H\}\le H_j$. The
third inequality follows from the first two.

To prove (a) and (b), suppose $c_{\mathrm{cal},\mathrm{GB}}\ge c_j$.
By \eqref{eq:cal-order} and the two monotonicity properties in part (ii),
$$
\beta_{\mathrm{cal}}(\zeta)
=\mathcal{B}(\zeta;v_{\mathrm{cal}},c_{\mathrm{cal},\mathrm{GB}})
\ge\mathcal{B}(\zeta;v_j,c_{\mathrm{cal},\mathrm{GB}})
\ge\mathcal{B}(\zeta;v_j,c_j)
=\beta_j(\zeta), \qquad \zeta\in\mathbb R.
$$
Let $\zeta\ne0$. The first inequality is strict if
$v_{\mathrm{cal}}<v_j$, because $\mathcal{B}$ is strictly decreasing
in $\sigma$ when $\zeta\ne0$. The second is strict if
$c_{\mathrm{cal},\mathrm{GB}}>c_j$, because $\mathcal{B}$ is strictly
increasing in $k$. Hence $\beta_{\mathrm{cal}}(\zeta)>\beta_j(\zeta)$
unless both $v_{\mathrm{cal}}=v_j$ and
$c_{\mathrm{cal},\mathrm{GB}}=c_j$, in which case
$\beta_{\mathrm{cal}}(\zeta)=\beta_j(\zeta)$ for every
$\zeta\in\mathbb R$. This proves (a) and (b).

To prove (c), suppose $c_{\mathrm{cal},\mathrm{GB}}<c_j$.
Since $s_{\mathrm{cal},\mathrm{GB}}\le s_j$ by \eqref{eq:cal-order}, we have \(v_{\mathrm{cal}}=c_{\mathrm{cal,GB}}s_{\mathrm{cal,GB}}<c_js_j=v_j\). By symmetry, it suffices to consider
$\zeta\ge0$. Define
$$
\Delta(\zeta)=\beta_{\mathrm{cal}}(\zeta)-\beta_j(\zeta).
$$
At $\zeta=0$, we have
$$
\Delta(0)
=2\left\{
\Phi\left(-\frac{q_\alpha}{c_{\mathrm{cal},\mathrm{GB}}}\right)
-\Phi\left(-\frac{q_\alpha}{c_j}\right)
\right\}<0.
$$
We first show that $\Delta(\zeta)>0$ for every
$\zeta\ge\bar\zeta_j:=q_\alpha s_{\mathrm{cal},\mathrm{GB}}+v_j$.
For $Z\sim N(0,1)$, the
probabilistic form of $\mathcal B$ and $v_j/c_j=s_j$ give
\begin{equation}\label{eq:cal-accept}
1-\beta_j(\zeta)=P\bigl(|v_jZ+\zeta|\le q_\alpha s_j\bigr),\qquad
1-\beta_{\mathrm{cal}}(\zeta)
=P\bigl(|v_{\mathrm{cal}}Z+\zeta|\le q_\alpha s_{\mathrm{cal,GB}}\bigr).
\end{equation}
The $N(\zeta,\sigma^2)$ density at $u$ is $\sigma^{-1}\phi\{(u-\zeta)/\sigma\}$, and
\[
\frac{\partial}{\partial\sigma}
\Bigl\{\frac1\sigma\,\phi\Bigl(\frac{u-\zeta}{\sigma}\Bigr)\Bigr\}
=\frac1{\sigma^2}\,\phi\Bigl(\frac{u-\zeta}{\sigma}\Bigr)
\Bigl\{\frac{(u-\zeta)^2}{\sigma^2}-1\Bigr\}>0
\qquad\text{for } 0<\sigma<|u-\zeta| .
\]
If $|u|\le q_\alpha s_{\mathrm{cal,GB}}$, then
$|u-\zeta|\ge\zeta-q_\alpha s_{\mathrm{cal,GB}}\ge v_j$, so the density at $u$ is
strictly increasing in $\sigma$ on $(0,v_j]$. Since $v_{\mathrm{cal}}<v_j$,
integrating over $|u|\le q_\alpha s_{\mathrm{cal,GB}}$ and then using
$s_{\mathrm{cal,GB}}\le s_j$ gives
\[
P\bigl(|v_{\mathrm{cal}}Z+\zeta|\le q_\alpha s_{\mathrm{cal,GB}}\bigr)
<P\bigl(|v_jZ+\zeta|\le q_\alpha s_{\mathrm{cal,GB}}\bigr)
\le P\bigl(|v_jZ+\zeta|\le q_\alpha s_j\bigr).
\]

By \eqref{eq:cal-accept}, $\Delta(\zeta)>0$ for every $\zeta\ge\bar\zeta_j$.
Since $\Delta(0)<0$ and $\Delta$ is continuous, there exists at
least one $\zeta_j^\star\in(0,\bar\zeta_j)$ satisfying
$$
\mathcal{B}(\zeta_j^\star;v_{\mathrm{cal}},
c_{\mathrm{cal},\mathrm{GB}})
=\mathcal{B}(\zeta_j^\star;v_j,c_j).
$$

It remains to establish uniqueness of the crossover. We show that
for any $0\le x<y$, $\Delta(x)\ge0$ implies $\Delta(y)>0$.
Let $X\sim N(x,v_{\mathrm{cal}}^2)$ and independently let
$\varepsilon\sim N(0,v_j^2-v_{\mathrm{cal}}^2)$.
Then $X+\varepsilon\sim N(x,v_j^2)$. Write
$a=q_\alpha s_{\mathrm{cal},\mathrm{GB}}$ and $b=q_\alpha s_j$.
By \eqref{eq:cal-accept},
$$
\Delta(x)
=P(|X|>a)-P(|X+\varepsilon|>b).
$$
For $u\ge0$, define
$$
h(u)=\mathbf{1}\{u>a\}-P(|u+\varepsilon|>b).
$$
By conditioning on $X$ and using the symmetry of $\varepsilon$,
we obtain
$$
\Delta(x)=E\{h(|X|)\}
=\int_0^\infty h(u)f_x(u)\,du,
$$
where $f_x$ denotes the density of $|X|$. Since
$v_j^2-v_{\mathrm{cal}}^2>0$, we have $h(u)<0$ for $u<a$
and $h(u)>0$ for $u>a$.

For $y>x\ge0$, the likelihood ratio of the two folded normal
densities is
$$
L(u):=\frac{f_y(u)}{f_x(u)}
=\exp\left\{-\frac{y^2-x^2}{2v_{\mathrm{cal}}^2}\right\}
\frac{\exp(yu/v_{\mathrm{cal}}^2)+\exp(-yu/v_{\mathrm{cal}}^2)}
     {\exp(xu/v_{\mathrm{cal}}^2)+\exp(-xu/v_{\mathrm{cal}}^2)}.
$$

For $u>0$,
$$
\frac{d}{du}\log L(u)
=\frac{1}{v_{\mathrm{cal}}^2}
\left\{
y\frac{1-\exp(-2yu/v_{\mathrm{cal}}^2)}
       {1+\exp(-2yu/v_{\mathrm{cal}}^2)}
-
x\frac{1-\exp(-2xu/v_{\mathrm{cal}}^2)}
       {1+\exp(-2xu/v_{\mathrm{cal}}^2)}
\right\}>0,
$$
where the inequality follows because, for fixed $u>0$,
$$
t\mapsto\frac{1-\exp(-2tu/v_{\mathrm{cal}}^2)}
             {1+\exp(-2tu/v_{\mathrm{cal}}^2)}
$$
is nonnegative and strictly increasing on $[0,\infty)$.  
Thus $L(u)$ is strictly increasing in $u$, and
$h(u)\{L(u)-L(a)\}>0$ for every $u\ne a$. Consequently,
$$
\Delta(y)-L(a)\Delta(x)
=\int_0^\infty h(u)\{L(u)-L(a)\}f_x(u)\,du>0.
$$
Since $L(a)>0$, it follows that $\Delta(y)>0$ whenever
$\Delta(x)\ge0$ and $y>x$.

Therefore, $\zeta_j^\star$ is unique, with
$\Delta(\zeta)<0$ for $0\le\zeta<\zeta_j^\star$ and
$\Delta(\zeta)>0$ for $\zeta>\zeta_j^\star$. Moreover,
$$
0<\zeta_j^\star<
q_\alpha s_{\mathrm{cal},\mathrm{GB}}+v_j.
$$
By symmetry, the same conclusions hold with $\zeta$ replaced
by $|\zeta|$. This proves (c) and completes the proof.


\end{proof}

\section{Finite-sample validity under the sharp null}

Under the sharp null, $Y_i(1)=Y_i(0)$ for every $i$, so the observed outcome vector $Y$ does not depend on the assignment. Condition on $Y$, the covariates, and auxiliary fitting randomness independent of the assignment. Regenerate any treatment-dependent splits under each assignment using the same prescribed rule and this fixed randomness. For each $w\in\mathcal Z_N$, let $t(w)$ denote the test statistic obtained by applying the full analysis procedure, including any prediction fitting, studentization, and recalibration, to $(Y,X,w)$. Define
\[
p(w)=|\mathcal Z_N|^{-1}\sum_{w'\in\mathcal Z_N}1\{|t(w')|\geq|t(w)|\}.
\]
Let $c_1>c_2>\cdots$ be the distinct values of $|t(w)|$ over $w\in\mathcal Z_N$, and let $n_k$ be the number of assignments with $|t(w)|=c_k$. Because ties are counted in $p(w)$, every $w$ with $|t(w)|=c_k$ has $p(w)=(n_1+\cdots+n_k)/|\mathcal Z_N|$. Hence $\{w:p(w)\leq\alpha\}$ consists of the assignments attaining $c_1,\ldots,c_K$, where $K$ is the largest index with $n_1+\cdots+n_K\leq\alpha|\mathcal Z_N|$, and contains at most $\alpha|\mathcal Z_N|$ assignments. If $n_1>\alpha|\mathcal Z_N|$, set $K=0$, giving the empty rejection set. Since $Z$ is uniform on $\mathcal Z_N$, $P\{p(Z)\leq\alpha\}\leq\alpha$. The same bound holds for the Monte Carlo $p$-value of Section~3.1, because the observed assignment and the $B$ sampled assignments are exchangeable.

This argument requires the same function $t$ for every assignment. Predictions that do not depend on the assignment, such as external predictions based only on baseline covariates, may be held fixed. Refitting calibration under each assignment with assignment-invariant features $\widehat L$ also preserves this common rule. In contrast, the hybrid procedure freezes the calibrated predictions fitted using the observed treatment labels. Even with external base predictions, it therefore need not retain the finite-sample guarantee. If $\widehat m$ is instead trained on the realized assignment $Z$, the frozen procedure compares $t_{\widehat m(Z)}(Z)$ with $\{t_{\widehat m(Z)}(w'):w'\in\mathcal Z_N\}$. The reference set then depends on $Z$, and the argument above does not apply. Refitting the calibration regression within each permutation does not remove this dependence, because the base predictions in $\widehat L$ are still those fitted under $Z$. Retraining every assignment-dependent step under each $w'$ restores a common function $t$ and hence finite-sample validity. That is a different procedure from the frozen-prediction tests studied in this paper.

\section{More details on numerical examples}
\subsection{A synthetic trial with LLM predictions}
\label{supp:more details on real data}

The outcome variable was \texttt{cd420}, and the baseline covariates were
\texttt{age}, \texttt{wtkg}, \texttt{hemo}, \texttt{homo},
\texttt{drugs}, \texttt{karnof}, \texttt{oprior}, \texttt{z30},
\texttt{zprior}, \texttt{race}, \texttt{gender}, \texttt{strat},
\texttt{symptom}, \texttt{cd40}, and \texttt{cd80}.
We treated \texttt{age}, \texttt{wtkg}, \texttt{cd40}, and
\texttt{cd80} as continuous and the remaining covariates as categorical.

The two Wasserstein generative adversarial networks (WGANs)
\citep{athey2024using} are fitted using the Python package \texttt{wgan}. Both networks used two hidden layers of 64 units
in the generator and critic, a batch size of 64, and 1,000 epochs. Let $G_{\widehat\theta}(x,z,u)$ denote the fitted conditional outcome
generator, where $u$ is latent random noise. For each synthetic unit,
we generated $Y_i(0)=G_{\widehat\theta}(X_i,0,U_{i0}),
Y_i(1)=G_{\widehat\theta}(X_i,1,U_{i1}),$
using independent latent draws $U_{i0}\sim N(0,1)$ and $U_{i1}\sim N(0,1)$. We initially generate 400 synthetic participants. However, the power for all the tests were 1 with 400 samples therefore we used the first 100 to construct the fixed finite population for the randomization experiments. 

To reduce the risk of rank deficiency in the fully interacted
regression, we excluded three baseline covariates with limited
variation in the synthetic population: hemophilia (\texttt{hemo}),
prior non-zidovudine antiretroviral therapy (\texttt{oprior}),
and prior zidovudine use (\texttt{zprior}). These indicators
were equal to one for 1, 2, and 100 of the 100 synthetic
participants, respectively. We treated the Karnofsky score
(\texttt{karnof}) as continuous. With this specification, the
design matrix was of full column rank for all 1,000 observed
assignments and was rank deficient for only 603 of the
4,000,000 permutations ($0.015\%$). Whenever rank deficiency
occurred, we omitted linearly dependent columns using QR
decomposition while retaining the intercept and treatment
indicator. No permutations were discarded.

\newpage
\end{document}